\documentclass[apj,twocolumn,twocolappendix,numberedappendix]{openjournal}
\usepackage{newtxtext,newtxmath,enumitem,multirow,ctable}
\usepackage[T1]{fontenc}
\usepackage[breaklinks,colorlinks,citecolor=blue,urlcolor=blue]{hyperref}

\definecolor{refblue}{rgb}{0.0,0.40,0.62}

\definecolor{addgreen}{rgb}{0.0,0.50,0.0}
\definecolor{orange}{rgb}{0.95,0.45,0.0}
\newcommand{\addref}[1]{\textcolor{addgreen}{#1}}
\newcommand{\mayberef}[1]{\textcolor{orange}{#1$^{\bf ?}$}}

\newcommand{\GIZMO}{{\small GIZMO}}
\newcommand{\GADGET}{{\small GADGET}}
\newcommand{\FIRE}{{\small FIRE}}
\newcommand{\STARFORGE}{{\small STARFORGE}}
\newcommand{\KOKKOS}{{\small KOKKOS}}
\newcommand{\MESHOID}{{\small MESHOID}}
\newcommand{\GRACKLE}{{\small GRACKLE}}
\newcommand{\CHIMES}{{\small CHIMES}}
\newcommand{\thiswork}{$^{\dagger}$}
\newcolumntype{H}[1]{>{\hangindent=2em\hangafter=1}p{#1}}
\newcolumntype{P}[1]{>{\hangindent=1em\hangafter=1}p{#1}}
\makeatletter
\ifdefined\@startpbox@action\ifdefined\@mkpream@relax
\def\pfh@mkpream@fix{%
  \def\@startpbox##1{\unexpanded\expandafter{\expandafter\@startpbox@action\expandafter{##1}}}%
  \def\@startpbox@action##1{\unexpanded{\@startpbox@action{##1}}}%
  \let\@endpbox\relax\let\do@row@strut\relax\let\ar@align@mcell\relax}
\g@addto@macro\@mkpream@relax{\pfh@mkpream@fix}
\fi\fi
\makeatother
\makeatletter
\newcounter{tref@n}\newcounter{tref@tab}
\newcommand{\trefreset}{\stepcounter{tref@tab}\setcounter{tref@n}{0}\gdef\tref@list{}}
\newcommand{\tref@one}[2]{\@ifundefined{tref@\arabic{tref@tab}@#2}{\global\advance\c@tref@n\@ne
  \expandafter\xdef\csname tref@\arabic{tref@tab}@#2\endcsname{\arabic{tref@n}}%
  \ifx\tref@list\@empty\else\g@addto@macro\tref@list{; }\fi
  \expandafter\tref@app\expandafter{\the\c@tref@n}{#1}{#2}}{}%
  \tref@sep\gdef\tref@sep{,\hspace{0pt}}\csname tref@\arabic{tref@tab}@#2\endcsname}
\newcommand{\tref@app}[3]{\g@addto@macro\tref@list{#2{#1=\citet{#3}}}}
\newcommand{\tref@do}[2]{\gdef\tref@sep{}\@for\tref@k:=#2\do{\expandafter\tref@one\expandafter#1\expandafter{\tref@k}}}
\newcommand{\tref}[1]{\tref@do\@firstofone{#1}}
\newcommand{\trefadd}[1]{\tref@do\addref{#1}}
\newcommand{\trefmaybe}[1]{\tref@do\mayberef{#1}}
\newcommand{\treflegend}{\par\vspace{1mm}\parbox{0.97\textwidth}{\scriptsize References: \tref@list.}}
\makeatother
\newcommand{\gizmourl}{\href{http://www.tapir.caltech.edu/~phopkins/Site/GIZMO.html}{\url{http://www.tapir.caltech.edu/~phopkins/Site/GIZMO.html}}}
\newcommand{\giturl}{\href{https://github.com/pfhopkins}{\url{https://github.com/pfhopkins}}}
\newcommand{\biturl}{\href{https://bitbucket.org/phopkins/gizmo-public}{\url{https://bitbucket.org/phopkins/gizmo-public}}}

\newcommand{\orcidauthor}[3]{\author{\href{http://orcid.org/#1}{#2$^{#3}$}}}

\providecommand{\apjs}{ApJS}

\shorttitle{The New GIZMO}
\shortauthors{Hopkins et al.}

\begin{document}

\title{\vspace{-0.8cm}A Performance-Portable, GPU-Accelerated Release of the \GIZMO\ Code for Multi-Physics Astrophysical Simulations\vspace{-1.5cm}}

\orcidauthor{0000-0003-3729-1684}{Philip F.~Hopkins}{1,*}
\orcidauthor{0000-0002-1655-5604}{Michael Y.~Grudi\'c}{2}
\orcidauthor{0000-0001-8867-5026}{Ulrich P.~Steinwandel}{3} 
\orcidauthor{0000-0003-1257-5007}{Iryna S.~Butsky}{4}
\orcidauthor{0009-0002-8417-4480}{Jaeden Bardati}{1}
\affiliation{$^{1}$TAPIR, Mailcode 350-17, California Institute of Technology, Pasadena, CA 91125, USA}
\affiliation{$^{2}$Center for Computational Astrophysics, Flatiron Institute, 162 Fifth Avenue, New York, NY 10010, USA}
\affiliation{$^{3}$Max Planck Institute for Astrophysics, Karl-Schwarzschild-Str. 1, 85748 Garching, Germany}
\affiliation{$^{4}$Kavli Institute for Particle Astrophysics \&\ Cosmology and Department of Physics, Stanford University, Stanford, CA 94305, USA}

\thanks{$^*$E-mail: \href{mailto:phopkins@caltech.edu}{phopkins@caltech.edu}},

\begin{abstract}
We present a major new release of the publicly-available \GIZMO\ multi-physics simulation code. The original \GIZMO\ inherited underlying machinery from \GADGET\ with architectural choices appropriate for the early 2000s. We describe a ground-up rewrite of the code for performance-portability across heterogeneous (CPU+GPU) architectures in the exascale era, preserving \GIZMO's flexibility in numerical methods and physics. The code is rewritten in C++ and parallelized at every level, using \KOKKOS\ to dispatch to different backends, and has been specifically optimized for extreme dynamic-range, massively multiphysics problems. We have redesigned the gravity tree, domain decomposition, neighbor searches, and every physics operation in the code around new data structures and a multiple-dispatch model that selects on-the-fly between schemes, thread/team/wave structures, CPU/GPU, and other backend options, based on the workload and loop structure, to flexibly accommodate simulations with deep timestep hierarchies (where some steps have just a few active elements, while others have billions). We describe a number of algorithmic accelerations further designed to optimize these problems, and show how these can give effective acceleration factors up to $\sim 10^{9}$. We demonstrate strong and weak scaling to thousands of GPUs, and show that the new code is accelerated substantially relative to legacy \GIZMO, even running on the same hardware on extremely imbalanced multi-physics production problems with a range of timesteps exceeding $\sim10^{8}$. The new code is fully public and open-source, including {every} physics module. We also describe many User Interface improvements and a completely new ``one-click'' python test-problem and analysis suite with $\sim100$ multiphysics tests and initial-condition builders. The port is physics-complete: we summarize modules for MHD and plasma physics, general relativity, multi-fluid and multi-temperature systems, cosmic rays, particle-in-cell, dust/particulate dynamics, turbulent transport, multiple non-equilibrium thermochemical libraries, radiation and neutrino transport/coupling, arbitrary (including Helmholtz/ANEOS/tabulated/multi-material) equations-of-state, nuclear reaction networks, solid-body physics, elastic and plastic dynamics with damage/porosity/fracture models, galactic and semi-resolved star formation and stellar feedback (including FIRE), resolved sink-particle star formation (including STARFORGE), black hole and sink-particle growth and feedback, particle dark-matter models, different cosmologies, and more. 
\end{abstract}


\maketitle

\section{Introduction}
\label{sec:intro}

The defining feature of much of modern computational astrophysics is the need to follow many physical processes, spanning enormous dynamic range in space and time, with no clean separation of scales. Star and planet formation, galaxy formation, the dynamics of black holes and compact objects, the magnetized multi-phase interstellar and circumgalactic media, and a host of related problems all require codes that can flexibly combine adaptive (super-Lagrangian) resolution, multiple coupled physics modules (self-gravity, magnetohydrodynamics, radiation, cosmic rays, non-equilibrium thermochemistry, and more), and numerical methods chosen to suit the problem at hand. The increasing recognition that ``which physics'' and ``which numerical method'' are themselves problem-dependent choices has driven the development of codes built around flexibility and modularity rather than a single fixed solver.

\GIZMO\ \citep{hopkins:gizmo} is one widely-used example of such a code. Introduced primarily to enable the mesh-free finite-mass (MFM) and finite-volume (MFV) Lagrangian Godunov methods for hydrodynamics and magnetohydrodynamics \citep{hopkins:gizmo,hopkins:mhd.gizmo,hopkins:cg.mhd.gizmo}, while retaining a range of smoothed-particle-hydrodynamics (SPH) and Cartesian finite-volume options within a common framework, \GIZMO\ has since grown to incorporate a vast range of additional physics. It is the engine of large collaborative projects including \FIRE\ \citep[galaxy formation;][]{hopkins:2013.fire,hopkins:fire2.methods,hopkins:fire3.methods} and \STARFORGE\ \citep[star formation;][]{grudic:starforge.methods}, and is in production use across astrophysics on problems ranging from planetary structure to protostellar-disk dynamics to black hole accretion to particle-dark matter cosmology (as well as some engineering applications of solid-body physics outside of astronomy), with $>1000$ publications to date using the code.

\GIZMO\ is, however, now more than a decade old, and the landscape of high-performance computing has changed fundamentally in that time. Most of the leadership-class computing capacity available to the field --- and essentially all of the new capacity arriving with the exascale transition --- is now delivered by GPUs and other accelerators rather than by general-purpose CPUs, on increasingly heterogeneous node architectures. Moreover, ``under the hood,'' the core of the original \GIZMO\ --- the gravity tree, neighbor finding, and domain decomposition --- was built directly on the \GADGET\ tree-particle-mesh code \citep{springel:gadget,springel:gadget.public.release.paper}, and through much of \GIZMO's early development a heavy emphasis was placed on backwards-compatibility with older \GADGET\ data formats and conventions. As a result, core parts of the code remained tied to architectural choices that made excellent sense for the distributed-memory, CPU-only clusters of the early 2000s, but that map poorly onto modern accelerated hardware (where, for example, the cost of thread contention, of host-device data movement, and of irreducibly serial communication patterns can dominate the wall-clock). Realizing the potential of current and next-generation machines requires {\em performance-portable} codes: codes able to run efficiently across CPU and GPU backends from different vendors, from a single maintainable source, without sacrificing the physical and numerical flexibility that makes them scientifically useful in the first place.

This paper introduces a major new release of \GIZMO. Our intent is {\em not} to re-describe every algorithm or architectural choice in the code --- the great majority of the numerical methods and physics modules have been documented in detail in dedicated methods papers, which we cite throughout --- but rather to describe what is {\em new and changed}: the architectural redesign for performance-portability (\S~\ref{sec:architecture}), the algorithmic accelerations for extreme-dynamic-range problems (\S~\ref{sec:opt}), the new test-problem and user interfaces (\S~\ref{sec:interface}), and the now-public set of physics and numerical modules available ``out of the box,'' including several substantial packages described here for the first time (\S~\ref{sec:physics}). In \S~\ref{sec:performance} we present illustrative test problems and performance scalings, and we summarize in \S~\ref{sec:summary}. Throughout, our goal is to give prospective users a clear picture of the code's capabilities and a pointer to where and how each is implemented. The code itself, with its documentation, User Guide, and test suite, is public.\footnote{\gizmourl}

\begin{table*}
\trefreset
\centering
\caption{High-level summary of the core numerical methods, parallelization, and architecture of the new GIZMO (\S~\ref{sec:architecture}--\ref{sec:opt}). Columns summarize representative (non-exhaustive) options and example references (not complete) where the implementation is documented. The physics modules built on top of this framework are cataloged separately in Tables~\ref{tbl:plasma}--\ref{tbl:cosmo}. Reference numbers are keyed to the list below the table; \thiswork\ marks components first described in this paper.}
\label{tbl:methods}
\footnotesize
\begin{tabular}{H{0.20\textwidth} P{0.64\textwidth} P{0.08\textwidth}}
\hline\hline
Area & Options & Ref(s). \\
\hline
\multicolumn{3}{l}{\em Hydrodynamic \&\ MHD solvers} \\
\quad Mesh-free Godunov & MFM (fixed-mass) and MFV (finite-volume) Lagrangian methods & \tref{hopkins:gizmo} \\
\quad SPH & pressure-energy and density-entropy SPH, CRK-SPH, dissipation switches & \tref{cullen:2010.inviscid.sph,hopkins:gizmo,hopkins:lagrangian.pressure.sph,frontiere:2017.crksph.reproducing.kernel.corrections.restore.linear.consistency.sph} \\
\quad Fixed grid & Cartesian finite-volume Godunov, with fixed or boosted or shearing grids & \tref{hopkins:gizmo,deng:2019.mri.turb.sims.gizmo.methods} \\
\quad Kernels & cubic/quartic/quintic spline, Wendland C2/C4/C6, quadratic & \tref{hopkins:gizmo,dehnen.aly:2012.sph.kernels} \\
\quad Riemann/limiters & exact + HLLC solvers, Kurganov-Tadmor flux, slope-limiter tiers & \tref{hopkins:gizmo,panuelos:gizmo.kd.methods} \\
\quad Relativity & relativistic (SR+GR) HLL and HLLC solvers for MFM/MFV/fixed-grid & \tref{mignone:2006.relativitistic.hll.solvers,lupi:2022.gr.gizmo} \\ 
\hline
\multicolumn{3}{l}{\em Vlasov (6+1) dimensional continuum solvers} \\
\quad Arbitrary type & 6D Vlasov on Lagrangian mesh with adaptive basis-function $f({\bf v}\,|\,{\bf x},\,t)$, any collisionality & \tref{hopkins:2026.vlasov.cbe.solver.gizmo.for.collisionless.systems} \\ 
\quad On-fluid cells & represent $f({\bf v}\,|\,{\bf x}_{\rm fluid},\,t,\,s_{i})$ for species $s_{i}$ (e.g.\ dust, radiation) on fluid mesh & \tref{hopkins:2026.vlasov.cbe.solver.gizmo.for.collisionless.systems} \\
\hline
\multicolumn{3}{l}{\em Mesh structure, boundaries, and refinement} \\
\quad Dimensionality & 1D, 2D, or 3D simulations, arbitrary box aspect ratios & \tref{hopkins:gizmo.public.release} \\
\quad Mesh construction & built-in glass or desired pressure/density profile construction & \tref{hopkins:gizmo} \\
\quad Mesh motion & arbitrary: e.g.\ Lagrangian, fixed, prescribed mesh motion, regularized, glass & \tref{hopkins:gizmo.public.release,duffell:2014.smooth.moving.mesh.motion} \\
\quad Refinement & adaptive element split/merge; super-Lagrangian (hyper-)refinement & \tref{daa:20.hyperrefinement.bh.growth,hopkins:fire3.methods,hopkins:superzoom.overview} \\
\quad Boundaries & open, periodic, reflecting, inflow/outflow, shearing-box & \tref{deng:2019.mri.turb.sims.gizmo.methods,lee:2022.dust.ring.planet.form.traps.sims} \\
\hline
\multicolumn{3}{l}{\em Gravity} \\
\quad Tree & Barnes-Hut + relative-opening hybrid criterion; randomized tree; LET & \tref{hopkins:gizmo,grudic:2021.accelerating.hydro.with.adaptive.force.updates},\thiswork \\
\quad Long-range & particle-mesh (PM); nested high-res PM; periodic/non-periodic & \tref{hopkins:gizmo,springel:2021.gadget4.fmm.hierarchical.timestep.domain.split.by.timebin.public.code} \\
\quad Softening & adaptive (gas \&\ all types); tidal-tensor adaptive softening & \tref{hopkins:tidal.softening} \\
\quad Few-body & 4th-order Hermite; direct summation where desired & \tref{grudic:starforge.methods} \\
\quad External fields & analytic/Keplerian/point-mass potentials; spherical solver & \tref{hopkins:gizmo,lane:2022.turbcloud} \\
\quad General relativity & background Kerr metrics with MFM/MFV hydro & \tref{lupi:2022.gr.gizmo,fedrigo.lupi:2025.grmhd.gizmo} \\ 
\hline
\multicolumn{3}{l}{\em Parallelization \&\ performance-portability} \\
\quad Language & modern C++ (from legacy C99) & \thiswork \\
\quad Device portability & KOKKOS single-source $\to$ CPU/GPU (CUDA+HIP-capable) & \tref{trott:2022.kokkos.3.programming.model.exascale.era} \\
\quad Multi-level & MPI (rank) + OpenMP (host) + KOKKOS (device) + vectorization; data+task & \thiswork \\
\quad Domain decomposition & Peano-Hilbert space-filling curve; new work-based balancing; light/full & \tref{springel:gadget}, \thiswork \\
\quad Gravity communication & locally-essential tree (LET); batched exchange & \thiswork \\
\quad Neighbor search & device-resident bounding-volume hierarchy; tree; reused lists & \thiswork \\
\hline
\multicolumn{3}{l}{\em Multiple-dispatch \&\ timestep acceleration} \\
\quad Large-$N_{\rm a}$ path & bulk device-parallel kernels over the active set & \thiswork \\
\quad Small-$N_{\rm a}$ path & request-based; no global $\mathcal{O}(N)$ state; no ghost import; lazy drift & \thiswork \\
\quad Drift accuracy & higher-derivative (jerk); element/tree/domain drift; expanded dynamic-covering & \tref{grudic:2021.accelerating.hydro.with.adaptive.force.updates},\thiswork \\
\quad Tidal criteria & tidal-tensor adaptive softening \&\ timestep & \tref{hopkins:tidal.softening,grudic:2020.tidal.timestep.criterion} \\
\quad Time dilation & continuous space-time ``stretch'' of quasi-steady subregions & \tref{hopkins.most:2025.time.dilation.methods.extreme.timestepping} \\
\quad Sub-cycling & RT/CR/(hydro) sub-steps; super-timestepping of diffusion & \tref{hopkins:gizmo.diffusion,hopkins:m1.cr.closure} \\
\hline\hline
\end{tabular}
\treflegend
\end{table*}

\begin{figure}
\centering
\includegraphics[width=0.99\columnwidth]{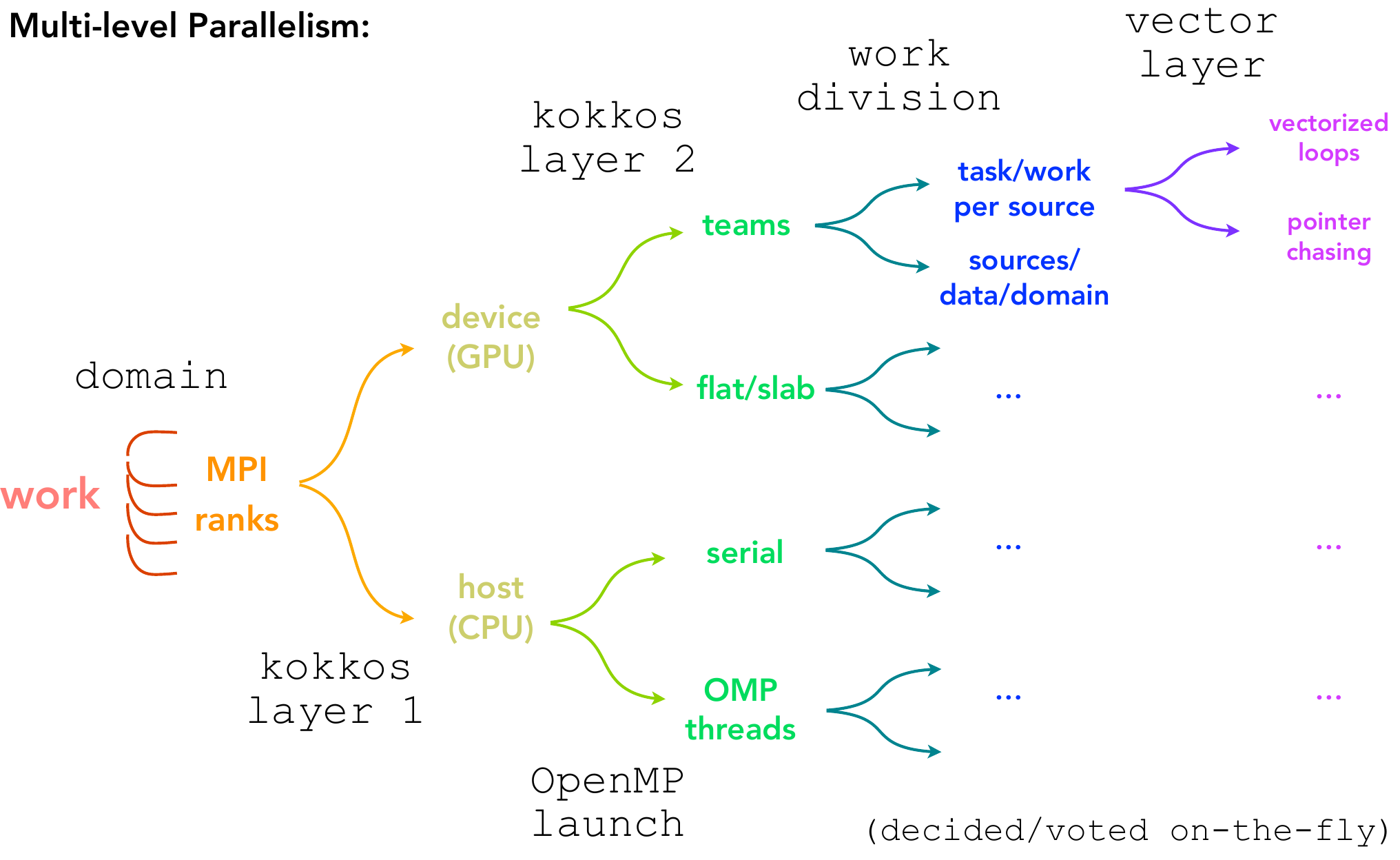}
\caption{Illustration of the multi-level parallelism in GIZMO (\S~\ref{sec:arch:parallel}). Data and work are parallelized via domain decomposition over distributed message-passing (MPI) ranks. For a given physics computation (e.g.\ cooling, gravity, hydrodynamics), the ranks decide whether to route to CPU or GPU, and within those whether to assign work serially or to parallel threads (OpenMP on CPU or waves/fronts on GPU), and whether each thread works on a set of active elements or whether teams split the work or tasks for a given element. At the deepest level lives vectorization and efficient pointer structures. For high-dynamic range, multi-physics problems, there is not one ``optimal'' or ``fastest'' path here. Instead ranks decide based on the loop structure and workload and imbalance which path to take. This can be independent per-rank, or (if the loop requires synchronization) ranks ``vote'' to decide a global strategy for that loop, for that timestep.
\label{fig:parallelism}}
\end{figure}

\section{Core Architectural Choices}
\label{sec:architecture}

\subsection{Modular, multi-physics, multi-solver flexibility}
\label{sec:arch:mod}

The guiding philosophy of \GIZMO\ is unchanged: the code is built to be modular and flexible, both in the physics it can include and in the numerical methods it employs. A user selects, at compile- and run-time, the hydrodynamic solver (any of the mesh-free MFM/MFV Godunov schemes, several SPH formulations, or Eulerian finite-volume methods), the gravity solver and its options, and an essentially arbitrary combination of physics modules (\S~\ref{sec:physics}). The same initial condition --- for instance, a simple driven-turbulence box --- can thus be transformed into a wide variety of different simulations, for example: pure-hydro; magnetohydrodynamics (MHD); radiation-hydrodynamics (RHD); cosmic-ray or dust Particle-In-Cell [PIC] or MHD-PIC; explosive nuclear burning; multi-fluid (e.g.\ ion-neutral or self-interacting/fluid dark matter--baryon) interactions; particulate dynamics; non-equilibrium thermochemistry; or multi-physics self-gravitating problems like galactic star or supermassive black hole formation or individual star or binary or planet or moon formation. What has changed is the machinery beneath this interface, summarized in Table~\ref{tbl:methods} and described below.

\subsection{A physics-complete port in modern C++ \&\ KOKKOS}
\label{sec:arch:cpp}

The physics kernels have been ported preserving their fundamental assumptions, physics, and numerical discretizations essentially identically, module-by-module, from the legacy code, modulo debugging, refactoring, and optimization. There is no physics ``left behind'': every module that ran under the legacy development version of \GIZMO\ runs under the new version, and the two are validated against one another (\S~\ref{sec:performance}).

The code is rewritten in modern C++ (replacing the legacy C99 implementation), with all performance-critical kernels expressed through the \KOKKOS\ performance-portability library \citep{edwards:2014.kokkos.performance.portability.manycore.polymorphic.memory,trott:2022.kokkos.3.programming.model.exascale.era}, which compiles the {\em same} source to either multi-threaded CPU or GPU device backends (e.g.\ CUDA, HIP and other backends). The relevant kernels --- tree walks, neighbor finding, hydrodynamic and MHD flux computations, gravity, cooling, and the various physics couplings --- are written once, as parallel patterns over portable data layouts, and dispatched to the appropriate hardware for the machine at hand, rather than maintained as separate CPU and GPU code paths. A corollary is that the new code minimizes its dependence on external libraries that are not themselves performance-portable: the \KOKKOS\ layer abstracts over the vendor-specific device APIs, so that the physics kernels contain no vendor-specific code, and the remaining external solver dependencies (e.g.\ sparse linear-algebra packages used by certain elliptic solvers) are modular and isolated. The caller forms have been refactored throughout the code for thread-safety.

\subsection{Multi-level domain \&\ task-based parallelism}
\label{sec:arch:parallel}

Parallelism is now expressed at several distinct levels (vs.\ legacy \GIZMO, restricted to 1-2 CPU-only levels), as illustrated in Fig.~\ref{fig:parallelism}.
Distributed-memory message passing (MPI) handles ``top-level'' communication between nodes and ranks, with the domain partitioned across ranks. 
Shared-memory multi-threading (OpenMP, via the \KOKKOS\ backend) handles parallelism within a node on the host. And on-device \KOKKOS\ kernels handle the bulk of the floating-point work, executed on the GPU where one is present and on the host CPUs otherwise. 
Within a \KOKKOS\ (OpenMP or device) call, there are multiple levels of parallelism: both data and task-based parallelism leveraged within the same loop via \KOKKOS\ league/team/thread groups. And at the deepest level, critical high-use kernel pathways have been explicitly vectorized and restructured for modern architectures. 

The top-level parallelism is fundamentally domain/data-driven for most tasks (though not all: some exceptions, like large global matrix operations, are now task-based): the domain being partitioned across ranks means different ranks ``own'' different elements (particles/cells). Global task-based parallelism is inefficient for high-dynamic range multiphysics problems of greatest interest: causality means no timestep and almost no loop can proceed ahead of a prior one (all depend on variable updates from the prior loop, for all interacting elements). Expensive loops (e.g.\ thermochemistry) are often so because of iterative convergence over state variables; the task dependency graph essentially forces data-based parallelism there. However some expensive loops (e.g.\ gravity walk, neighbor-finding, hydrodynamic fluxes) are so because of large work-per-source/active element, especially on highly-imbalanced, intermediate-sized timesteps, which cannot fill the device with an active element number much larger than the number of threads/lanes available. In these cases, the dispatch to leagues/teams/threads breaks up a top-level loop (say, the gravity walk) into teams that each handle a group of sources/walkers, but the work itself for a single source or target is then divided into tasks assigned to threads among the team (e.g.\ each walking from a different topnode in parallel for a given source, or each handling a different subset of neighbors in flux computation), to parallelize the work.

In the typical accelerated configuration, the host increasingly plays the role of a memory manager, inter-rank communication broker, and dispatch engine, while the core numerical operations execute on the device. The multiple-dispatch system (\S~\ref{sec:opt:dispatch}), however, makes it so that core operations can fall back to executing on the host whenever that is more efficient --- which, as we discuss below, is frequently the case for the steps with very few active elements that dominate deep adaptive-timestep hierarchies.

\begin{figure}
\centering
\includegraphics[width=\columnwidth]{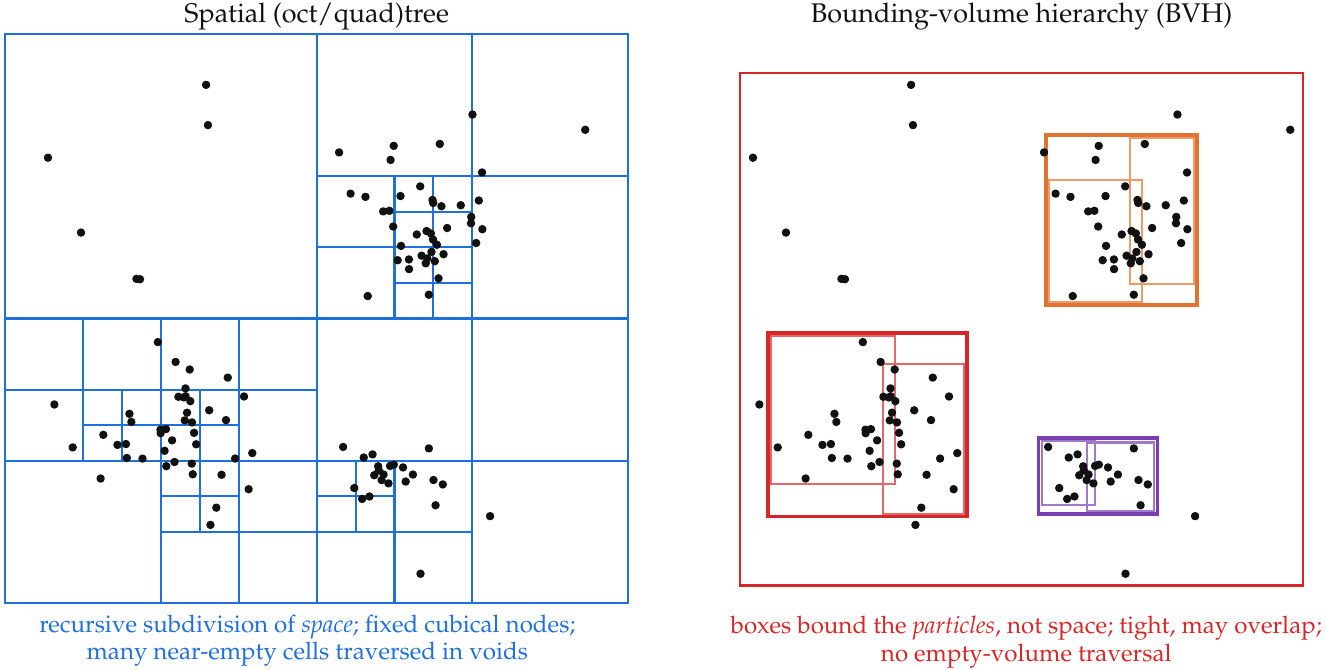}
\caption{How the device-resident bounding-volume hierarchy (BVH; \S~\ref{sec:arch:tree}) differs from a classical spatial (oct/quad)tree. {\em Left:} a spatial tree recursively subdivides {\em space} into fixed cubical nodes, so that voids contain many near-empty cells that must still be traversed. {\em Right:} the BVH instead builds (possibly overlapping) bounding boxes around the {\em elements}, hugging the actual matter distribution and avoiding empty-volume traversal. 
\label{fig:bvh}}
\end{figure}

\subsection{Domain decomposition, tree, and neighbor search}
\label{sec:arch:tree}

In older versions of \GIZMO, the domain decomposition and global tree were all strictly tied to one another, with fundamental structure inherited from \GADGET-3 \citep{springel:gadget} by way of {\small P-GADGET} \citep{hopkins:lagrangian.pressure.sph}: the same tree was used for gravity and neighbor-finding, its builds were strictly tied to domain decompositions, and any amendments (e.g.\ re-sorting the Peano-Hilbert curve, refining or de-refining the mesh, adding/removing elements) involved a full teardown-and-rebuild. These have been completely rebuilt and divorced from one another in the new \GIZMO.

Domain decomposition remains based on a Peano-Hilbert space-filling curve (SFC), preserving the locality and adaptivity properties that make this approach effective, but the underlying domain data structures have been rebuilt. The domain weights used for the work computation and balancing, the memory estimation used for memory load-balancing, the structure/sizing of the ``chunking'' of the SFC, and the exchange operation itself are completely rewritten, optimized to better reflect demands of highly-inhomogeneous domains. The code now distinguishes a ``lightweight'' versus ``full'' domain decomposition: the lightweight decomposition moves existing chunks of the SFC between domains and re-assigns new structures created by refinement/de-refinement. Full decompositions rebuild the SFC and re-allocate the full memory for elements, called when either SFC topology has changed sufficiently or memory demands exceed existing allowances for element data. Users can also specify more-frequent decompositions. The real value of lightweight decomposition is on hybrid architectures with managed/shared memory and no hardware coherence, where it avoids the destruction of residency and cached data. The domain decomposition can also optionally be explicitly split by active timebin-level, as in \GADGET-4 \citep{springel:2021.gadget4.fmm.hierarchical.timestep.domain.split.by.timebin.public.code}. 

The tree in \GIZMO\ is the default ``long range force engine,'' including gravity but also some radiation modules (e.g.\ OTVET, LEBRON, TREECOL, and HEALPIX schemes, all implemented), optional long-range dark-sector forces, and many other options. It is no longer strictly tied to either domain-decomposition or neighbor-finding: a new decomposition necessarily triggers a new tree, but users can rebuild the tree at a higher frequency if desired. Between builds the tree is drifted as in prior \GIZMO\ versions but the drift uses an improved cover-accounting that reduces energy conservation errors on drift steps by an order of magnitude. If the tree is drifted too far (e.g.\ elements drift out of nodes owned by their domain, or relative force errors exceed a certain threshold), a new treebuild is automatically triggered. The tree itself is reorganized around a locally-essential tree (LET): the information from remote ranks needed to compute local forces is gathered and exchanged in a structured, batched fashion at the start of the build step, replacing the legacy iterative export-and-import loop in which each rank repeatedly requested remote tree nodes on demand. This restructuring is far better suited to the bulk, latency-hiding communication patterns that accelerated architectures reward. This trades some additional build cost for enabling multi-level parallelism in the tree walk (\S~\ref{sec:arch:parallel}). The tree has also been rewritten from an array-of-structures to a structure-of-arrays, with ``bucket leaves'' containing a specified terminal element number (rather than every terminal leaf being single-element), more amenable to highly multi-threaded work; and the walk can be performed for ``packets'' of spatially-adjacent active elements at once, which share a single traversal while each retains its own opening decisions and force accumulation.

Neighbor finding -- needed for any short-range operators, defining the effective mesh/volume partition, adaptive force softening, feedback coupling, fluid dynamics, and many other physics modules -- is now performed by default through a device-resident spatial search structure: a bounding-volume hierarchy (BVH) built on the sorted element distribution. Unlike a classical spatial (oct)tree, which recursively subdivides {\em space} into fixed cubical nodes (so that voids are filled with near-empty cells that must still be traversed), the BVH builds bounding boxes around the {\em elements}, hugging the actual matter distribution and avoiding empty-volume traversal (Fig.~\ref{fig:bvh}). The import of ``ghost'' elements from neighboring domains is handled either by bulk overlap-based exchange or by explicit per-element request, as appropriate to the operation, and neighbor lists are built once per step on the device and reused across the multiple physics operators that need them, rather than rediscovered for each. The multi-dispatch system does give users the option to default to neighbor-finding through other mechanisms, including legacy-\GIZMO-style tree-based discovery.

\subsection{Memory management}
\label{sec:arch:mem}

In older \GIZMO, users needed to specify various memory parameters to pre-allocate sizes of buffers and pre-reserve a maximum element allowance from the domain decomposition. In the new code, users can still pre-specify these memory blocks if desired, but the code is designed to flexibly make best use of available memory. The memory management works cross-rank on a given compute node or physical connected-memory unit. In previous \GIZMO, all MPI ranks had equal shares of memory available, even if some had far lower memory load (owing to the domain decomposition); in the modern code ranks on a node can claim memory from the physical pool and relinquish it as needed. Temporary (e.g.\ communication and data-transfer) buffers are allocated based on available memory with auto-chunking where possible. Import overhead for quantities like ghost elements, or space for creation of new elements via refinement, is dynamically allocated from available memory (with an appropriate exit if the problem simply requires more memory than the total available). On hybrid systems with managed memory and memory preference, those preferences default to selection based on the dominant access pattern.

\subsection{A development code}
\label{sec:arch:dev}

We emphasize a key point of \GIZMO's philosophy: the development version of the code is exactly that --- a {\em development} code, not a proprietary one. The primary repository is the live development branch, but this is fully public and open-source, maintained on standard version-control repositories (e.g.\ GitHub and BitBucket)\footnote{The git versions (preferred) are available at: \giturl \ . The BitBucket (deprecated) repository at \biturl\ .}. The ``public'' release of \GIZMO\ is maintained as a stable copy of the main branch, updated periodically as development modules are sufficiently stress-tested and documented so that they can be recommended for wider use. Users who desire a stable, well-tested, and slowly-varying codebase are encouraged to use the public/stable codebase, while the development line moves forward with experimental modules. We stress that the full set of modules which were once non-public/closed in earlier versions of \GIZMO\ (e.g.\ some FIRE physics modules) are now fully open-source.

\section{Optimization for Extreme Dynamic Range}
\label{sec:opt}

Many of \GIZMO's target applications are characterized by extreme dynamic range not only in space but in time: deep, locally-adaptive (power-of-two hierarchical) timestep distributions in which a tiny fraction of the elements (those in the densest, fastest-evolving regions) are active on most timesteps, while the bulk of the domain sits idle (Fig.~\ref{fig:timestepping}). 
In real problems, element timesteps might span a dynamic range of $\gg 2^{40} \sim 10^{12}$ and spatial/mass resolution a range $\sim 10^{9}-10^{25}$, with the largest steps processing a total number $N_{\rm total} \sim 10^{10}-10^{12}$ of resolution elements while the smallest steps feature $N_{\rm a} \sim \mathcal{O}(1)$ active elements \citep[e.g.][]{hopkins:superzoom.overview,hopkins:superzoom.disk,hopkins.most:2025.time.dilation.methods.extreme.timestepping}. 
Efficiency on such problems can be governed by the least-efficient level(s) of the timestep hierarchy, so the code must be able to handle all levels flexibly, and many of the optimizations in \GIZMO\ are targeted directly at this problem class.

\subsection{Inherited and updated infrastructure}
\label{sec:opt:infra}

\GIZMO\ already supported flexible domain decomposition with on-the-fly load balancing, hybrid tree-particle-mesh gravity with multiple nested PM levels for the long-range force, individual adaptive timestepping, and related machinery; these are retained. 
The revised structure of the domain decomposition and its chunking and balancing (lightweight domains and auto-parsing the SFC to subsegments), the LET tree (avoiding import/export operations on small steps) and other revised tree structures designed for faster bulk descent, and the separated domain-tree-neighbor structures described in \S~\ref{sec:arch:tree} are all designed to improve performance on smaller-$N_{\rm a}$ steps where a full-rebuild (with $\mathcal{O}(N_{\rm total})$ cost) is prohibitive. 
The on-the-fly load balancing weights by the {\em actual} measured computational work per element rather than by element count or by gravity work alone --- an increasingly important distinction as gravity becomes a smaller fraction of the total cost in multi-physics runs dominated by radiation, cosmic-ray, or thermochemical updates --- and continues to be refined for the most strongly inhomogeneous, multi-physics workloads.


We have also improved the accuracy of the drift operations used to advance inactive elements and tree nodes between their active steps, retaining higher time-derivative information (e.g.\ the time derivative of the gravitational acceleration, or ``jerk'') so that the predicted positions and moments used on a given step are more accurate, and the (expensive) full rebuild/walk/computation of these structures can be deferred more aggressively \citep{grudic:2021.accelerating.hydro.with.adaptive.force.updates}. Many of the architectural updates to the domain, tree, neighbor-finding, and parallelism in \S~\ref{sec:architecture} target this regime as well.

\subsection{Arbitrary mesh motion \&\ (de)refinement}
\label{sec:opt:refine}

As in prior versions, \GIZMO\ supports arbitrary problem-specific mesh motions. Default options include: Lagrangian methods like SPH \citep{monaghan:1992.sph.review,springel:2010.sph.review}; methods where mesh-generating points (MGPs) move with the fluid like MFM \citep{hopkins:gizmo} or MFV \citep{gaburov:2011.meshless.dg.particle.method,hopkins:gizmo}; non-moving fixed Eulerian grids; rectilinear or spherical inflow/outflow (contracting/expanding) MGPs \citep{duffell.macfadyen:2013.jet.code.radially.moving.mesh.resolves.rt.in.relativistic.fireball}; cylindrical differentially rotating MGPs akin to {\small DISCO} \citep{duffell:2012.disco.method.protoplanetary.disk,duffell:2016.disco.code.disks}; locally-smoothed pseudo-Lagrangian MGP motion \citep{duffell:2014.smooth.moving.mesh.motion,mocz:2015.mesh.regularization.reduce.moving.mesh.grid.noise}; glass-generating MGPs, and more. 

In addition, arbitrary dynamic mesh (de)refinement is now supported: users can specify a desired ``target resolution'' which is a single function evaluated by individual elements, and the mesh resolution (spatial and/or mass) is refined (via splitting the cell in two) or de-refined (via merger with the least-massive eligible/not already ``claimed'' neighbor-cell), when a cell mass is outside of some (default factor $\sim 2$) tolerance above/below this target resolution. The algorithm follows \citet{hopkins:superzoom.overview}: binary (de)refinement ensures all conserved quantities remain conserved to machine precision, the local mesh is regenerated/repaired in-situ, the new domain+tree algorithms allow on-the-fly insertion of new elements (repair/update of the tree+active lists) rather than forcing a rebuild, divided cells have their centers-of-mass placed at equal half-cell-apart distances along the axis corresponding to the least-densely-sampled cardinal axis of the local MGP weighted moment tensor \citep[defined in][]{hopkins:gizmo} projected onto the plane perpendicular to the MGP density gradient (to avoid creating spurious gradients), with the new cell and neighbors activated immediately. Pre-built options include power-law mesh refinement around the coordinate origin (e.g.\ logarithmic-style meshes), or as a function of distance to an arbitrary set of user-defined ``target'' elements (which can be pure numerical constructs, or represent physical objects like stars/planets/compact objects), shock-refinement, Jeans refinement (forcing the local Jeans mass to be resolved by some target number of cells), and several others.

\begin{figure*}
\centering
\includegraphics[width=0.92\textwidth]{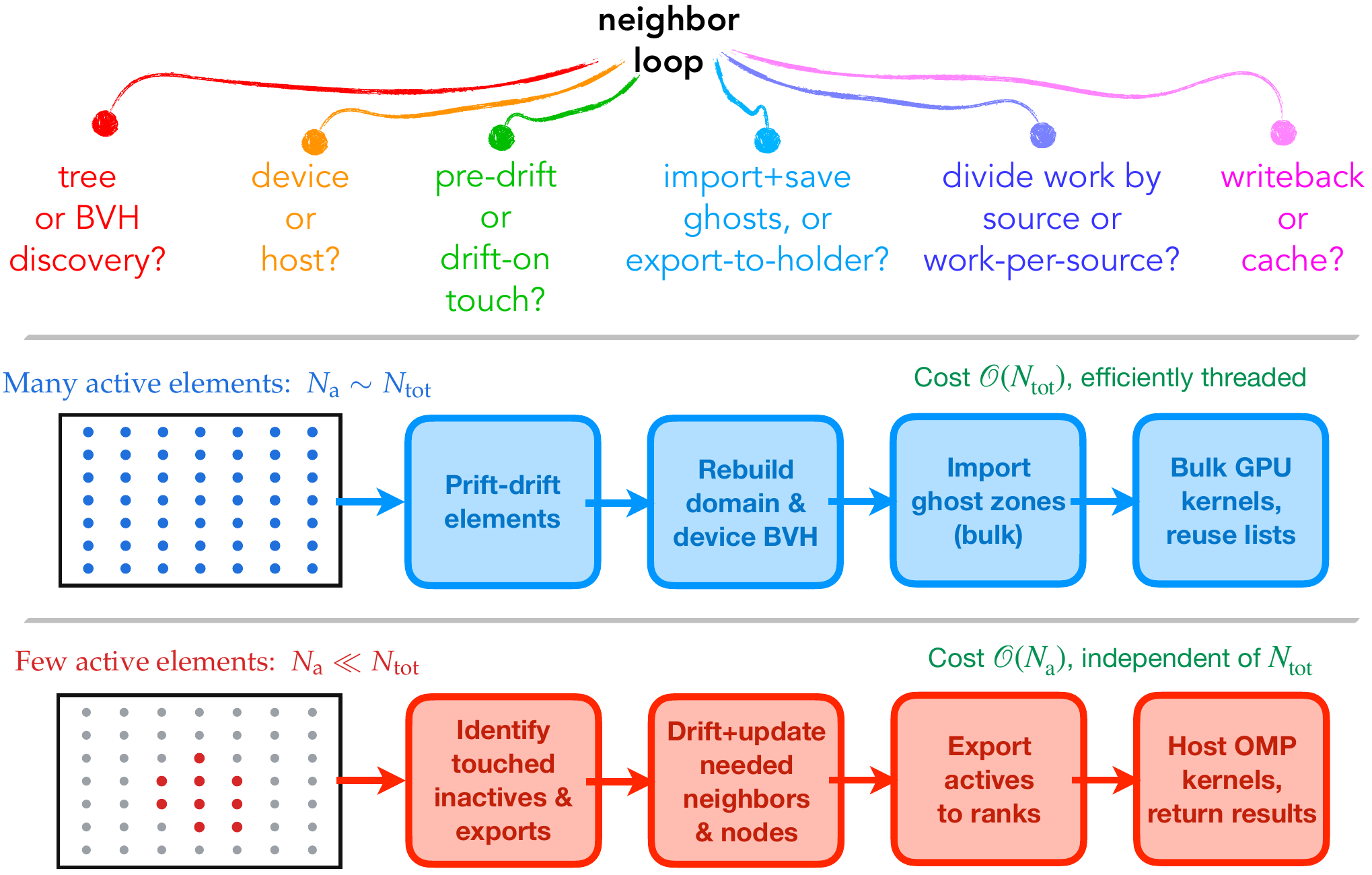}
\caption{The multiple-dispatch model for neighbor loops (\S~\ref{sec:opt:dispatch}). 
{\em Top:} Illustration of the algorithmic and parallelism choices a rank must make in a given neighbor loop. 
{\em Middle:} Example path on a step where a large fraction of elements is active ($N_{\rm a}\sim N_{\rm tot}$). The code bulk pre-drifts to synchronize elements, re-builds the domain decomposition and device-resident neighbor tree, imports ghost zones in bulk, and dispatches the physics operators as bulk data-parallel GPU kernels over the active set, reusing neighbor lists across operators. 
{\em Bottom:} On a deep sub-step where only a handful of elements is active ($N_{\rm a}\ll N_{\rm tot}$; e.g.\ the dense central region of an adaptive run), the active elements instead export their requirements to the ranks owning their neighbors, the work is performed on the host against lazily-drifted local data, and results are returned --- never building or traversing any global $\mathcal{O}(N_{\rm tot})$ structure, so the cost scales with $N_{\rm a}$ rather than $N_{\rm tot}$. 
The code selects between the two per-operation and per-step.
\label{fig:dispatch}}
\end{figure*}

\subsection{Multi-dispatch parallelism}
\label{sec:opt:dispatch}

A major optimization for extreme-dynamic-range and multi-physics problems is the flexible multiple-dispatch system (see also \S~\ref{sec:architecture}) now built into every loop in \GIZMO, and illustrated in Fig.~\ref{fig:dispatch}. Most of the work and time in \GIZMO\ is spent in a series of loops over some active/source set of per-rank size $N_{\rm a}$ (which can vary dramatically between timesteps, with individual adaptive timestepping). These loops mostly break into one of three categories: strictly-local loops (each source update depends only on quantities saved in that source element; e.g.\ cooling, drift, chemistry, stellar evolution for sinks, etc.); neighbor loops (sources depend on a compact set of short-range neighbors; e.g.\ mesh construction, gradients, fluid fluxes, ``feedback'' or other source deposition onto the grid, sink accretion, multi-fluid cross-terms, etc.); or global loops (sources depend on a non-local set of elements; e.g.\ self-gravity, some radiation treatments, long-range fifth-force models, etc.). The key recognition is that there is no single always-optimal parallelization strategy or algorithm, and the strategy for minimizing wall-clock time to completion of a given loop can depend qualitatively on $N_{\rm a}$ as well as the loop type and specific physics or algorithmic details of the loop (e.g.\ whether it iterates). 

For example, when $N_{\rm a}$ is large -- a substantial fraction of the domain is active -- it pays to amortize global work. The code pre-drifts the tree and all elements, can (re)build the domain decomposition and tree, constructs the device-resident neighbor structure, and imports re-used ghost elements, then dispatches physics operators as bulk data-parallel kernels over the active elements, reusing the neighbor lists across the multiple operators that need them in certain neighbor loops. Assuming the device has some number of available lanes $N_{l}$, if $N_{\rm a} \gg N_{l}$, the device is well-utilized with pure data-based parallelism (each lane handling its own list of sources). In intermediate-sized timesteps, the cost/benefit of some of the above steps changes. Rather than pre-drift everything, a pre-sweep (paying a new cost, but one that scales as $\mathcal{O}(N_{\rm a})$ rather than $\mathcal{O}(N_{\rm total})$) identifies the elements/nodes that will be touched and then just those are drifted. Tree and domain are amended/drifted rather than rebuilt. And the device dispatch with $N_{\rm a} < N_{l}$ divides the per-active work (where possible) into tasks that can be spread among the lanes to fill the device (see \S~\ref{sec:arch:parallel}). 

When $N_{\rm a}$ is too small (e.g.\ deep substeps with a few active), no amount of task-based parallelism can fill the device. On most modern hybrid machines, a single thread on the GPU is order-of-magnitude slower in clock speed than the same thread on host CPU. So if the workload is small-enough, the strategy changes again: the drift is not pre-batched but handled via lazy just-in-time request-based drift on-encounter (made thread-safe via atomics, but collisions are rare in this regime with just a few active), never touching, rebuilding, or even traversing any global $\mathcal{O}(N_{\rm total})$ state; and the dispatch is parallelized over host OpenMP. At extremely small $N_{\rm a}$ even the overhead for thread-launching via OpenMP dispatch becomes more expensive than executing in single-threaded mode, so the code reverts to the latter. 

The ``thresholds'' for each of these transitions are set to sensible defaults based on extensive tests, but can be customized by the user (as one cannot anticipate all problems and architectures). They are also loop-specific: some loops have much larger/smaller per-active work (or their per-active work is not threadable in some cases), changing the crossover points where it becomes advantageous to switch the parallelism. Where possible (in most cases), they are independent per-rank (each MPI rank makes its optimal call based on its $N_{\rm a}$). Some choices (e.g.\ those involving how neighbors are exchanged or the tree/domain are updated) need to be synchronized: in these cases each rank ``votes'' based on its workload and a work-weighted winner is globally selected. 

The optimal approach for certain types of loops can also be very different depending on their demands. For example, in some loops with lots of work that re-uses the same neighbor list (e.g.\ kernel-volume corrections for incompressible media, iterative gradient calculations over a stencil as used in constrained-gradient MHD; \citealt{hopkins:cg.mhd.gizmo}, and hydrodynamic fluxes, all of which operate by definition on the same neighbor list) it is beneficial to generate a neighbor list once, import those neighbors as ghost cells, and parallelize the loops over the local+ghost population. But for other neighbor loops like the kernel size estimator in methods like SPH (which runs iteratively to update the SPH smoothing length), with very little work-per neighbor and a list used only once and often re-created, this import of the full ghost cell information can easily cost much more than the work itself, and it is more optimal to do the work for potential foreign-rank neighbors on the rank that owns those elements (e.g.\ export the active-source list, pruned to those which may have neighbors on the target rank, search and accumulate on said rank, and send back just the compact few floats needed in the accumulator). All neighbor loops in-code therefore are templated with the ability to work with different ``runners'' or backends: in-code referred to as ``mode-A/B/C/D...'' runners. These correspond to choices like those above: save or do not save neighbor lists, import ghosts or export sources, where to evaluate the accumulator. The choice of runner is made per-loop on-the-fly, so it can be \textit{both} a function of the invariant loop structure as well as a function of its instantaneous workload, or whether the previous timestep required many or few foreign neighbors, etc. Every loop has defaults set based on our existing tests but these can be adjusted freely by the user.

\begin{figure}
\centering
\includegraphics[width=0.98\columnwidth]{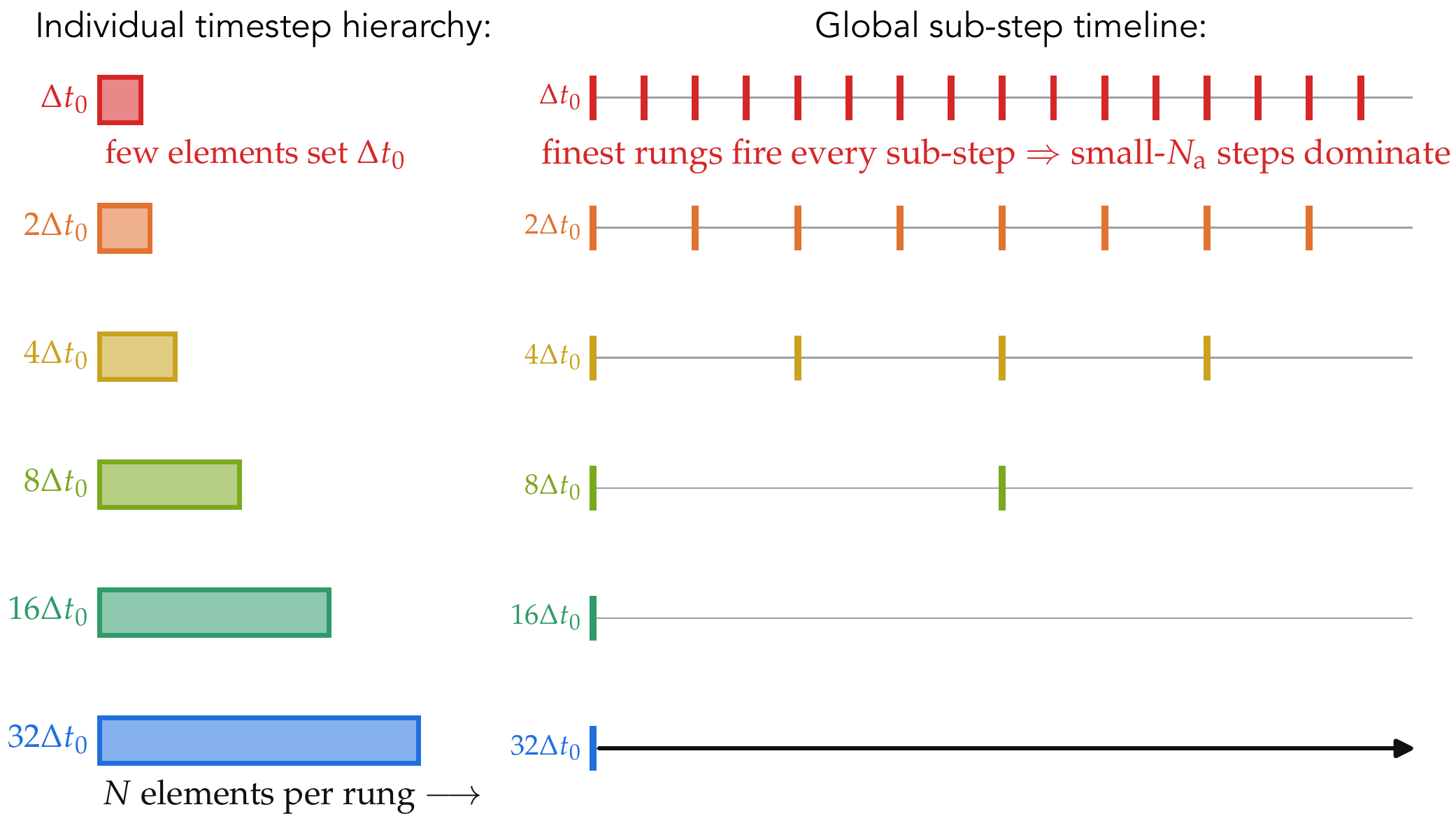}
\caption{Why extreme-dynamic-range problems are dominated by steps with few active elements, and how the new \GIZMO\ attacks this (\S~\ref{sec:opt}). {\em Left:} in a deep adaptive (power-of-two) timestep hierarchy, only a tiny fraction of elements --- those in the densest, fastest-evolving regions --- sit on the shortest-timestep ``rungs'' (bar length schematically indicates the number of elements per rung). {\em Right:} along the global sub-step timeline, those finest rungs are active on {\em every} sub-step, so these small-$N_{\rm a}$ steps dominate the total step count and thus the runtime. The algorithmic accelerations (tidal-tensor timesteps, time-dilation, and sub-cycling) reduce the {\em depth} of the hierarchy, while the multiple-dispatch model (Fig.~\ref{fig:dispatch}) makes each small-$N_{\rm a}$ step cheap.
\label{fig:timestepping}}
\end{figure}

\subsection{Algorithmic accelerations}
\label{sec:opt:algo}

Beyond the dispatch architecture, the code includes a growing set of physics- and integration-level accelerations for multi-scale problems, described in their own dedicated papers and summarized here (e.g.\ Fig.~\ref{fig:timestepping}). The tidal-tensor-based adaptive softening and timestep criteria \citep{hopkins:tidal.softening,grudic:2020.tidal.timestep.criterion,grudic:2021.accelerating.hydro.with.adaptive.force.updates} set the gravitational softening and timestep from the local tidal field rather than from density or acceleration alone, which both improves accuracy near steep potential gradients and removes spuriously-short timesteps. The time-dilation (or ``stretch-factor'') method \citep{hopkins.most:2025.time.dilation.methods.extreme.timestepping} advances elements in quasi-steady-state subregions along the global timeline at a controlled, continuously-varying accelerated rate, recovering the correct local steady-state while avoiding the imprinting of arbitrary scale-breaks, and can yield effective speedups $\gtrsim10^{5}$ in strongly multi-scale problems such as accretion onto central (super)massive objects. 

The radiation and cosmic-ray transport (and, where appropriate, hydrodynamic) updates can be sub-cycled on their own shorter timesteps within a global step (with the neighbor list fixed over the subcycle, avoiding the most expensive part of these operations entirely). And stiff parabolic (diffusion-like) operators can be advanced with super-timestepping \citep{alexiades:1996.super.time.stepping.parabolic.acceleration}. Both of these decouple the global cadence from the stiffest local timescales.


\begin{figure*}
\centering
\includegraphics[width=0.99\textwidth]{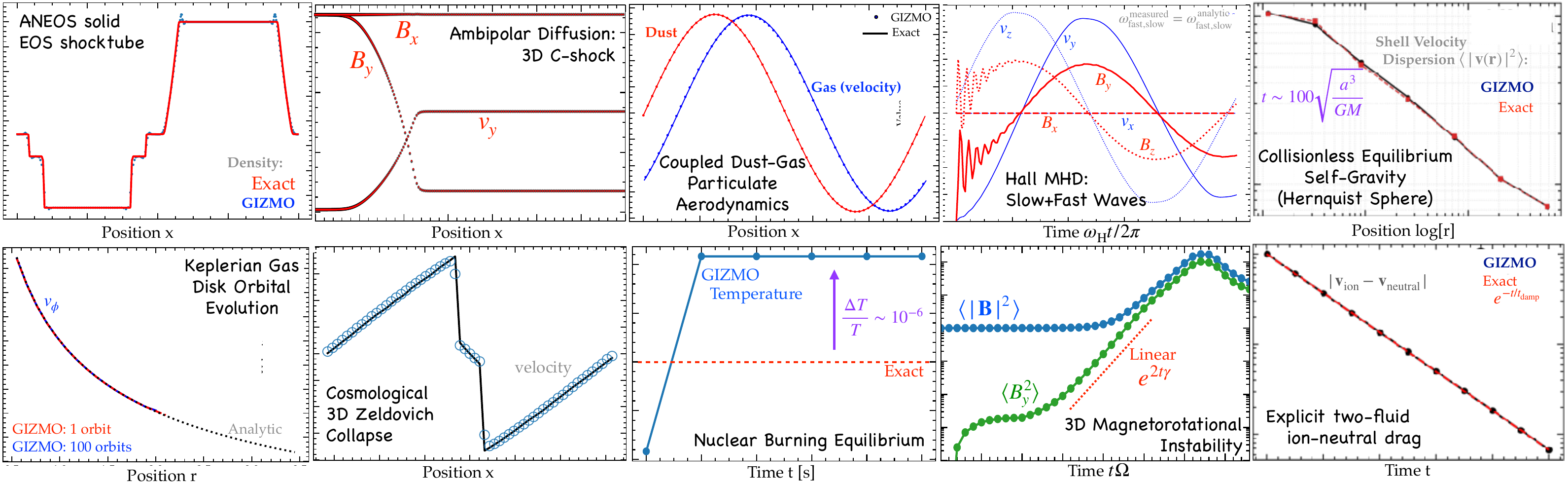}\hfill
\caption{A subset of the $\sim100$ problems from the automated test suite (\S~\ref{sec:interface}), deliberately chosen to span {\em different physics regimes} rather than variations of a single one. Each panel shows a different test, for which there is an exact analytic or agreed-upon converged reference solution, to which the test problem is compared.
Examples shown test: an ANEOS shocktube, magnetic c-shock, particulate-laden ``dusty-wave,'' Hall-MHD slow+fast waves, collisionless self-gravitating Hernquist sphere, Keplerian gas disk evolution, cosmological Zeldovich collapse, homogeneous nuclear-burning equilibrium box, linear and non-linear magneto-rotational instability, and two-fluid ion-neutral drag. 
All are run, analysed, and compared to reference or exact solutions through a 1-click interface. 
Validation requires that all demonstrate numerical convergence at the expected level (first or second order) and agreement with the reference solutions to expected numerical tolerance.
\label{fig:testsuite}}
\end{figure*}

\begin{figure*}
\centering
\includegraphics[width=0.99\textwidth]{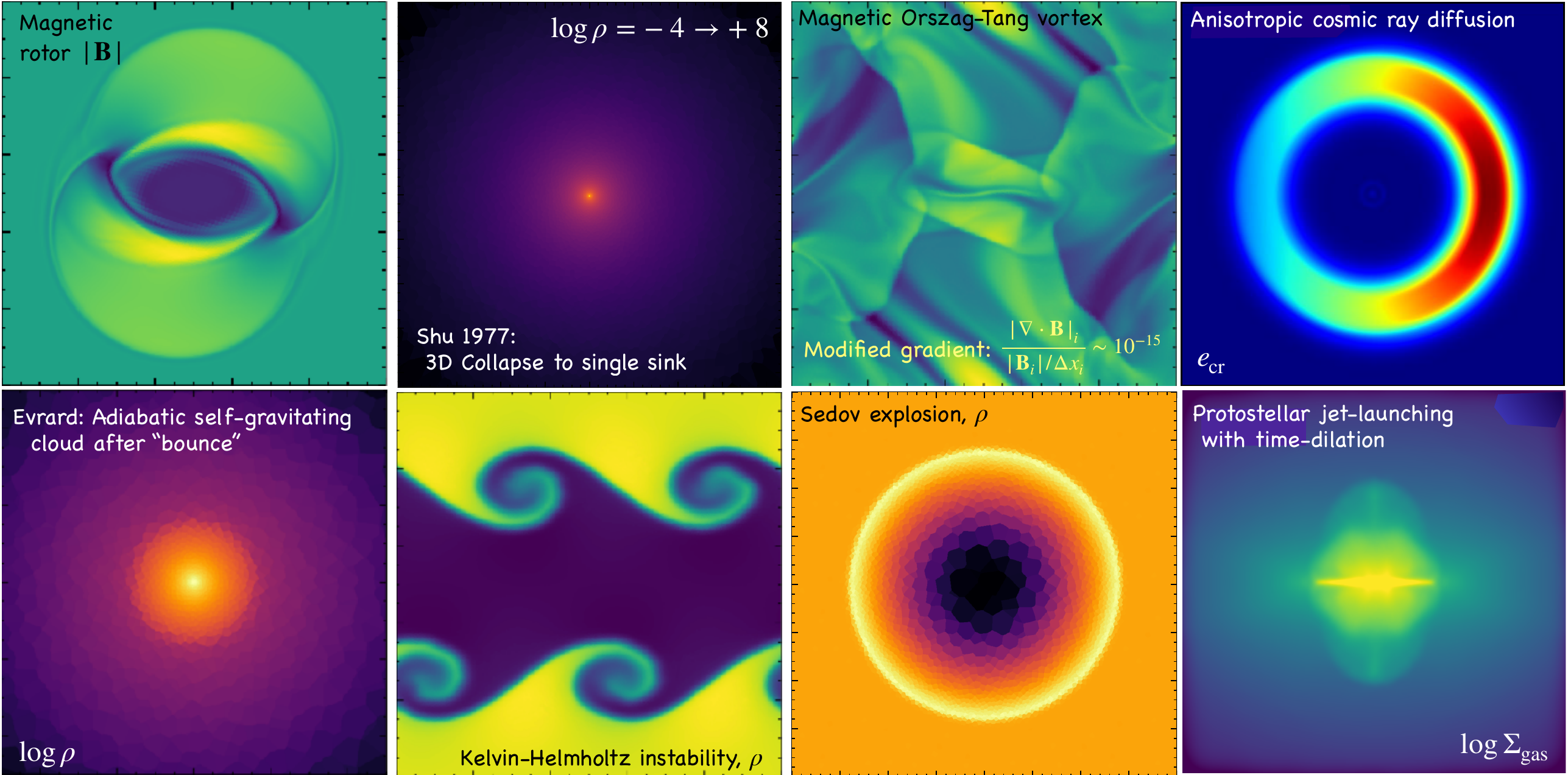}\hfill
\caption{Additional representative problems from the test suite showing two-dimensional images of: 
magnetic rotor ($|{\bf B}|$ shown); 
the \citet{shu:isothermal.sphere.collapse} isothermal collapse problem through sink-particle formation (validated to show no artificial fragmentation; $\log{\rho}$ plotted over $12\,$dex); 
Orszag-Tang vortex with modified gradient methods ensuring machine-precision $\nabla\cdot{\bf B}=0$; 
anisotropic cosmic ray diffusion in a ring; 
the Evrard self-gravitating adiabatic gas collapse-and-bounce; 
a Kelvin-Helmholtz instability; 
a Sedov-Taylor blastwave; 
and a magnetized rotating protostellar core-collapse and jet-launching problem with time-dilation methods enabled. 
\label{fig:testsuite.ims}}
\end{figure*}


\section{New Test Interface and User-Interface Improvements}
\label{sec:interface}

A substantial part of this release is aimed not at the solver but at usability --- making the code easier to use, test, and extend, and lowering the barrier for new users to move from test problems to science applications.

\paragraph{A new test-problem suite.}
The code now includes an extensive, automated test-problem and benchmarking suite built around standard Python tooling (\texttt{pytest}). The suite contains $\sim 100$ test problem variants exercising the most widely-used physics and numerical modules -- from standard hydrodynamic and MHD shock-tube, instability, and self-gravity tests through radiative, multi-fluid, dust, sink, nuclear, thermochemical, multiphysics, and feedback problems -- each runnable through a standard Python installation with a single command (or a single click in a modern IDE), with initial conditions either included, generated on the fly, or downloaded automatically, and with analysis and validation scripts built in. 
A small subset of these are shown in Figs.~\ref{fig:testsuite}-\ref{fig:testsuite.ims}. Beyond their role in validation and testing, the test problems double as templates to build from: each is designed to be straightforward to extend from its idealized form into a ``real'' science problem: simulations of galaxy and star formation, driven turbulence, giant impacts and planet formation, nuclear burning, and so on.

\paragraph{Initial-condition generators.}
The code now includes initial-condition generators for many problem classes, including glass- and equilibrium-relaxed methods, dedicated builders for relaxed self-gravitating and solid configurations, and hooks to the \MESHOID\ analysis package \citep{grudic:meshoid.analysis.software} for both IC construction and snapshot analysis.

\paragraph{Documentation and code clarity.}
The User Guide has been substantially expanded and updated, and the source has undergone an extensive commenting expansion for the sake of future development. Variable names and internal conventions (many of them legacy \GADGET\ names in older versions of \GIZMO\ which no longer accurately described the quantities in question) have been clarified and made systematic, with the legacy names retained as cross-compatible aliases where appropriate. The run-time parameter handling has been made more robust: where possible it applies sensible defaults for unspecified parameters, and recognizes (and rejects) a broader range of genuinely invalid or inconsistent configurations.

\paragraph{Snapshots and outputs.}
The snapshot format is unchanged at the level of its universal, self-describing structure, preserving compatibility with the large existing ecosystem of analysis tools. Basically any tool that can read HDF5 (and any tools that already read \GIZMO, \GADGET, or {\small AREPO} snapshots) will be able to read and work with \GIZMO\ snapshots. But the code now has built-in support for reading and writing compressed snapshots (reducing the storage footprint of snapshots by up to a factor of several, with no loss of information), a greatly-extended list of optional snapshot outputs which may be desired for some applications, and a substantially expanded and clarified set of header metadata recording not just the run configuration and physics but common associated variables (e.g.\ units, frequencies of radiative transfer bins used, flags set, parameterfile values) often needed for full analysis.

\paragraph{Templated, modular code.}
\GIZMO\ has always been highly modular, and this release extends that to make the source code cleaner and more modular for user development of new physics and code options. Throughout, the code is designed to enforce a single-source-of-truth rule for physics modules: a physics change should appear in one place, and never need to be repeated for different configuration options or numerical backends or compilers. Modular dispatch falls in this category: loops are templated, with a modular physics kernel and backend/dispatch that handles the numerical decisions (e.g.\ import/export, memory-management, neighbor finding, dispatch to host/device, parallelization, threading, etc.). Writing a physics addition to an existing loop is as simple as adding a few lines of code to that loop's core physics kernel. Writing an entirely new loop follows a simple template structure used by every neighbor loop in-code already: the user writes a couple of functions (e.g.\ a definition of what can be an active source, an allowed neighbor, what information needs to be passed from the source and accumulator, and the physics kernel/interaction itself), and then provides the names of those functions in the template, along with any other design decisions (e.g.\ the user can define which of the neighbor runners they want their loop to use, or use a default estimate; they can specify if the loop can pre-cut the potential neighbor list to certain types, etc.).

\paragraph{Distribution.}
 \GIZMO\ is a community, open-source code and its development and extension by users across the community is encouraged.
The primary development code has moved to GitHub, with the Bitbucket repository maintained for historical continuity. As noted in \S~\ref{sec:arch:dev}, the full, development branch of the code, including all modules, is publicly available; the stable/public release (recommended for users who are not actively developing new code modules) is a periodically-updated stable copy of the development main branch.

\section{Day-One Physics and Numerics Options}
\label{sec:physics}

\begin{figure*}
\centering
\includegraphics[width=0.99\textwidth]{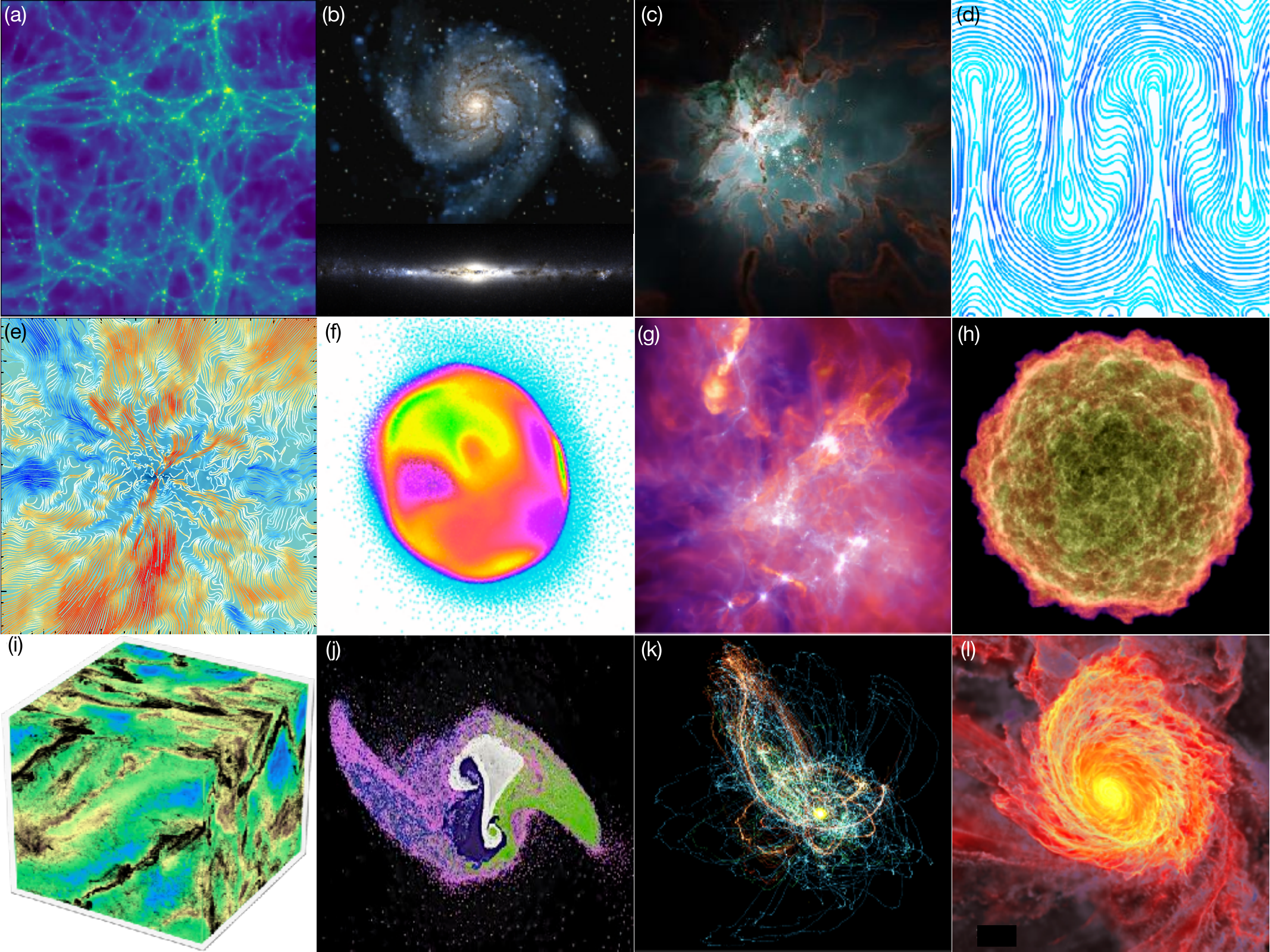}
\caption{Examples of full-physics simulations run with \GIZMO, deliberately spanning very different physics regimes: 
{\em (a)} {\small SIMBA} large-volume cosmology (dark matter + baryons); 
{\em (b)} galaxy formation with star formation and stellar feedback (\FIRE); 
{\em (c)} HII regions around massive stars with radiation-hydrodynamics; 
{\em (d)} magneto-thermal instabilities of a hot plasma with anisotropic conduction and viscosity; 
{\em (e)} cosmic-ray driven galactic outflows and cosmic ray pressures at $\sim$\,Mpc scales; 
{\em (f)} a rocky planetary body relaxing and deforming (thermal surface relaxation); 
{\em (g)} star-cluster formation with individual stars (\STARFORGE); 
{\em (h)} a supernova explosion in a diffuse circumstellar medium; 
{\em (i)} dust/particulate driven resonant drag instabilities moving through gas; 
{\em (j)} a multi-material moon-forming giant impact; 
{\em (k)} trajectories of dark matter particles around dark matter halos; 
{\em (l)} supermassive black hole with a hyper-magnetized accretion disk. 
\label{fig:showcase}}
\end{figure*}

A defining strength of \GIZMO\ is the breadth of physics and numerical methods available within a single, consistent framework, all of which is ported and ``day-one ready'' in this release. Fig.~\ref{fig:showcase} illustrates this breadth with a gallery of full-physics applications spanning very different regimes. The full set of capabilities is far too large to describe exhaustively in this manuscript (these physics additions to the code have been the subject of dozens of additional numerical methods papers). Tables~\ref{tbl:plasma}--\ref{tbl:cosmo} give a very high-level summary, grouped by physical domain or topic area, with a representative listing of the options in each category and a reference to methods paper(s) where these are documented in detail. Modules described for the first time in this release are marked; these are either trivial extensions of existing modules or will be detailed in dedicated methods papers (in preparation), but are all documented with dedicated test problems in the public code release and User Guide. In the remainder of this section we give fuller descriptions of some of the areas that are substantially new, newly-public, or most often under-appreciated. These are {\em not} deep methodological descriptions, but indicate the scope of what is available beyond the one-line table entries.

\begin{table*}
\trefreset
\centering
\caption{Physics census I: large-scale plasma physics --- magnetohydrodynamics, conduction/viscosity, turbulence, multi-fluid (\S~\ref{sec:phys:mhd},\,\ref{sec:phys:dust},\,\ref{sec:phys:multifluid},\,\ref{sec:phys:turb}). Representative (non-exhaustive) options; reference numbers are keyed to the list below each table (\thiswork=this work).}
\label{tbl:plasma}
\scriptsize
\begin{tabular}{H{0.24\textwidth} P{0.60\textwidth} P{0.08\textwidth}}
\hline\hline
Sub-area & Representative options & Ref(s). \\
\hline
\multicolumn{3}{l}{\em Magnetohydrodynamics} \\
\quad Ideal MHD & MFM/MFV/SPH/finite-volume MHD & \tref{hopkins:mhd.gizmo,hopkins:cg.mhd.gizmo} \\
\quad Non-ideal MHD & Ohmic, Hall, ambipolar diffusion; anomalous resistivity; 2-fluid ion-neutral; & \tref{hopkins:gizmo.diffusion,hopkins:2024.hall.coeff.in.neutral.limit.superthermal.drifts,filippova:2026.nimhd.gizmo.starforge.fx.gmcs.disks.stars} \\
\quad  & \ \ \ \ diffusive or explicitly-evolved (reduced-$c$) non-ideal electric field &  \\
\quad Divergence control & modified-gradient (global projection); constrained-gradient; & \tref{hopkins:cg.mhd.gizmo,tu:2026.mg.cg.extension.gizmo.for.divergence.free.mhd.in.mfm.mfv} \\
\quad & \ \ \ \ Dedner hyperbolic/parabolic cleaning; Powell source terms & \tref{dedner:2002.divb.cleaning.scheme,powell:1999.8wave.cleaning} \\
\quad Batteries & Biermann; radiative/ionization (Durrive); charged-dust (Soliman) & \tref{biermann:1950.battery.origin.stellar.interstellar.magnetic.fields,durrive:2015.bfield.battery.from.ionization.opacity,soliman:2024.dust.battery} \\
\hline
\multicolumn{3}{l}{\em Conduction \&\ viscosity} \\
\quad Conduction & isotropic; anisotropic Spitzer-Braginskii along ${\bf B}$, with saturation/whistler/firehose & \tref{su:2016.weak.mhd.cond.visc.turbdiff.fx} \\
\quad Viscosity & isotropic Navier-Stokes; anisotropic Braginskii, with saturation/whistler/firehose & \tref{su:2016.weak.mhd.cond.visc.turbdiff.fx} \\
\hline
\multicolumn{3}{l}{\em Turbulence (subgrid/large-eddy)} \\
\quad Scalar diffusion & turbulent metal/particulate/passive-scalar diffusion & \tref{colbrook:passive.scalar.scalings,hopkins:fire2.methods} \\
\quad Energy/momentum & turbulent conductivity; turbulent viscosity & \tref{su:2016.weak.mhd.cond.visc.turbdiff.fx} \\
\quad Closures & constant-coefficient Smagorinsky; dynamic localized multi-level Reynolds & \tref{rennehan:turb.diff.implementation.fancy,rennehan:2021.anisotropic.turb.mixing} \\
\quad Driving & stochastic large-scale forcing; on-the-fly power spectra & \tref{bauer.springel:2012.subsonic.turbulence.sph.movingmesh} \\
\hline
\multicolumn{3}{l}{\em Multi-fluid} \\
\quad Framework & arbitrary $N$ co-spatial fluids; per-fluid EOS/thermochemistry & \tref{roy:2023.atomic.dark.matter.fire} \\
\quad Couplings & user-specified interaction coefficients/functions & \thiswork \\
\quad Special cases & ion-neutral (ambipolar); dust-as-fluid; mirror/atomic dark matter & \tref{hopkins.2016:dust.gas.molecular.cloud.dynamics.sims,roy:2024.dwarf.properties.atomic.dark.matter.mass.profiles.significant.space.ruled.out} \\
\hline\hline
\end{tabular}
\treflegend
\end{table*}

\begin{table*}
\trefreset
\centering
\caption{Physics census II: non-thermal/kinetic particles --- cosmic ray multi-moment integrators, the MHD particle-in-cell, and dust/particulate/heavy-ion dynamics (\S~\ref{sec:phys:cr},\,\ref{sec:phys:pic}). Notation as in Table~\ref{tbl:plasma}.}
\label{tbl:cr}
\scriptsize
\begin{tabular}{H{0.24\textwidth} P{0.60\textwidth} P{0.08\textwidth}}
\hline\hline
Sub-area & Representative options & Ref(s). \\
\hline
\multicolumn{3}{l}{\em Cosmic rays (gyro-averaged Vlasov moments)} \\
\quad Closure & two-moment (energy+flux); diffusive $\to$ free-streaming limits & \tref{hopkins:m1.cr.closure} \\
\quad Anisotropy & arbitrary; fully-decoupled (free-streaming) limit supported & \tref{hopkins:m1.cr.closure} \\
\quad Populations & single-bin; multi-species; full spectrum ($\sim$MeV--TeV) & \tref{hopkins:cr.spectra.accurate.integration} \\
\quad Species/network & $e^{\pm}$, $p$, $\bar{p}$, B/C/N/O, Be isotopes; spallation network & \tref{hopkins:cr.multibin.mw.comparison} \\
\quad Losses/gains & adiabatic, Coulomb, ionization, hadronic/pionic, inverse Compton, & \tref{hopkins:cr.multibin.mw.comparison} \\
\quad & \ \ \ \ synchrotron, bremsstrahlung, annihilation, decay, re-acceleration & \tref{girichidis:2021.cr.transport.w.spectral.reconnection.hack} \\
\quad Scattering & explicit gyro-resonant wave evolution; variable diffusivity & \tref{hopkins:2020.cr.transport.model.fx.galform} \\
\quad Injection & shocks; SNe; stellar winds; AGN/sink winds & \tref{chan:2018.cosmicray.fire.gammaray} \\
\quad Coupling & full thermochemical \&\ dynamical coupling to gas/MHD & \tref{hopkins:m1.cr.closure} \\
\quad Acceleration & reduced-/variable-speed transport; sub-cycling; shock or sub-grid models & \tref{hopkins:2022.cr.subgrid.model} \\
\hline
\multicolumn{3}{l}{\em MHD particle-in-cell (resolved gyro-orbits)} \\
\quad Particles & multi-energy, multi-species; non-relativistic \&\ relativistic & \tref{bai:2015.mhd.pic,ji:2021.cr.mhd.pic.dust.sims} \\
\quad Species & cosmic rays and charged dust grains as PIC super-particles & \tref{ji:2021.cr.mhd.pic.dust.sims,bai:2019.cr.pic.streaming} \\
\quad Back-reaction & full particle$\leftrightarrow$gas/field momentum \&\ energy exchange & \tref{ji:2021.cr.mhd.pic.dust.sims,ji:2021.mhd.pic.rsol} \\
\quad Acceleration & reduced-speed-of-light MHD-PIC (distinct numerics) & \tref{ji:2021.mhd.pic.rsol} \\
\hline
\multicolumn{3}{l}{\em Dust \&\ particulate mixtures} \\
\quad Integrators & explicit PIC dynamics, dust-as-fluid, passive-scalar, or Vlasov integrators & \tref{hopkins.2016:dust.gas.molecular.cloud.dynamics.sims,moseley:2018.acoustic.rdi.sims,seligman:2018.mhd.rdi.sims} \\
\quad Drag & arbitrary/Epstein/Stokes/Coulomb/self drag/aerodynamic/collisional forces & \tref{lee:dynamics.charged.dust.gmcs,hopkins:2019.mhd.rdi.periodic.box.sims,soliman:2024.dust.effects.gmc.star.formation.thermodynamics.shielding.reduces.sf.with.larger.grains} \\
\quad Lorentz forces & charging calculated from chemistry+radiation solvers, full MHD coupling & \tref{seligman:2018.mhd.rdi.sims,soliman:agn.variability.from.dust.instabilities,soliman:2024.dust.evacuated.zones.around.stars,soliman:2024.dust.battery} \\
\quad Collisions & size-dependent coagulation, bouncing, sticking, shattering/sputtering models, grain$\to$solid promotion & \tref{hirashita.chen:2023.closed.form.turbulent.grain.velocities.coagulation.drives.large.grains.in.smgs,choban:2026.new.dust.size.evolution.model.gizmo.implications.local.group},\tref{nozawa:2006.thermal.sputtering.yields.sn.shock.dust.destruction.fits.highz} \\
\quad Chemistry & species+size-resolved multi-channel formation/growth/destruction, full thermochemistry & \tref{soliman:2024.dust.effects.gmc.star.formation.thermodynamics.shielding.reduces.sf.with.larger.grains,choban:2026.new.dust.size.evolution.model.gizmo.implications.local.group,choban:2022.fire.dust.growth.destruction.chemistry,soliman:2024.stellar.refractory.abundance.enhancements.could.be.dust.fluctuations.at.formation.not.planet.ingestion} \\
\quad Radiation & explicit RHD-dust (particle or fluid) coupling, chemistry, radiation forces on grains & \tref{hopkins:2021.dusty.winds.gmcs.rdis,soliman:2024.dust.effects.gmc.star.formation.thermodynamics.shielding.reduces.sf.with.larger.grains,soliman:agn.variability.from.dust.instabilities} \\
\hline\hline
\end{tabular}
\treflegend
\end{table*}

\begin{figure}
\centering
\includegraphics[width=\columnwidth]{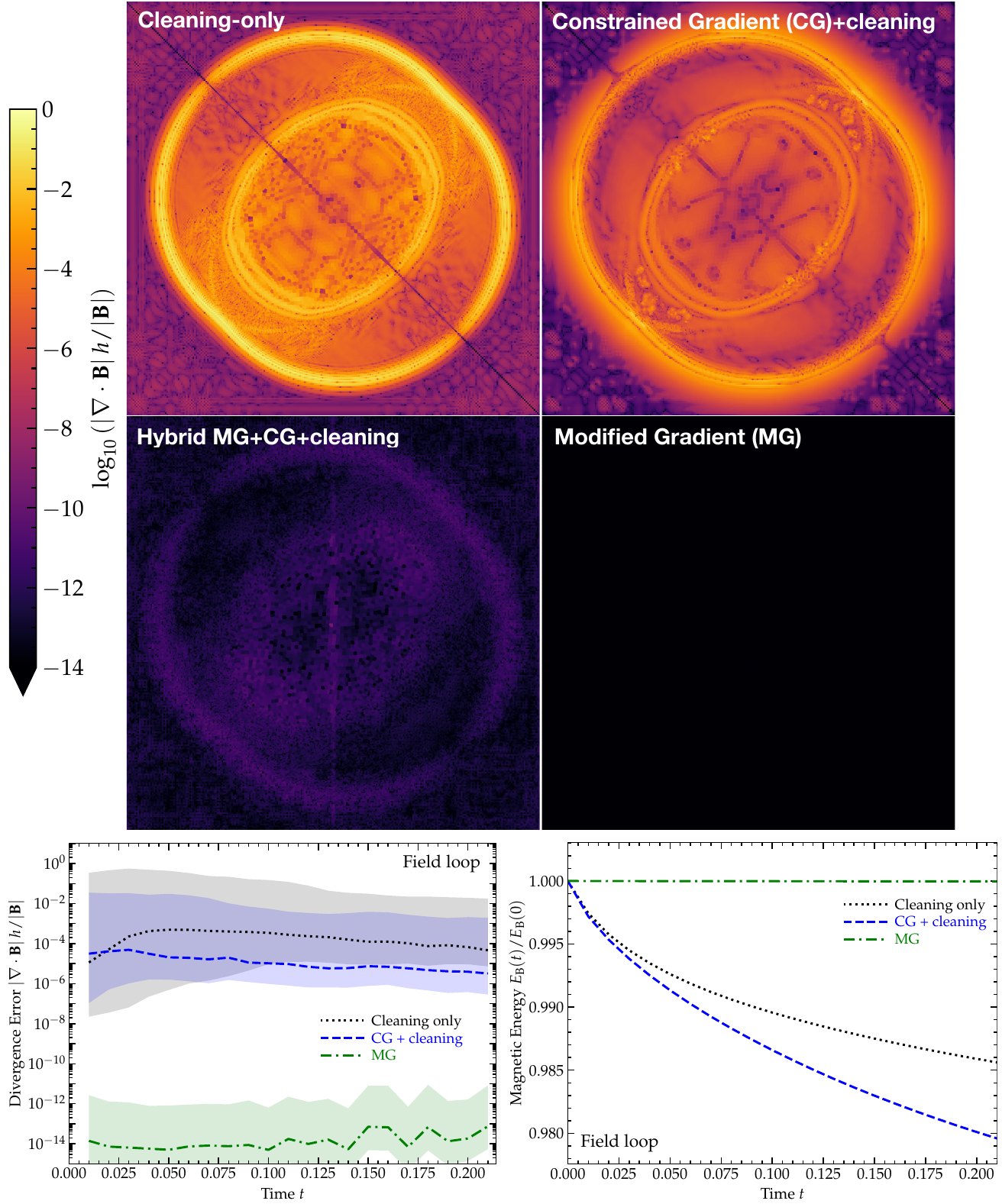}
\caption{{\em Top:} \GIZMO's four-layer magnetic divergence control (\S~\ref{sec:phys:mhd}), on the MHD blast-wave test, showing the normalized divergence error $|\nabla\!\cdot\!{\bf B}|\,h/|{\bf B}|$. The strong shock makes this particularly challenging, compared to smoother wave/vortex problems.
We compare cleaning-only (Dedner+Powell), 
cleaning+constrained-gradient (CG) reconstruction, 
modified gradient (MG) global projection, and 
the hybrid cleaning+CG+MG method (where larger steps apply a full MG projection, and smaller steps apply CG+cleaning to their deviation from the large-step solution). 
{\em Bottom Left:} $|{\bf B}|$-weighted median and $99.9\%$ range of $|\nabla\!\cdot\!{\bf B}|\,h/|{\bf B}|$ in the magnetic field-loop advection test, versus time. 
{\em Bottom Right:} Magnetic energy vs.\ time in the same problem, which should ideally be conserved. 
CG reduces $|\nabla \cdot {\bf B}|$ by $1-2$\,dex relative to cleaning-alone, at the cost of slightly higher dissipation; MG eliminates $|\nabla\!\cdot\!{\bf B}|\,h/|{\bf B}|$ and the dissipation exactly. 
\label{fig:divb}}
\end{figure}

\subsection{Hydrodynamics, MHD, and divergence control}
\label{sec:phys:mhd}

The core hydrodynamic and MHD solvers (MFM, MFV, several SPH formulations, and a Cartesian finite-volume method), kernels, Riemann solvers, and slope limiters are as described in \citet{hopkins:gizmo,hopkins:mhd.gizmo}. Non-ideal MHD (Ohmic resistivity, the Hall effect, ambipolar diffusion, and anomalous resistivity, with corrections for super-thermal drifts; \citealt{hopkins:2024.hall.coeff.in.neutral.limit.superthermal.drifts}) and anisotropic Spitzer-Braginskii conduction and viscosity follow \citet{hopkins:gizmo.diffusion,su:2016.weak.mhd.cond.visc.turbdiff.fx}; the non-ideal terms can either be solved as diffusive fluxes, or the non-ideal electric field can be evolved explicitly with a reduced speed of light, replacing the stiff diffusive timestep ($\propto \Delta x^{2}/\eta$) with a Courant condition at that speed (Hopkins 2027, in prep.). The most significant addition here is in the control of the magnetic divergence constraint. \GIZMO\ retains the constrained-gradient (CG) method \citep{hopkins:cg.mhd.gizmo}, and adds the new modified-gradient (MG) method of \citet{tu:2026.mg.cg.extension.gizmo.for.divergence.free.mhd.in.mfm.mfv}, which performs a global projection solve yielding machine-precision divergence control. The two can be used individually or combined in a hybrid scheme: the (expensive, globally-coupled) MG projection is performed on a user-specified longer cadence, while the (local) constrained-gradient step corrects the projection for the active elements relative to the slightly-stale MG state on every step, giving improvements of several orders-of-magnitude in the divergence error over constrained-gradient alone at a fraction of the cost of applying MG every step. The complete divergence-control stack is thus four-layered: the MG projection (an essentially perfect but globally-coupled projection), the constrained-gradient correction of the active elements relative to that state, Dedner-type hyperbolic/parabolic cleaning \citep{dedner:2002.divb.cleaning.scheme} to transport and damp residual divergence, and Powell-type source terms \citep{powell:1999.8wave.cleaning} to ensure the numerical stability of anything left over. Fig.~\ref{fig:divb} illustrates the effect of these layers on the MHD blast-wave and field loop-advection tests: the hybrid MG-CG method reduces the local $|\nabla\!\cdot\!{\bf B}|\,h/|{\bf B}|$ by several orders of magnitude relative to the baseline and constrained-gradient schemes (and pure-MG reduces them to machine accuracy). Several seed-field ``battery'' mechanisms are also available within the MHD package: the Biermann battery \citep{biermann:1950.battery.origin.stellar.interstellar.magnetic.fields,kulsrud:1997.protogalactic.origin.cosmic.magnetic.fields}, the radiative/ionization (Durrive-type) battery \citep{durrive:2015.bfield.battery.from.ionization.opacity}, and the charged-dust battery \citep{soliman:2024.dust.battery}.

\subsection{Phase-Space Solvers for Collisionless or Arbitrarily-Collisional Systems}
\label{sec:phys:vlasov}

The 6+1 dimensional Vlasov/Boltzmann integration scheme from \citet{hopkins:2026.vlasov.cbe.solver.gizmo.for.collisionless.systems} is implemented, which discretizes the phase-space distribution function into a spatial Lagrangian mesh (whose mesh-generating points can be built off of traditional N-body or Monte Carlo or Particle-In-Cell particles), and a set of adaptive independently-evolved basis functions representing $f({\bf p}\,|\,{\bf x},\,t)$, with a second-order reconstruction to solve the flux at all ${\bf p}$ between cells. This includes pre-structured options for the mesh to follow Lagrangian elements representing the (arbitrary) desired species (i.e.\ it builds and uses its own mesh), or to track $f({\bf p}\,|\,{\bf x},\,t)$ directly on the pre-existing gas/fluid mesh (if present), and a test problem suite. The pre-built implementations are designed for $f$ to represent arbitrary weakly-collisional species such as dark matter, but also dust grains or radiation (fully coupled to the dynamics and evolution modules for those species, described below). 

\subsection{Cosmic rays: a multi-moment kinetic integrator}
\label{sec:phys:cr}

The cosmic-ray (CR) package on scales large compared to CR gyro-radii is best understood not as a ``CR fluid'' but as a multi-moment integrator of the gyro-averaged collisionless Boltzmann (Vlasov) equation for the CR distribution function, coupled anisotropically to the MHD \citep{hopkins:m1.cr.closure,chan:2018.cosmicray.fire.gammaray}. The two-moment (energy-density and flux) closure is valid across the full range from the strong-scattering (diffusive) limit to the free-streaming limit, including the limit of {\em arbitrary} pitch-angle anisotropy in which the CRs are essentially decoupled from the gas; no assumption of a near-isotropic distribution or of a particular transport regime is hard-wired. On top of this the code can carry a single energy bin, multiple species, or a fully spectrally-resolved population spanning $\sim$\,MeV--TeV energies --- electrons, positrons, protons, anti-protons, and the light nuclei (B, C, N, O, Be isotopes) of the standard CR spallation network, with the secondary production, fragmentation, and radioactive-decay chains that make multi-messenger (e.g.\ $\gamma$-ray, radio, neutrino) predictions possible \citep{hopkins:cr.spectra.accurate.integration,hopkins:cr.multibin.mw.comparison}. The full set of loss and gain terms is included --- adiabatic, Coulomb, ionization, hadronic/pionic, inverse-Compton, synchrotron, bremsstrahlung, annihilation, radioactive decay, spallation, and (diffusive/turbulent) re-acceleration --- as is the explicit evolution of the resonant gyro-scattering wave populations under a range of physical models for what sets them \citep{hopkins:2020.cr.transport.model.fx.galform,girichidis:2021.cr.transport.w.spectral.reconnection.hack}. CRs are injected at shocks and from supernovae, stellar winds, and black-hole/sink-driven winds, and are fully coupled, both thermochemically and dynamically, to the gas. A reduced-effective-speed (and energy-dependent reduced-speed-of-light) formulation and sub-cycling make the otherwise prohibitively-stiff CR transport tractable, and a sub-grid CR approximation is available for cosmological applications where the full solve is too expensive \citep{hopkins:2022.cr.subgrid.model}. For gyro-scale and smaller dynamics, CRs can be directly integrated with the MHD particle-in-cell methods described below.

\subsection{MHD particle-in-cell}
\label{sec:phys:pic}

Where the CR (or charged-grain) gyro-radius is resolved, \GIZMO\ provides a hybrid MHD particle-in-cell (MHD-PIC) capability that integrates the charged particles' gyro-orbits explicitly in the evolving MHD background \citep{ji:2021.cr.mhd.pic.dust.sims,bai:2015.mhd.pic,bai:2019.cr.pic.streaming} --- a problem class for which entire dedicated codes exist. The implementation supports multi-energy, multi-species populations, both non-relativistic and relativistic particles, and (uniquely) the simultaneous treatment of cosmic rays {\em and} charged dust grains as explicit PIC ``super-particles,'' with full back-reaction of the particles on the gas and magnetic field. It includes a reduced-speed-of-light MHD-PIC formulation \citep{ji:2021.mhd.pic.rsol} whose numerics and convergence behavior are distinct from the reduced-speed approach used for the fluid-moment CRs above, allowing the otherwise extreme separation between the gyro-period and the system evolution time to be bridged in a controlled way.

\subsection{Dust and particulates}
\label{sec:phys:dust}

Dust is treated both as an ISM dust-chemistry network and as explicit aerodynamic ``dust-as-particles.'' The chemistry network \citep{choban:2022.fire.dust.growth.destruction.chemistry,choban:2026.new.dust.size.evolution.model.gizmo.implications.local.group} follows species- and size-resolved formation, accretion-growth, sputtering, sublimation, shattering, and coagulation. The explicit grains \citep{hopkins.2016:dust.gas.molecular.cloud.dynamics.sims,hopkins:2017.acoustic.RDI,squire.hopkins:RDI} self-gravitate, couple to the gas aerodynamically (Epstein/Stokes/Coulomb drag) and, when charged, electromagnetically (Lorentz forces; \citealt{seligman:2018.mhd.rdi.sims}), exchange mass and momentum with the full gas thermochemistry, undergo collisions, shattering, coagulation, sputtering and condensation, and can be promoted to solid material; the resulting dust currents source the non-ideal-MHD-like battery terms noted above \citep{soliman:2024.dust.battery}, and (where the gyro-radius is resolved) the charged grains can be integrated as explicit MHD-PIC particles (\S~\ref{sec:phys:pic}).

\subsection{Multi-fluid dynamics}
\label{sec:phys:multifluid}

A general multi-fluid framework allows an arbitrary number of distinct, co-spatial fluids \citep{roy:2023.atomic.dark.matter.fire}, each carrying its own identity and (optionally) its own equation of state and thermochemistry, with the inter-fluid coupling specified by user-chosen interaction coefficients (so that hydrodynamic pair operations act only between like fluids, except through the specified drag/exchange terms). Examples already included in the code as simple default packages include ion-neutral (ambipolar) two-fluid mixtures, dust-as-fluid with aerodynamic drag \citep{hopkins.2016:dust.gas.molecular.cloud.dynamics.sims,monaghan:1997.sph.drag.viscosities}, and atomic/``mirror'' dark matter \citep{roy:2023.atomic.dark.matter.fire,roy:2024.dwarf.properties.atomic.dark.matter.mass.profiles.significant.space.ruled.out}, and the implementation is designed to be easily extensible to arbitrary additional fluids with their own physics. One can simply ``tag'' any fluid cell with an identity -- e.g.\ a member of ``fluid A/B/C/D....'' (with an arbitrary number of total fluids, in principle), then modularly (in a simple kernel function) define any cross-terms A$\leftrightarrow$B which will be (by default) integrated as source terms for the fluids involved, with the kernels ensuring equal-and-opposite forces.  

\begin{figure*}
\centering
\includegraphics[width=0.98\textwidth]{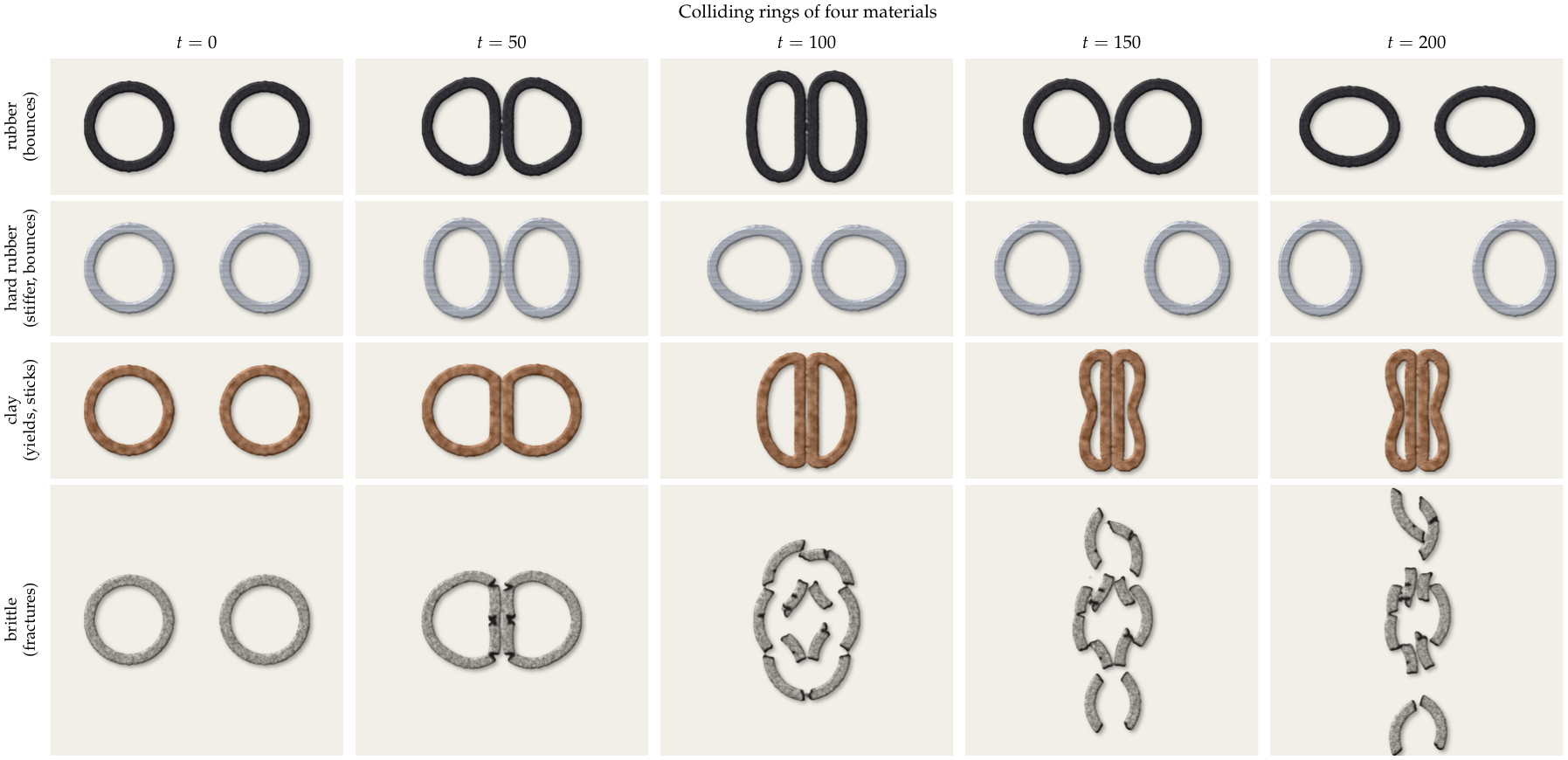}
\caption{A solid/elastic/plastic-dynamics test (\S~\ref{sec:phys:solids}): two elastic rings (time increasing \textit{left-to-right}) move toward one another, collide, deform, and rebound under elastic stresses, with von Mises plastic yielding and tensile-flaw fracture damage plus a Drucker-Prager yield surface for the damaged material. We show variants with different material properties (equations-of-state, yields).
{\em Top:} The standard ``rubber'' ring (standard test parameters closest to nylon or polyethylene rings). 
{\em Second:} A hard/stiffer rubber variant (much less deformation, rebound is nearly elastic; parameters akin to pure-elastic aluminum). 
{\em Third:} A clay-like soft variant (rings yield, deform, and stick).
{\em Bottom:} A brittle material with seeded microfractures, so rings fracture on collision (broadly-similar to PMMA [acrylic glass]). 
\label{fig:rings}}
\end{figure*}

\begin{figure*}
\centering
\includegraphics[width=0.98\textwidth]{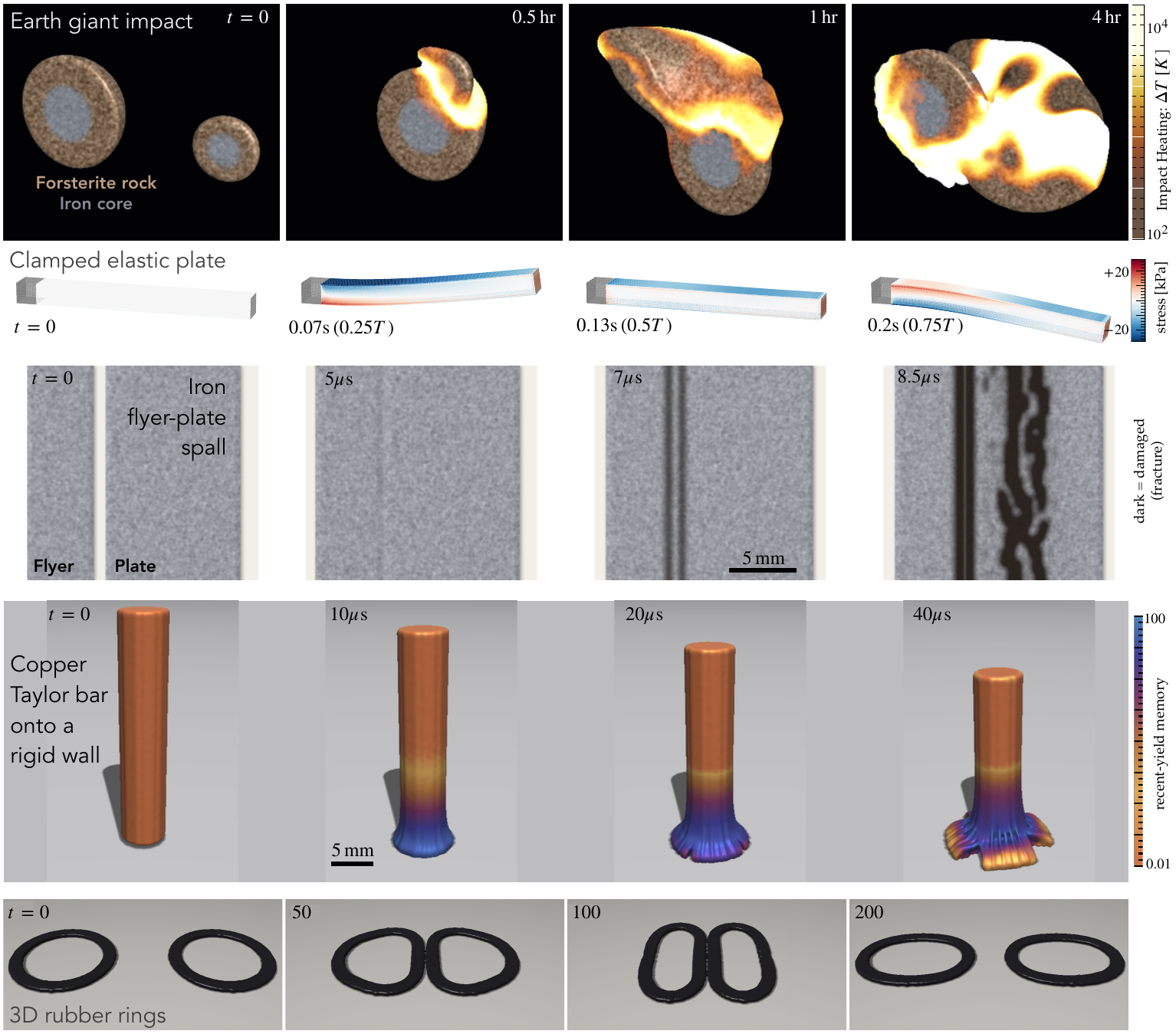}
\caption{Additional material/solid elastic/plastic tests from the test suite. Each row shows a time series.
{\em Top:} A cut through an Earth-Moon-like giant impact simulation, with equilibrium forsterite-iron ANEOS multi-material EOS's, with realistic material strengths.
{\em Second:} A 3D clamped elastic plate \citep{gray:2001.sph.elastic.dynamics.oscillating.plate.tensile.stability}, deviatoric stress $S_{xx}$ shown, oscillations tested against the analytic frequency.
{\em Third:} An iron flyer plate colliding with an iron target at $0.15\,{\rm km\,s^{-1}}$, causing spall damage and cracks to appear.
{\em Fourth:} Taylor bar/anvil test: a copper bar collides with a rigid wall and deforms plastically (the setup of \citealt{taylor:1948.taylor.anvil.dynamic.yield.stress.from.flattening.of.rod,wilkins.guinan:1973.taylor.impact.copper.rods.plastic.flow.benchmark}; final shortening and end-width compared to the converged Abaqus finite-element benchmark), a test highly sensitive to tensile instabilities.
{\em Bottom:} A 3D version of the ring test (Fig.~\ref{fig:rings}).
\label{fig:material}}
\end{figure*}

\subsection{Turbulence: Reynolds models, diffusion, \&\ driving}
\label{sec:phys:turb}

The unresolved-turbulence (``sub-grid scale'') sector is a package in its own right. Turbulent diffusion can be applied independently to scalar (metals and other passive scalars), vector (momentum, i.e.\ a turbulent viscosity), and energy (a turbulent conductivity) quantities, with the eddy diffusivity set either by the classical constant-coefficient Smagorinsky closure or by a dynamic, locally-calibrated procedure -- using a full second-order Reynolds expansion of the equations of motion -- that determines the coefficient self-consistently from the resolved flow \citep{rennehan:turb.diff.implementation.fancy,rennehan:2021.anisotropic.turb.mixing,colbrook:passive.scalar.scalings}. 
Separately, the code can {\em drive} turbulence with a stochastic large-scale forcing \citep{bauer.springel:2012.subsonic.turbulence.sph.movingmesh}, enabling true large-eddy simulations as well as direct numerical simulations when explicit physical viscosity is included, with on-the-fly computation of the velocity, vorticity, and smoothed-velocity power spectra. In any code, different hydrodynamics algorithms have different advantages at different Mach numbers. For example, while the default Lagrangian second-order Godunov-type solvers are designed to robustly handle shock capturing and turbulence at arbitrarily high sonic Mach numbers $\mathcal{M}_{s}$ (as large as $\mathcal{M}_{s} \gg 10^{4}$), and retain accuracy at modestly sub-sonic $\mathcal{M}_{s} \sim 0.1$, the turbulent structure will become integration-error dominated at extremely low $\mathcal{M}_{s} \ll 0.01$ where the flow is nearly incompressible \citep{hopkins:gizmo}.

\begin{table*}
\trefreset
\centering
\caption{Physics census IV: equations of state, nuclear physics, and solid/material mechanics (\S~\ref{sec:phys:eos},\,\ref{sec:phys:nuclear},\,\ref{sec:phys:solids}). Notation as in Table~\ref{tbl:plasma}.}
\label{tbl:matter}
\scriptsize
\begin{tabular}{H{0.2\textwidth} P{0.64\textwidth} P{0.08\textwidth}}
\hline\hline
Sub-area & Representative options & Ref(s). \\
\hline
\multicolumn{3}{l}{\em Equations of state} \\
\quad Gas & arbitrary; options for ideal, polytropic, barotropic, mixed, tabular; pressure floors & \tref{hopkins:gizmo} \\
\quad Star formation & barotropic; substellar-ISM ($T$-dependent $\gamma$); ``effective'' ISM EOS's & \tref{masunaga.inutsuka:2000.second.collapse.rhd.protostar.barotropic.eos.basis,springel:multiphase,vaidya:2015.variable.gamma.h2.dissociation.ionization.eos.thermally.ideal.gas.sims,hopkins:fire2.methods,grudic:starforge.methods} \\
\quad Degenerate & Helmholtz; electron-positron; arbitrary tabulated & \tref{timmes.swesty:2000.helmholtz.eos.table.interpolation} \\
\quad Materials & Tillotson (preset or custom); ANEOS/SESAME (multiple tables); arbitrary tabulated/custom & \tref{tillotson:1962.metallic.eos.hypervelocity.impact,thompson.lauson:1972.aneos.chart.d.analytic.eos,deng:giant.impact.sim.mfm,reinhardt.stadel:2017.giant.impact.numerics.tillotson.presets.kernel.surface.volume.correction,stewart:2019.forsterite.m.aneos.table.giant.impacts} \\
\quad Multi-material & per-component EOS with composition tracking; mixed-material EOS's; gas$+$solid mixtures & \thiswork \\
\hline
\multicolumn{3}{l}{\em Nuclear} \\
\quad Networks & internal $\alpha$-chain; SkyNet; XNet; external/custom tables & \tref{timmes:1999.aprox13.alpha.chain.nuclear.network.integration,lippuner.roberts:2017.skynet.nuclear.reaction.network.library,hix.meyer:2006.xnet.thermonuclear.kinetics.network.solver} \\
\quad Rates & analytic thermonuclear rate fits; NSE composition above a threshold $T$ & \tref{timmes:1999.aprox13.alpha.chain.nuclear.network.integration,caughlan.fowler:1988.cf88.analytic.thermonuclear.rate.fits} \\
\quad Couplings & Helmholtz (degenerate) EOS; thermal conduction; $\nu_{e}$, $\bar{\nu}_{e}$, $\nu_{x}$ emission/absorption bands (see radiation) & \tref{itoh:1996.neutrino.losses.pair.photo.plasma.brems.recomb.fitting.formulae}, \thiswork \\
\hline
\multicolumn{3}{l}{\em Solids / elastic / plastic} \\
\quad Elastic & Hooke's-law deviatoric stress with co-rotational (Jaumann) rate; finite-strain deformation & \tref{benz.asphaug:1994.impact.fracture.sph.grady.kipp.damage.method,gray:2001.sph.elastic.dynamics.oscillating.plate.tensile.stability,polak:2023.planetesimal.pebble.collapse.fragmentation.gizmo,fang:2025.moon.impact.giant.impact.sims.aneos.gizmo} \\
\quad Plasticity & von Mises yield; pressure-dependent Drucker-Prager; melting/yield-softening & \tref{wilkins:1964.radial.return.elastic.plastic.flow.hydrocode,drucker.prager:1952.pressure.dependent.yield.criterion.soil.mechanics,collins:2004.impact.damage.strength.model.pressure.capped.yield.thermal.softening,ohnaka:1995.rock.shear.strength.brittle.plastic.transition.tanh.thermal.softening},\thiswork \\
\quad Damage/porosity & tensile-flaw (Weibull) fracture; shear-activated Grady-Kipp law (per-material); P-$\alpha$ crush-curve & \tref{benz.asphaug:1994.impact.fracture.sph.grady.kipp.damage.method,benz.asphaug:1995.brittle.solids.sph.weibull.flaw.fracture.model,jutzi:2008.porous.bodies.impact.sph.p.alpha.porosity.model,schafer:2016.miluphcuda.gpu.sph.solid.bodies.damage.porosity} \\
\quad Free surfaces & kernel surface-volume corrections; integrated kernel volumes; conditioned face-blending/tapering & \tref{reinhardt.stadel:2017.giant.impact.numerics.tillotson.presets.kernel.surface.volume.correction,fang:2025.moon.impact.giant.impact.sims.aneos.gizmo,bi:2026.exomoon.rocky.planets.sims.gizmo.aneos},\thiswork \\
\quad Materials & multi-material; composition-dependent moduli/strength/flaw distributions; per-material damage laws & \tref{deng:giant.impact.sim.mfm,polak:2023.planetesimal.pebble.collapse.fragmentation.gizmo,fang:2025.moon.impact.giant.impact.sims.aneos.gizmo} \\
\quad Heating & radiogenic ($^{26}$Al, $^{60}$Fe) \&\ accretional heating of solid bodies & \tref{yuan:2023.gizmo.moon.impact.simulations.aneos.heating.mixing.vs.swift.improved},\thiswork \\
\quad Conversion & fluid$\leftrightarrow$solid \&\ particle-to-mesh (grain-to-solid/pebble-pile) promotion; mixtures & \tref{polak:2023.planetesimal.pebble.collapse.fragmentation.gizmo},\thiswork \\
\quad Initial conditions & equilibrium/relaxed (hydrostatic, layered, SEAGen-shell) solid-body \&\ collision-orbit IC builders & \tref{kegerreis:2019.seagen.stretched.equal.area.spherical.shell.ics.giant.impact.convergence,fang:2025.moon.impact.giant.impact.sims.aneos.gizmo},\thiswork \\
\hline\hline
\end{tabular}
\treflegend
\end{table*}

\subsection{Equations of state}
\label{sec:phys:eos}

The equation of state (EOS) is a fully modular, independent layer (decoupled from the thermochemistry, nuclear, and materials packages that call it). Beyond the standard ideal/polytropic gas (with arbitrary, possibly temperature-dependent adiabatic index) and common barotropic or temperature-dependent forms used for common problems (e.g.\ stellar structure, ISM, star formation), the release supports arbitrary Helmholtz free-energy equations of state \citep[including e.g.\ electron-positron-degenerate EOSs]{timmes.swesty:2000.helmholtz.eos.table.interpolation}, Tillotson-type EOS's for condensed materials \citep[with a variety of pre-programmed selectable materials or arbitrarily user-specified Tillotson parameters;][]{tillotson:1962.metallic.eos.hypervelocity.impact,deng:giant.impact.sim.mfm},  ANEOS (and SESAME) tabulated material libraries (\citealt{thompson.lauson:1972.aneos.chart.d.analytic.eos,melosh:2007.aneos.hydrocode.eos.sio2.silica.impact,stewart:2019.forsterite.m.aneos.table.giant.impacts}) (interpolated on each table's own, arbitrarily-spaced density-temperature axes, with up to seven materials loaded simultaneously), and arbitrary user-supplied or pre-computed tabulated EOS's, including multi-material mixtures in which composition is tracked and the EOS is evaluated per component, and can dynamically evolve (continuously or discontinuously). Any of these can be coupled self-consistently to radiative cooling, radiation or neutrino-hydrodynamics, particulate dynamics, solid/plastic dynamics, and nuclear burning networks in \GIZMO. 
Figs.~\ref{fig:rings}-\ref{fig:material} illustrate test-suite problems with very distinct equations-of-state.
These therefore have a wide range of applications for planetary, stellar, white-dwarf, solid body/degenerate-matter, ISM, space plasma, and cosmological gas dynamics. 

\subsection{Nuclear burning and degenerate matter}
\label{sec:phys:nuclear}

Distinct from the EOS layer, the nuclear package follows reaction networks explicitly in-code: a built-in $\alpha$-chain network (the 13-isotope {\small aprox13} network;\citealt{timmes:1999.aprox13.alpha.chain.nuclear.network.integration}), the external \citet{lippuner.roberts:2017.skynet.nuclear.reaction.network.library} \texttt{SkyNet} library, the {\small XNet} network \citep{hix.meyer:2006.xnet.thermonuclear.kinetics.network.solver}, and other external or custom network tables, with analytic thermonuclear rate fits  \citep{caughlan.fowler:1988.cf88.analytic.thermonuclear.rate.fits} and a nuclear-statistical-equilibrium treatment above a threshold temperature. 
The package couples to the degenerate-matter EOS (\S~\ref{sec:phys:eos}), to thermal conduction, to the multi-material machinery, and --- where enabled --- to neutrino emission and absorption through the radiation-transport bands (\S~\ref{sec:phys:rt}).

\subsection{Solid, elastic, and plastic materials}
\label{sec:phys:solids}

The materials package extends \GIZMO\ well beyond fluids, to multi-material problems with solid, elastic, and plastic rheology. It evolves the full deviatoric stress tensor according to Hooke's law with a co-rotational (Jaumann) stress rate \citep[in the SPH-solid lineage of][but updated to work with any of the higher-order fluid solvers and multi-physics hooks in the code]{benz.asphaug:1994.impact.fracture.sph.grady.kipp.damage.method}, and supports plastic yielding (von Mises and pressure-dependent Drucker-Prager) and melting/yield-softening \addref{\citep{collins:2004.impact.damage.strength.model.pressure.capped.yield.thermal.softening,ohnaka:1995.rock.shear.strength.brittle.plastic.transition.tanh.thermal.softening}}, together with fracture/damage (tensile-flaw Weibull fracture, or a shear-activated Grady-Kipp microcrack law; \citealt{benz.asphaug:1994.impact.fracture.sph.grady.kipp.damage.method}\addref{, \citealt{benz.asphaug:1995.brittle.solids.sph.weibull.flaw.fracture.model,schafer:2016.miluphcuda.gpu.sph.solid.bodies.damage.porosity}}) and porosity (P-$\alpha$ crush-curve; \citealt{jutzi:2008.porous.bodies.impact.sph.p.alpha.porosity.model}) models. Materials are specified through the tabulated and analytic EOS's of \S~\ref{sec:phys:eos} (Tillotson, ANEOS/SESAME, arbitrary tables) with composition-dependent moduli and strengths, and the package supports multi-material cells, conversion and ``promotion'' between fluid and solid representations (including particle-to-mesh promotion of fluid into a solid-supported state -- e.g.\ a simulation of dust dynamics using standard MHD-PIC methods can ``promote'' a sufficiently dense group of dust particles to a ``pebble-pile'' or ``rubble-pile'' cell with a mixed-material equation-of-state), mixed fluid-solid configurations, and dedicated equilibrium/relaxed initial-condition builders for stressed and self-gravitating solid bodies. The implementation builds on \GIZMO's prior use for planetary giant-impact and planetesimal fragmentation/merger problems \citep{deng:giant.impact.sim.mfm,deng:2019.moon.impact.sims.mantle.earth.models.gizmo,polak:2023.planetesimal.pebble.collapse.fragmentation.gizmo,yuan:2023.gizmo.moon.impact.simulations.aneos.heating.mixing.vs.swift.improved,fang:2025.moon.impact.giant.impact.sims.aneos.gizmo}. Fig.~\ref{fig:rings} shows a classic elastic-dynamics test --- the collision of two rubber rings, with elastic stresses and damage models, and different material properties. Fig.~\ref{fig:material} shows other examples of elastic and plastic material simulations, from the test problem suite: a giant impact, clamped-plate, iron spall damage, Taylor bar, and 3D ring collision problem.

Because the published descriptions of these modules are rather fragmented, we briefly summarize the solid-body implementation here (full descriptions and associated tests in the User Guide). The deviatoric stress obeys Hooke's law with the co-rotational (Jaumann) stress rate, so that the stress turns with the material, and the element signal speed includes the shear stiffness, $c^{2} = c_{\rm bulk}^{2} + 2\,(1-1/N_{\rm dim})\,\mu/\rho$. Plasticity is treated by radial return of the stress deviator onto either a von Mises yield surface or the pressure-dependent Drucker-Prager surface $Y = Y_{0} + \mu_{\rm DP}\,P$ \addref{\citep{wilkins:1964.radial.return.elastic.plastic.flow.hydrocode,drucker.prager:1952.pressure.dependent.yield.criterion.soil.mechanics}}. The yield strength can be capped at high pressure (smoothly approaching a material maximum $Y_{\rm M}$; \citealt{collins:2004.impact.damage.strength.model.pressure.capped.yield.thermal.softening}), and melting is represented by a thermal-softening factor $f_{\rm th}\in[0,1]$ that multiplies both the yield strength and the shear modulus, so that molten material carries no deviatoric stress and no shear signal speed: for materials with a physical temperature (e.g.\ ANEOS) $f_{\rm th} = \tanh{[\xi\,(T_{\rm m}(P)/T - 1)]}$ \citep{ohnaka:1995.rock.shear.strength.brittle.plastic.transition.tanh.thermal.softening,collins:2004.impact.damage.strength.model.pressure.capped.yield.thermal.softening}, with a Simon melt curve $T_{\rm m}(P)$ \citep{simon.glatzel:1929.simon.melting.curve.pressure.dependence}, while for Tillotson materials (which lack a physical temperature) $f_{\rm th} = 1 - u/u_{\rm melt}$ \citep{benz.asphaug:1994.impact.fracture.sph.grady.kipp.damage.method}. Two fracture laws are available, selectable per material within the same simulation. First is the default tensile-flaw model of \citet{benz.asphaug:1994.impact.fracture.sph.grady.kipp.damage.method,benz.asphaug:1995.brittle.solids.sph.weibull.flaw.fracture.model} in the form of \citet{schafer:2016.miluphcuda.gpu.sph.solid.bodies.damage.porosity}, in which each element carries flaws with Weibull-distributed activation strains $n(\epsilon) = k\,\epsilon^{m}$ that are activated by the largest principal tensile stress and grow damage at a fixed fraction of the longitudinal wave speed (with the flaw thresholds fixed per element). Second is a simplified, shear-activated Grady-Kipp law, which damages material where it is crushed rather than where it is pulled apart. In either case damaged material carries only a fraction $(1-D)$ of its deviatoric stress and of its tension (compression is unaffected), so that fully-fractured material cannot pull itself back together. Porous compaction follows the P-$\alpha$ model of \citet{jutzi:2008.porous.bodies.impact.sph.p.alpha.porosity.model}. Because the solids are evolved with the same meshless solvers as the fluids, considerable effort has gone into the numerical pathologies specific to strength models: a tensile-instability correction \citep{swegle:1995.sph.stability,monaghan:2000.sph.tensile.instability} prevents material in tension from clumping into pairs, and is smoothly switched off in elements that have recently flowed plastically (tracked by a decaying ``recent-yield memory'') where it is unnecessary and can drive a runaway; faces between elements with ill-conditioned gradient matrices (e.g.\ strongly compressed or disordered cells at a contact) are blended smoothly toward the kernel-gradient (SPH-like) face; an impedance-weighted face dissipation, acting on the velocity jump left between the reconstructed face states, supplies the shock dissipation of the deviatoric stress and controls zero-energy (hourglass) modes without damping resolved shear; and the kernel surface-volume correction of \citet{reinhardt.stadel:2017.giant.impact.numerics.tillotson.presets.kernel.surface.volume.correction} allows sharp, single-cell free surfaces. Materials can be drawn from six named Tillotson presets (granite, basalt, iron, ice, olivine/dunite, and water, with parameters from \citealt{reinhardt.stadel:2017.giant.impact.numerics.tillotson.presets.kernel.surface.volume.correction}), arbitrary custom Tillotson parameters, or up to seven simultaneous ANEOS/SESAME tables (e.g.\ the M-ANEOS forsterite and iron tables of \citealt{stewart:2019.forsterite.m.aneos.table.giant.impacts}), each with its own shear modulus, yield strength, flaw distribution, fracture law, and porosity parameters, and a simple radiogenic-plus-accretional heating source is available for planetary bodies. Since the composition and flaw assignments follow each element's mass, these modules require one of the fixed-mass element methods (e.g.\ MFM or SPH). The test suite includes elastic tension waves, the uniform-tension tensile-instability problem \citep{swegle:1995.sph.stability}, the clamped oscillating plate \citep{gray:2001.sph.elastic.dynamics.oscillating.plate.tensile.stability}, the Taylor anvil \citep{taylor:1948.taylor.anvil.dynamic.yield.stress.from.flattening.of.rod,wilkins.guinan:1973.taylor.impact.copper.rods.plastic.flow.benchmark}, rubber, stiff, plastic (clay-like), and brittle ring collisions (Fig.~\ref{fig:rings}), basalt cratering with damage and porosity, porous shock compaction compared to the exact Rankine-Hugoniot solution, grain-to-solid promotion, and layered self-gravitating planets in hydrostatic equilibrium.

\begin{table*}
\trefreset
\centering
\caption{Physics census III: radiation/neutrinos, thermochemistry, and cooling  (\S~\ref{sec:phys:cooling},\,\ref{sec:phys:rt}). Notation as in Table~\ref{tbl:plasma}.}
\label{tbl:radchem}
\scriptsize
\begin{tabular}{H{0.24\textwidth} P{0.60\textwidth} P{0.08\textwidth}}
\hline\hline
Sub-area & Representative options & Ref(s). \\
\hline
\multicolumn{3}{l}{\em Cooling \&\ thermochemistry} \\
\quad Default network & implicit network solve, optically thick+thin; coupled to radiation, dust, neutrino, hydrodynamics, \hfill \break cosmic ray networks; H/He+metals+dust+molecules+cosmic rays+radiation & \tref{hopkins:fire3.methods,hopkins:superzoom.overview,hopkins:superzoom.agn.disks.to.isco.with.gizmo.rad.thermochemical.properties.nlte.multiphase.resolution.studies,grudic:starforge.methods} \\
\quad Molecular networks & array of model choices, from fit-based $\to$ explicit non-equilibrium H$_2$ integration & \tref{krumholz:2011.molecular.prescription,hopkins:fire3.methods,christensen:2023.strong.env.and.form.time.dept.mstar.mhalo.sats.not.same.as.field} \\
\quad Multi-temperature & separate $T_{\rm e}$, $T_{\rm ion}$; Coulomb equilibration; independent radiation/dust/excitation $T_{\rm r,d,x}$ & \tref{grudic:starforge.methods,hopkins:superzoom.agn.disks.to.isco.with.gizmo.rad.thermochemical.properties.nlte.multiphase.resolution.studies} \\
\quad External libraries & pre-built hooks for GRACKLE; CHIMES, Glover+Clark, DarkKrome & \tref{smith:2017.grackle.chemistry.cooling.library,richings:2022.fire.chimes,lupi:2017.gizmo.galaxy.form.methods,roy:2024.dwarf.properties.atomic.dark.matter.mass.profiles.significant.space.ruled.out} \\
\quad Simple models & $\beta$-cooling; effective-EOS subgrid ISM; user hooks & \tref{springel:multiphase,deng:gravito.turb.frag.convergence.gizmo.methods} \\
\hline
\multicolumn{3}{l}{\em Radiation/neutrino transport \&\ RHD} \\
\quad Solvers & M1; FLD; OTVET; VET; LEBRON; explicit ray-grid; Monte-Carlo-style Vlasov & \tref{jiang:2014.rhd.solver.local,hopkins:2019.grudic.photon.momentum.rad.pressure.coupling,hopkins:fire2.methods,hopkins:radiation.methods,grudic:starforge.methods} \\
\quad Bands & arbitrary multi-band; pre-built X-ray, H/HeI/HeII-ionizing, EUV, Lyman-Werner, photo-electric/NUV, \hfill \break  optical/NIR, far-IR, free-free, neutrino, gray bands & \tref{hopkins:fire2.methods,hopkins:fire3.methods,hopkins:superzoom.overview,hopkins:superzoom.agn.disks.to.isco.with.gizmo.rad.thermochemical.properties.nlte.multiphase.resolution.studies,grudic:starforge.methods} \\
\quad Adaptive bands & adaptive quasi-blackbody/broad-wavelength bands; user-defined bands & \tref{grudic:starforge.methods} \\
\quad Sources & arbitrary gas/dust/star/sink/black hole/solid emission; anisotropic & \tref{hopkins:2019.grudic.photon.momentum.rad.pressure.coupling,hopkins:radiation.methods,williamson:2020.rad.hydro.agn.sims.with.gizmo,lupi:2022.qso.feedback.gizmo.radiation.and.others.z6} \\
\quad Opacities & tabulated grey; wavelength-dependent from grain+gas thermochemistry & \tref{hopkins:superzoom.agn.disks.to.isco.with.gizmo.rad.thermochemical.properties.nlte.multiphase.resolution.studies} \\
\quad Thermochem.\ coupling & photo-ionization, photoelectric, Compton, resonant, free-free, arbitrary line+continuum & \tref{hopkins:fire3.methods,hopkins:superzoom.agn.disks.to.isco.with.gizmo.rad.thermochemical.properties.nlte.multiphase.resolution.studies,grudic:starforge.methods} \\
\quad Multi-temperature & separate radiation/dust/gas/excitation temperatures evolved & \tref{hopkins:superzoom.agn.disks.to.isco.with.gizmo.rad.thermochemical.properties.nlte.multiphase.resolution.studies,grudic:starforge.methods} \\
\quad Numerics & reduced-$c$; comoving/mixed-frame options; transport sub-cycling & \tref{liu:2019.radiation.signatures.early.structure.formation.gizmo.sims,cocchiararo:2025.bh.binary.w.rad.hydro.gizmo.sims,ni:2025.rhd.gizmo.ppd.sims.fragmentation.gas.giant.formation.improved.m1.method.from.deng.group.in.gizmo} \\
\hline\hline
\end{tabular}
\treflegend
\end{table*}

\begin{figure*}
\centering
\includegraphics[width=0.98\textwidth]{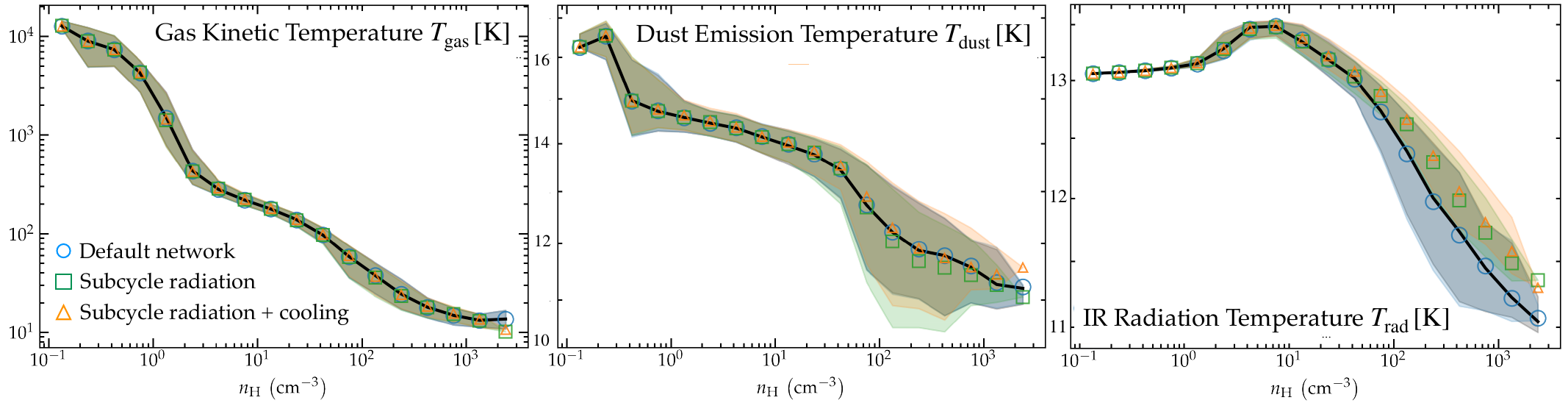}
\caption{The radiation package evolves multiple temperatures independently, with no forced equality (\S~\ref{sec:phys:rt}), shown here for a radiating, cooling molecular-cloud test as functions of gas density $n_{\rm H}$. {\em Left:} the gas (kinetic) temperature; {\em centre:} the dust temperature; {\em right:} the radiation temperature. The three differ substantially across the density range, as they must in any regime where dust-gas thermal coupling and the radiation field are not in equilibrium. 
\label{fig:multitemp}}
\end{figure*}

\subsection{Cooling and thermochemistry}
\label{sec:phys:cooling}

\GIZMO\ supports a wide range of treatments of radiative cooling and radiation-hydrodynamics fully-coupled to non-equilibrium or equilibrium thermochemistry in-code. 
The thermochemical update can call external libraries: e.g.\ existing pre-built hooks include libraries such as the ISM-chemistry codes \GRACKLE\ \citep{smith:2017.grackle.chemistry.cooling.library} and \CHIMES\ \citep{richings:2014.cooling.tables,richings:2022.fire.chimes}, the latter leveraging explicit hooks to \GIZMO's self-shielding, HII-region, stellar-UV-coupling, and turbulent-diffusion sub-grid models, as well as \texttt{SkyNet} for nuclear reactions (described above). The generic hooks have also been used to call external libraries like \texttt{KROME} \citep[ISM;][]{krome:2014.chemistry,lupi:2017.gizmo.galaxy.form.methods}, or the \citet{2014MNRAS.437....9G} ISM network \citep{lahen:2020.griffin.sims}, or \texttt{DarkKROME} \citep[for exotic particle-dark matter chemistry;][]{ryan.2022:dark.krome,roy:2024.dwarf.properties.atomic.dark.matter.mass.profiles.significant.space.ruled.out}. 
There is also an extensive built-in cooling+thermochemistry library designed for ISM/circumstellar/accretion-disk/cosmological non-degenerate non-nuclear-burning gases, which follows \citet{grudic:starforge.methods,hopkins:fire3.methods} and includes equilibrium or partially-non-equilibrium H, He, metal-line, molecular, dust, fine-structure, Coulomb, cosmic-ray, photoelectric, multi-temperature (separately-evolved electron, ion, kinetic, excitation, dust, and radiation temperatures; see Fig.~\ref{fig:multitemp}), and self-shielding processes -- designed and vetted for temperatures $T \sim 1-10^{10}\,{\rm K}$ and densities $n \sim 10^{-8} -10^{16}\,{\rm cm^{-3}}$ \citep{hopkins:superzoom.agn.disks.to.isco.with.gizmo.rad.thermochemical.properties.nlte.multiphase.resolution.studies}. 
This built-in network allows a variety of selectable treatments: e.g.\ the molecular hydrogen can follow explicit non-equilibrium integration of an H$_2$ formation/destruction network, equilibrium abundances, approximate density-temperature fits, or different sub-grid models. And the equation of state can be chosen independently, as described above. Simpler prescriptions (e.g.\ $\beta$-cooling) are also available. 

\subsection{Radiation transport and radiation hydrodynamics}
\label{sec:phys:rt}

The radiation package supports multi-method, multi-band radiation hydrodynamics tightly coupled to the thermochemistry. Several transport solvers are available and interchangeable --- flux-limited diffusion, the M1 two-moment method, the optically-thin variable Eddington tensor (OTVET) method \citep{hopkins:2019.grudic.photon.momentum.rad.pressure.coupling}, the ray-based locally-extincted-background (LEBRON) approximation used in much of \FIRE\ \citep{hopkins:fire2.methods}, and an explicit ray-grid transport option from \citet{jiang:2014.rhd.solver.local} --- all sharing the same band, opacity, source, and thermochemical-coupling infrastructure. The code can carry an arbitrary number of frequency bands, including a large set of pre-computed, named bands spanning hard and soft X-rays, the H- and He-ionizing continuum, Lyman-Werner, the far- and near-UV, the optical and near-IR, and the (reprocessed) infrared, as well as adaptive grey-body/wavelength bands and fully user-specified bands. Source functions can be drawn from arbitrary emission by gas, dust, stars, sinks, black holes, or (for planetary and impact problems) solid material, with anisotropic source weighting where appropriate (e.g.\ for collimated jets). The radiation is coupled at both ends of the thermochemical network --- photo-ionization, photo-heating, photo-electric heating, Compton heating/cooling, radiation pressure (from both absorption and scattering), and the stiff absorption and re-radiation that dominate optically-thick regions are all treated self-consistently. We stress that the code does {\em not} assume a single temperature: the radiation, dust, kinetic/thermal gas, and chemical-excitation temperatures are evolved separately, with no forced equality among them (Fig.~\ref{fig:multitemp}), and radiation interacts with explicit dust particulates (\S~\ref{sec:phys:dust}) through a channel distinct from its interaction with the gas fluid. Reduced-speed-of-light and comoving/mixed-frame formulations, and sub-cycling of the transport, are available throughout.

\begin{table*}
\trefreset
\centering
\caption{Physics census V: star formation, stellar feedback, and black holes/sinks (\S~\ref{sec:phys:galsf},\,\ref{sec:phys:sf},\,\ref{sec:phys:bh}). Notation as in Table~\ref{tbl:plasma}.}
\label{tbl:sfbh}
\scriptsize
\begin{tabular}{H{0.24\textwidth} P{0.60\textwidth} P{0.08\textwidth}}
\hline\hline
Sub-area & Representative options & Ref(s). \\
\hline
\multicolumn{3}{l}{\em Galaxy-scale (stellar-population) star formation \&\ feedback} \\
\quad Star formation criteria & density, virial, converging-flow, tidal/Hill, Jeans, molecular & \tref{hopkins:fire3.methods,guszejnov:2018.isothermal.nocutoff,grudic:cluster.properties,grudic:2022.sf.fullstarforge.imf} \\
\quad Star formation efficiency & fixed; smooth functions; empirical; multi-free-fall/turbulence-regulated & \tref{federrath:2012.sfe.pwrspec.vs.time.sims,kim:gc.form.FIRE,ma:2020.globular.form.highz.sims} \\
\quad Subgrid ISM/winds & effective-EOS + subgrid winds (constant/halo/$\sigma$-scaled); & \tref{springel:multiphase,oppenheimer:metal.enrichment.momentum.winds,vogelsberger:illustris.nature} \\
\quad & \ \ \ \ SIMBA-, TNG-like wind/feedback scalings & \tref{2019MNRAS.486.2827D,pillepich:2018.illustris.tng,cui:2022.gizmo.simba.largevolume.sims} \\
\quad Stochastic-thermal & EAGLE-like stochastic thermal feedback & \tref{dalla.vecchia:target.temperature.sne.delayed.cooling.feedback,crain:eagle.sims,hopkins:sne.methods} \\
\quad Delayed-cooling & GASOLINE/ChaNGa-like blast-wave feedback & \tref{stinson:2006.sne.fb.recipe,hopkins:sne.methods} \\
\quad Explicit (FIRE) & mechanical SNe + winds; HII heating; radiation pressure & \tref{hopkins:fire2.methods,hopkins:fire3.methods,hopkins:sne.methods,hopkins:2024.terminal.momentum.scalings.importance} \\
\quad Yields & stellar-evolution yields; age-tracer passive scalars & \tref{muley:2020.fire.nugrid.yield.tests,hopkins:fire3.methods} \\
\hline
\multicolumn{3}{l}{\em Resolved (individual-star) star formation} \\
\quad STARFORGE & single-star sinks; explicit (proto+MS) stellar evolution; jets; winds; SNe & \tref{grudic:starforge.methods,guszejnov:starforge.environment.multiplicity} \\
\quad Discrete IMF & quantized, individually-tracked massive stars & \tref{su:discrete.imf.fx.fire,grudic:2019.imf.sampling.fx.on.gmc.destruction,steinwandel:2023.dwarf.galaxy.runaway.stars.imf.sampling.feedback} \\
\quad Hybrid framework & population + resolved + hyper-refinement in one run (FORGE'd-in-FIRE) & \tref{daa:20.hyperrefinement.bh.growth,hopkins:superzoom.overview,hopkins:superzoom.disk,hopkins:superzoom.imf} \\
\hline
\multicolumn{3}{l}{\em Black holes \&\ sinks} \\
\quad Seeding & from dense self-gravitating gas; FOF-based; dynamic-mass boost & \tref{angles.alcazar:grav.torque.accretion.cosmo.sim.implications,wellons:2022.smbh.growth} \\
\quad Dynamics & discrete dynamical friction; smoothed repositioning & \tref{ma:2021.seed.sink.inefficient.fire,wellons:2022.smbh.growth} \\
\quad Accretion & gravitational capture; gravitational-torque family; $\alpha$-disk; Bondi-Hoyle & \tref{hopkins.quataert:2011.analytic.angular.momentum.transport.gravitational.torques,angles.alcazar:grav.torque.accretion.cosmo.sim.implications,wellons:2022.smbh.growth,grudic:starforge.methods} \\
\quad Mechanical feedback & kinetic+thermal; isotropic or collimated; spawned jet particles or kicks; local or nonlocal & \tref{guszejnov:2020.starforge.jets,su:2021.agn.jet.params.vs.quenching,wellons:2022.smbh.growth} \\
\quad Radiation+cosmic ray feedback & full coupling to cosmic ray+radiation networks; leptonic or hadronic jets;  \hfill \break Compton/ionization/continuum/radiation pressure; sub-grid or on-grid reprocessing & \tref{grudic:starforge.methods,hopkins:fire3.methods,su:turb.crs.quench} \\
\quad General relativity & background Kerr metrics with MFM/MFV hydro & \tref{lupi:2022.gr.gizmo,fedrigo.lupi:2025.grmhd.gizmo} \\ 
\hline\hline
\end{tabular}
\treflegend
\end{table*}

\subsection{Galaxy-scale star formation and feedback}
\label{sec:phys:galsf}

\GIZMO\ provides a broad menu of galaxy-scale (i.e.\ stellar-population, rather than individual-star) star-formation and feedback prescriptions, of which the \FIRE\ physics is only one. A user can choose the star-formation criteria (density, virial/self-gravitating, converging-flow, tidal/Hill, Jeans, molecular/self-shielding, and combinations thereof) and efficiency model (fixed-efficiency, or a multi-free-fall/turbulence-regulated form; \citealt{federrath:2012.sfe.pwrspec.vs.time.sims,semenov:non.universal.sfe.on.freefall,hopkins:fire3.methods}). For the unresolved ISM and its feedback, the available sub-grid model selection spans much of the range used across the field, including (but not limited to): the Springel-Hernquist effective-equation-of-state plus sub-grid wind model \citep{springel:multiphase}, with wind scalings that can be set to constant, halo-mass-dependent \citep{oppenheimer:metal.enrichment.momentum.winds}, or local-velocity-dispersion-dependent \citep{vogelsberger:illustris.nature} forms in the spirit of the {\small SIMBA} \citep{2019MNRAS.486.2827D} and {\small IllustrisTNG} \citep{pillepich:2018.illustris.tng} models; stochastic-thermal feedback in the spirit of {\small EAGLE} \citep{dalla.vecchia:target.temperature.sne.delayed.cooling.feedback,crain:eagle.sims}; delayed-cooling/blast-wave feedback in the spirit of {\small GASOLINE}/{\small ChaNGa} \citep{stinson:2006.sne.fb.recipe}; and the explicit, mechanically-resolved supernova, stellar-wind, photo-ionization, and radiation-pressure feedback of the \FIRE\ model \citep{hopkins:fire2.methods,hopkins:fire3.methods}. Stellar-evolution yields and age-tracer passive scalars (for flexible post-processing of arbitrary yield sets) are available across these choices. This breadth makes \GIZMO\ a natural platform not only for production galaxy-formation simulations but for controlled comparisons among sub-grid prescriptions within a single code.

\begin{figure*}
\centering
\includegraphics[width=0.99\textwidth]{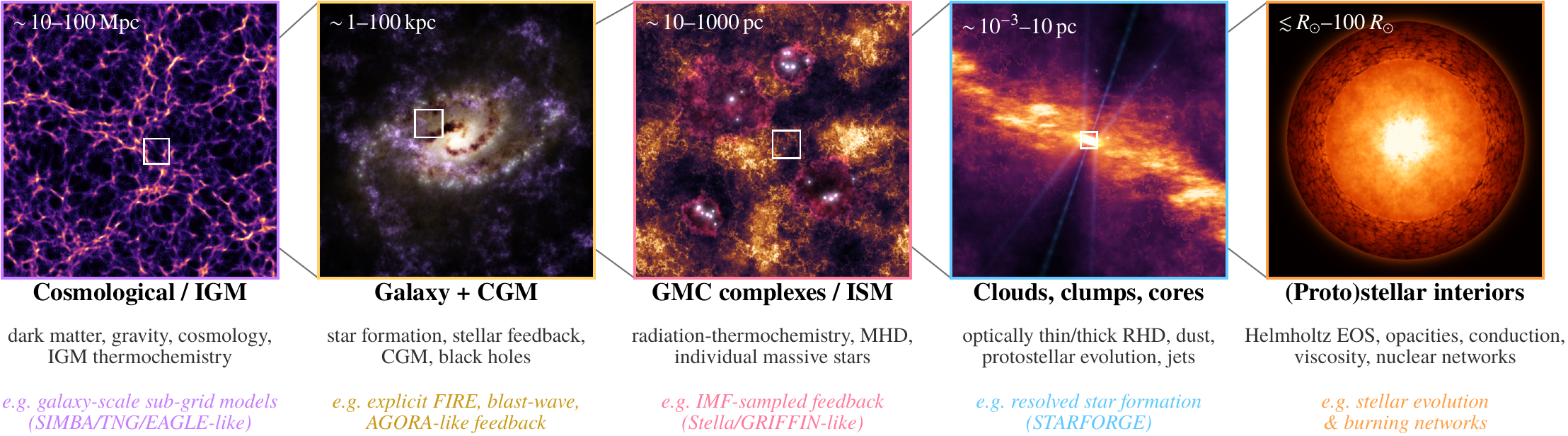}\\[2mm]
\includegraphics[width=0.99\textwidth]{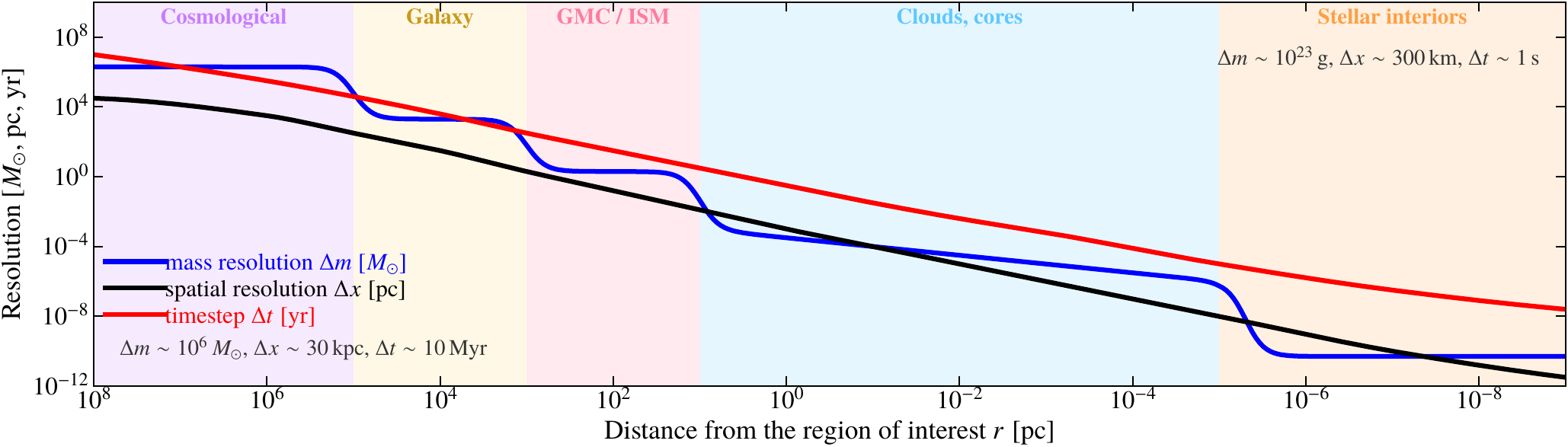}
\caption{Heuristic example of extreme-dynamic range multi-physics problems which can be simulated in \GIZMO\ (\S~\ref{sec:physics}).
Left-to-right we ``zoom in'' from large-to-small scales: here from cosmological/IGM through CGM+galaxy to ISM/massive-GMC to individual cloud/clump/core to stellar interior and core. 
For each we show a cartoon map, and lit some of the key physics that are important at those scales and some example modules in \GIZMO\ which are designed for modeling those physics at that resolution/spatial scale. We illustrate how the resolution in space $\Delta x$, mass $\Delta m$, and time $\Delta t$ would vary with position. 
The combination of physics modules that are {\em mutually-compatible} and can be enabled in a consistent manner (e.g.\ coherent physics like MHD and thermochemistry across scals, with different local-resolution-aware star formation and stellar feedback models where the stars are un-resolved; \S~\ref{sec:phys:galsf}-\ref{sec:phys:sf}), hyper-Lagrangian refinement (Table~\ref{tbl:methods}), and extreme hierarchical time acceleration tools (\S~\ref{sec:opt:algo}) enable these simulations with $\gtrsim 15$ orders-of-magnitude span in scale. 
This is loosely based on the cosmological Pop-III simulations in \citet{meziani:2026.protostellar.outflows.important.for.pop3.stars}, other examples (each with its own physics modules) might simulate: down to black holes and their accretion disks \citep{hopkins:superzoom.agn.disks.to.isco.with.gizmo.rad.thermochemical.properties.nlte.multiphase.resolution.studies}; to planets and planetary interiors; from patches of the ISM/CGM/IGM down to kinetic-particle-in-cell plasma scales; into tiny dark matter structures (e.g.\ axion-minihalos); or to individual dust grains/pebbles/rocky bodies.
\label{fig:refine}}\vspace{-0.5cm}
\end{figure*}

\subsection{Resolved star/sink-particle formation and hybrid frameworks}
\label{sec:phys:sf}

For problems that \textit{resolve} individual stars or sinks (e.g.\ individual accreting sink particles whose mass function is predicted, not assumed or sub-grid modeled), \GIZMO\ again offers a range of options of which \STARFORGE\ \citep{grudic:starforge.methods,guszejnov:starforge.environment.multiplicity} is one. Sink/star particles can form from gas satisfying a configurable set of criteria, accrete by gravitational capture or other estimators, and (in the \STARFORGE\ limit) follow individual (proto)stellar-evolution tracks with accretion luminosity, protostellar jets, main-sequence and evolved stellar winds, and single-star supernovae, integrated with the 4th-order Hermite and hard-binary super-timestepping machinery (\S~\ref{sec:opt:algo}) for resolved multiple systems. Between the fully-resolved and population-averaged limits for star formation specifically sits discrete IMF sampling \citep{su:discrete.imf.fx.fire,steinwandel:2023.dwarf.galaxy.runaway.stars.imf.sampling.feedback}, in which a stellar population is represented by a quantized, individually-tracked set of massive stars. Importantly, these limits are not mutually exclusive: the code supports a {\em hybrid} framework --- the approach underlying the ``{\small FORGE}'d-in-{\small FIRE}'' super-Lagrangian runs \citep{hopkins:superzoom.overview} --- in which population-averaged, IMF-sampled, and individually-resolved star-formation models coexist in a single simulation, with super-Lagrangian (e.g.\ Jeans-mass) hyper-refinement bridging galaxy and star-forming-core scales (Fig.~\ref{fig:refine}), so that a galaxy-scale calculation can resolve individual stars and their feedback in selected sub-regions without a globally-prohibitive element count.

\begin{table*}
\trefreset
\centering
\caption{Physics census VI: cosmology, the dark sector, and structure finding/outputs (\S~\ref{sec:phys:dm}). The dark-sector models share the cosmological-integration machinery; the structure-finding tools are the associated on-the-fly analysis layer. Notation as in Table~\ref{tbl:plasma}.}
\label{tbl:cosmo}
\scriptsize
\begin{tabular}{H{0.24\textwidth} P{0.60\textwidth} P{0.08\textwidth}}
\hline\hline
Sub-area & Representative options & Ref(s). \\
\hline
\multicolumn{3}{l}{\em Cosmological integration} \\
\quad Background & arbitrary $H(z)$, $\Omega(z)$, dark-energy $w(z)$, $G(t)$ & \tref{hopkins:gizmo,hopkins:2014.gizmo.ascl.source.code.record} \\
\quad Initial conditions & arbitrary power spectra/transfer functions & \tref{bozek:warm.dm.fire} \\
\hline
\multicolumn{3}{l}{\em Dark sector / dark matter (DM)} \\
\quad Self-interacting DM & velocity-dependent; (in)elastic; dissipative; composite; excited-state; annihilating & \tref{rocha:2013.sidm.sims,robles:sidm.on.fire,fitts:2019.fire.dwarfs.sidm.wdm.cdm,vargya:2022.sidm.fire.mw.halo.shapes.rounder.but.baryons.dominate,shen:2021.dissipative.dm.dwarfs.fire,shen:2022.dissipative.dm.obs.signatures} \\
\quad Wave/scalar DM & fuzzy/scalar-field (Madelung \&\ direct-SPE) & \tref{hopkins:2019.stable.fuzzy.dm.methods,mocz:2015.schrodinger.eqn.solutions.sph} \\
\quad Long-range/fifth-force & scalar-field-mediated, dynamically-screened & \tref{nusser:2005.long.range.scalar.dm.fifth.force.structure.formation.nbody,keselman:2010.screened.scalar.fifth.force.dark.sector.nbody.cosmology.constraints}, \thiswork \\
\quad Other DM (PBH, Atomic) & primordial black hole (PBH; via sinks); mirror/atomic (via multi-fluid) & \tref{zhang:2025.massive.pbh.seeds.accelerate.first.galaxy.assembly.gizmo.sims,roy:2023.atomic.dark.matter.fire,roy:2024.dwarf.properties.atomic.dark.matter.mass.profiles.significant.space.ruled.out} \\
\quad DM heating & continuous gas heating from DM annihilation and/or decay & \thiswork \\
\hline
\multicolumn{3}{l}{\em Structure finding \&\ on-the-fly outputs} \\
\quad Friends-of-friends (FOF) & on-the-fly groups; primary/secondary link types & \tref{springel:gadget} \\
\quad Subhalos (SubFind) & subhalo identification; multi-overdensity, per-group baryons & \tref{springel:2001.subfind.populating.cluster.galaxies} \\
\quad Correlations & two-point function; power spectra & \tref{springel:2021.gadget4.fmm.hierarchical.timestep.domain.split.by.timebin.public.code} \\
\quad Output fields & configurable per-snapshot diagnostics; HDF5 compression & \thiswork \\
\hline\hline
\end{tabular}
\treflegend
\end{table*}

\subsection{Black holes and sink particles}
\label{sec:phys:bh}

Black holes, stars, and planets are all handled through a common sink-particle framework, specialized by the accretion and feedback callbacks attached to each. Sink/black-hole formation can proceed from friends-of-friends groups or directly from dense, self-gravitating gas; accretion can be modelled by gravitational capture or by the gravitational-torque ``analytic angular-momentum'' family of \citet{hopkins.quataert:2011.analytic.angular.momentum.transport.gravitational.torques} and its descendants \citep{angles.alcazar:grav.torque.accretion.cosmo.sim.implications}, with an optional viscous $\alpha$-disk reservoir, Eddington limiting, and feedback-corrected accretion; and feedback can be injected as thermal energy, mechanical/kinetic winds (isotropic or collimated), explicit spawned wind/jet elements \citep{su:2021.agn.jet.params.vs.quenching}, Compton and photo-ionization heating, radiation pressure, and cosmic-ray injection. Discrete-particle dynamical friction \citep{ma:2021.seed.sink.inefficient.fire} and smoothed-repositioning \citep{wellons:2022.smbh.growth} options control the sink dynamics. Primordial black holes can be followed within this same machinery. Following \citet{lupi:2022.gr.gizmo}, users have the option for general-relativitistic hydrodynamics (GRHD) in a fixed Kerr metric: extensions of this for GRMHD \citep{fedrigo.lupi:2025.grmhd.gizmo} and time-dependent (e.g.\ binary BH) metrics \citep{fedrigo.lupi:2025.time.dependent.metric.gizmo} have been developed and are being tested.

\subsection{Cosmology, the dark sector, and structure finding}
\label{sec:phys:dm}

The code supports arbitrary cosmological initial conditions and power spectra, and arbitrary expansion histories: time-dependent $\Omega$'s, $H(z)$, dark-energy equation of state, and even a time-varying gravitational ``constant'' $G(t)$. Beyond collisionless cold dark matter, it implements velocity-dependent or independent and elastic or inelastic self-interacting dark matter --- including dissipative, composite, and excited-state variants \citep{rocha:2013.sidm.sims,shen:2021.dissipative.dm.dwarfs.fire,shen:2022.dissipative.dm.obs.signatures}; long-range (light-mediator) self-interacting or ``fifth-force'' dark matter mediated by a dynamically-screened scalar field; ultralight scalar-field/``fuzzy'' dark matter \citep{hopkins:2019.stable.fuzzy.dm.methods}; primordial-black-hole dark matter (through the sink-particle machinery, \S~\ref{sec:phys:bh}); and atomic/``mirror'' dark matter (through the multi-fluid framework, \S~\ref{sec:phys:multifluid}; \citealt{roy:2023.atomic.dark.matter.fire}); baryon--dark matter cross-interactions \citep[collisions and heating;][]{hainje:2026.dm.baryon.interactions.application.isolated.disk.galaxy}; as well as continuous gas heating from dark-matter annihilation and/or decay. Closely associated with the cosmological machinery are the on-the-fly analysis tools: friends-of-friends \citep{springel:gadget} and \textsc{SubFind} \citep{springel:2001.subfind.populating.cluster.galaxies} group-finding (with their sub-options for link types, multiple overdensity definitions, velocity dispersions, and per-group baryonic properties), two-point correlation functions, power spectra, light-cone outputs, and a broad set of configurable per-snapshot output fields.

\section{Illustrative Tests and Performance}
\label{sec:performance}

\subsection{Validation}
\label{sec:perf:valid}

The new version of \GIZMO\ has been validated in two ways. Some examples are provided in Figs.~\ref{fig:testsuite}-\ref{fig:testsuite.ims}. 

\paragraph{Test problems with known/reference solutions.} Every test problem in the test suite for which a known/reference solution exists has been validated to reproduce a known solution to within an accepted error tolerance, \textit{and} to reproduce the expected scaling of the L1 error norm for the algorithm (usually first or second order). For code examples with multiple algorithms (e.g.\ MFM or MFV hydrodynamic solver choices) this has been applied to all valid solvers. These include the extensive tests of the \GIZMO\ hydrodynamics and self-gravity methods in \addref{\citet{hopkins:gizmo}}, MHD algorithms in \addref{\citet{hopkins:mhd.gizmo,hopkins:cg.mhd.gizmo}}, radiation-hydrodynamics in \addref{\citet{hopkins:2019.grudic.photon.momentum.rad.pressure.coupling,hopkins:radiation.methods,grudic:starforge.methods}}, diffusion operators in \addref{\citet{hopkins:gizmo.diffusion}}, cosmic-ray transport problems in \addref{\citet{hopkins:m1.cr.closure,hopkins:cr.spectra.accurate.integration}}, MHD-PIC operators in \addref{\citet{ji:2021.mhd.pic.rsol,ji:2021.cr.mhd.pic.dust.sims}}, sink-particle operations in \addref{\citet{grudic:starforge.methods}}, and many more. These include, but are not limited to: a wide variety of shocktubes (hydrodynamic \&\ magnetized shocks, cosmic-ray dominated shocks, radiative shocks, C-shocks and Hall-mediated shocks for non-ideal MHD, I-shocks for ionization fronts, shocktubes with different ANEOS material equations-of-state, interacting blastwave multi-shocks, reflecting shocks), problems like the Brio-Wu, current sheet, dust-laden wave (``dustywave''), Evrard collapse, field-loop advection, linear Biermann battery growth, Gresho vortex, Hall-MHD wave-damping and wave-frequency, evolution of equilibrium Hernquist and Plummer sphere collisionless profiles, HII region ionization profile and expansion, two-fluid ion-neutral drag damping and coupled waves, MHD rotors, square or complex contact discontinuity advection, Rayleigh-Taylor and Kelvin-Helmholtz instabilities (magnetized and unmagnetized), Jutzi cratering and crushing, porous (P-$\alpha$) shock compaction, elastic tension waves and uniform-tension boxes (tensile-instability checks), the clamped oscillating plate, the Taylor anvil, grain-to-solid promotion, hydrostatic layered planets, razor-thin Keplerian (analytic-potential) disk evolution, Sedov un-magnetized and strongly-magnetized blastwaves, linear and non-linear magnetorotational instabilities in shearing boxes, the Noh collapse, nuclear equilibrium burning or detonation, Orszag-Tang vortices, rubber ring collision and bounce and fracture, the radiation-transport single-clump ``shadowing'' test, continuous wind injection/expansion, two-temperature equilibrium cooling and shocks, magnetized and unmagnetized and dust-laden and cosmic-ray and radiation-coupled soundwaves, the Zeldovich cosmological collapse and pancake (collisionless, hydrodynamic, and magnetized), general-relativistic shocktubes \&\ TOV star \&\ accretion, few-body Hermite orbit integration, single-star winds and supernovae, on-the-fly friends-of-friends and {\small SubFind} group finding, and unit tests of the ANEOS, Helmholtz, and nuclear-network solvers. The built-in test problem suite includes all of these with comparison to the known/reference solutions, and often additional demands (e.g.\ upper limits to the allowed $\nabla\cdot{\bf B}$ for MHD problems using divergence-cleaning, maximum allowed energy-conservation-error tolerance for self-gravity problems utilizing approximate tree-gravity with drifted trees, etc.). 

\paragraph{Community-studied problems and problems with legacy-code solutions.} Some test problems have no agreed-upon converged reference solution defined by either analytic solution or sufficiently-high-resolution numerical integration, but do have either a community consensus on ``reasonable'' behavior at some fixed resolution, or at least a reference to the legacy, vetted \GIZMO\ solution from legacy code for the same initial conditions and parameter settings. We include a number of these in our test suite and have validated that the new code gives solutions in every case within the error envelope of these prior solutions. These include: the Santa Barbara galaxy cluster cosmological simulation \addref{\citep{frenk:1999.sb.cluster}}, the hydrodynamic ``blob'' test \addref{\citep{agertz:2007.sph.grid.mixing}}, the {\small AGORA} community-code-comparison single isolated galaxy with star formation and stellar feedback \addref{\citep{kim:agora.isolated.disk.test}}, the Shu collapse test to a point source with different equations-of-state \addref{\citep{shu:isothermal.sphere.collapse}}, the collapsing magnetized protostellar core+jet test \mayberef{\citep{hennebelle:2008.protostellar.jets,hopkins:mhd.gizmo}}, magnetized Bondi-Hoyle accretion, simple giant impact/collisions, collisionless multi-stream interactions, few-body idealized $N$-body integration, cooling and radiation shielding in a ``live'' multi-physics molecular cloud. 

Every one of these test problems has appeared in previous \GIZMO\ methods papers that actually test the numerical physics algorithms themselves. 
And legacy \GIZMO\ has been cross-compared to other community codes in dozens of studies spanning a wide range of physics \citep[for a few examples, see e.g.][]{kim:2013.AGORA,agora:2024.cosmo.sims.gizmo.forms.disks.early.in.controlled.numerical.testing}\addref{\citep{roca.fabrega:2021.agora.cosmorun.mw.halo.gizmo.and.other.codes.converge.with.calibrated.feedback,hu:2023.code.comparison.resolved.sne.dwarf.gizmo.mfm.vs.eulerian.lagrangian.methods.broadly.agree,huang:2019.cosmo.sim.code.comparison,fletcher:2019.gizmo.vs.many.codes.comparison.migration.orbital.dynamics.detailed.differences.in.gap.accretion.dynamics.from.sink.and.numerical.viscosities,meskhidze:2022.gizmo.arepo.code.comparison.sidm.sims.very.similar,duffell:2024.santa.barbara.binary.disk.code.comparison.gizmo.tests.comparable.ideal.performance,derdzinski:2025.emri.simulations.code.comparison.gizmo.looks.quite.good.disk.spreading.common.to.all.lagrangian.codes.bc.boundary.conditions.but.behaves.well.vetted.well.for.long.disk.integration}}. We stress that all we have done here is confirm that our new port of the backend parallelism executing those identical algorithms actually gives consistent solutions for the same problems. 
The port is physics-complete and reproduces the legacy results to within the expected tolerances on every test problem in the suite. With deterministic reductions the output matches the legacy CPU build to roundoff at fixed parallel layout; with the default (faster) non-deterministic reductions the globally-conserved quantities (mass, momentum, energy, magnetic helicity) agree to roundoff, while integrated and statistical diagnostics --- including, for full cosmological galaxy-formation runs, the star-formation history and the gas, stellar, and halo-profile properties --- agree at the $\lesssim1\%$ level set by the chaotic, $N$-body-like sensitivity of these systems to roundoff-level perturbations \citep{keller:stochastic.gal.form.fx}.
Therefore we do not wish to belabor the code validation: the conclusion is that the accuracy of the new \GIZMO\ is as good, or as bad, as the legacy code. This is a performance and portability port, not a new numerical method.

\begin{figure}
\centering
\includegraphics[width=0.98\columnwidth]{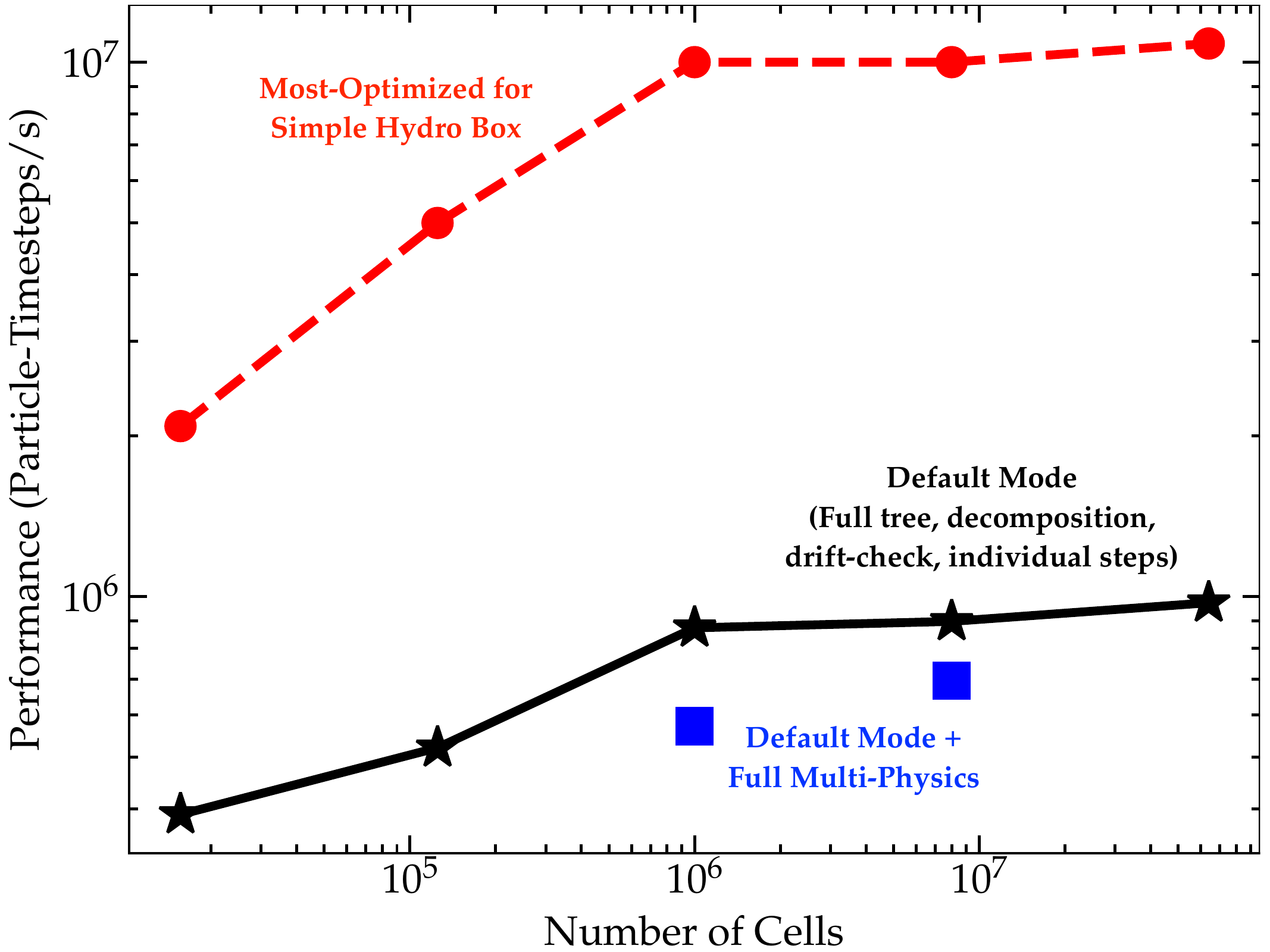}
\caption{GIZMO performance/throughput on a single GPU (\S~\ref{sec:perf:throughput}; OLCF Frontier rank+MI250X). We compare a simple pure-hydrodynamic box with modest (Poisson) density fluctuations, and different cell number. Run just with default settings ({\em black}), throughput saturates at $\sim 10^{6}$ cell-timesteps per second, but this includes much un-needed work (rebuilding the tree+domain decomposition every step, checks for particle drifts, wakeup, resolving kernel sizes, etc). Tuning the parameters for optimal performance in this test we achieve $\sim 10^{7}$ timesteps/s ({\em red}), comparable to the most-optimized GPU-SPH codes on similar hardware, despite \GIZMO\ doing considerably more work per timestep. Single-CPU throughput peaks at $\sim 10^{4.5}$ timesteps/s. Turning on multi-physics (gravity, MHD+RHD, non-equilibrium thermo-chemistry) only reduces throughput modestly relative to the default mode (the work it does is no longer un-necessary).
\label{fig:throughput}}
\end{figure}

\subsection{Performance and scaling}
\label{sec:perf:scaling}

``Performance'' is intrinsically problem-dependent, but because the algorithms are identical we can compare ``legacy \GIZMO'' (a frozen version of the code from October 2025, before this port began) directly to the new \KOKKOS-\GIZMO, on problems that were actually run with the legacy code, so that the comparison is fully ``apples-to-apples.''

The scalings and performance of the legacy code were measured on many dozens of machines over the past decade. The new code has been tested on machines including (but not limited to) TACC Vista, Lonestar, Frontera and Stampede-3 (CPU-only), CCA Rusty, OLCF Frontier, NCSA Delta, and dozens of laptop/desktop machines and campus clusters, covering a wide range of CPU and GPU architectures and vendors and validating the performance-portability of the code. Unless otherwise specified, the numbers below were measured on OLCF Frontier, whose nodes each combine a 64-core AMD EPYC CPU with 4 AMD MI250X GPUs of two Graphics Compute Dies (GCDs) each, run in the OLCF-recommended layout of one MPI rank per GCD (a head core plus 7 OpenMP threads on the remaining cores). Since each GCD functions in practice as an independent device, we refer to one GCD as ``one GPU'' (8 per node).

\subsubsection{Throughput and Peak Single-GPU Performance}
\label{sec:perf:throughput}

Fig.~\ref{fig:throughput} shows the maximum ``throughput'' --- element-timesteps per second --- on a single GPU, the usual metric for such performance. As is standard, we use an intentionally simple but not trivial problem: the ``Poisson box,'' a pure-hydrodynamic 3D periodic box of ideal gas with equal-mass elements placed from a Poisson distribution (so there are significant non-equilibrium pressure forces and density inhomogeneities everywhere in the initial conditions), run with the MFM solver. We vary the element number and run each to a fixed time ($\sim 30$ global timesteps; the elements have essentially identical timesteps, so every step is ``all-active''), measuring the mean element-timesteps per second. 

With all ``default'' settings, the throughput rises with problem size until it saturates at $\gtrsim 10^{6}$ cells/GPU, at $\sim 10^{6}$ timesteps/s --- $30\times$ the saturated single-CPU-thread throughput of $\sim 3\times10^{4}$ timesteps/s, and already competitive with the fastest codes for unstructured meshes. But \textit{most} of this expense can be optimized away. With default settings, every all-active step performs a full domain decomposition and tree rebuild (because the tree can be used for neighbor searching), particle sweeps for wakeup and drifting (to allow for adaptive timesteps), a re-solve of the kernel sizes (despite little motion and no strict need for adaptive kernel sizes in this problem), and communication checks and sweeps for cells with neighbors on other MPI ranks (because the defaults assume multiple ranks, by far the most common way of running the code). Removing these with a few appropriately-set flags gives the ``custom optimized'' curve, which raises the saturated throughput by an order of magnitude, to $10^{7}$ timesteps/s. This matches the peak performance of {\small SPH-EXA} \citep[e.g.][]{kubli:2026.sph.exa.tidal.stream.and.performance} --- the highest-throughput Lagrangian code we are aware of --- even though a \GIZMO\ hydrodynamic step carries an order of magnitude more payload and work: rather than a simple SPH force with no higher-order gradient solve, MFM must construct and ship moment-of-inertia tensors and second-order gradients of all hydrodynamic quantities, reconstruct slope-limited face states, construct the geometric faces in every pair, solve a Riemann problem, and accumulate all of the resulting updates. 

The value of the default settings becomes obvious with more physics. We re-run the identical ICs (with appropriate seed values) with self-gravity, adaptive gravitational softening, particle-mesh long-range forces, magnetic fields, non-equilibrium thermochemistry with atomic/molecular/ionized/metal-line cooling, and explicit multi-band M1 radiation-hydrodynamics (RHD) coupled to the thermochemistry. For any realistic problem in this mode the extra machinery is genuinely required, and the problem quickly develops a non-linear timestep hierarchy --- yet the throughput drops by only a factor $\sim 2$ relative to the default mode. The hot kernels achieve $\sim1.5\,{\rm TB\,s^{-1}}$ of memory bandwidth (within $\sim10\%$ of the hardware peak on the GPUs tested) and spend $\sim60$--$70\%$ of the wall-clock in the fused tree-walk and flux kernels. In short, the defaults are designed for multi-rank, multi-physics, high-dynamic-range problems, though custom optimizations are always available and can be greatly beneficial.

\begin{figure}
\centering
\includegraphics[width=0.98\columnwidth]{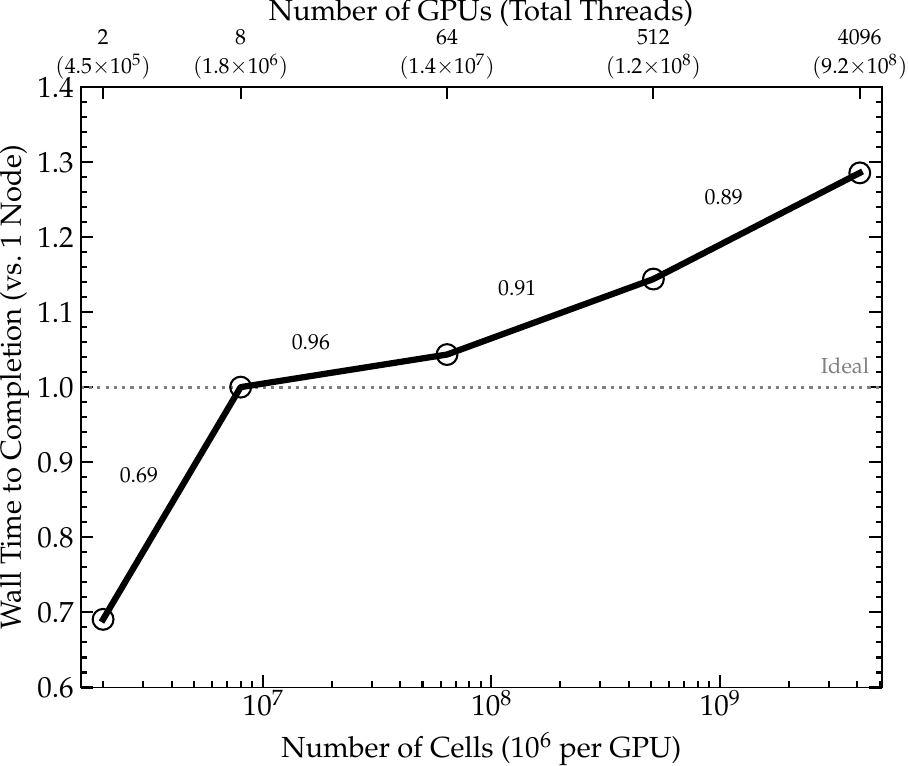}
\caption{Weak scaling (\S~\ref{sec:perf:weak}). We compare the hydrodynamic box test problem as Fig.~\ref{fig:throughput}, scaling total element number to conserve $\sim 10^{6}$ elements per rank/GPU, with fixed timestep size, run to completion (a short physical time). Ideal scaling (fixed wall time) vs.\ actual performance shown. The 2-GPU case gains here owing to limited overhead, intra-node communication, and the physically-connected 2-GCD units on Frontier nodes, but at $\ge 1$ node, the weak scaling efficiency is within tens of percent even up to $>4000$\,GPUs ($>32,000$ CPUs as well, for this node layout, and up to $\sim 10^{9}$ threads). Gravity scaling is similar.
\label{fig:weak}}
\end{figure}

\subsubsection{Weak Scaling}
\label{sec:perf:weak}

The weak scaling of legacy \GIZMO\ on CPUs for simple pure-gravity problems (e.g.\ a high-redshift, ``dark matter only'' large-volume cosmological simulation) was already demonstrated to $>10^{6}$ CPU threads and $>10^{10}$ N-body particles. In Fig.~\ref{fig:weak} we therefore consider the hydrodynamic weak scaling of the same Poisson box, with problem size proportional to GPU number at approximately the throughput saturation point (\S~\ref{sec:perf:throughput}), $\sim 10^{6}$ cells/GPU, up to nearly $10^{10}$ elements on $>4000$ GPUs. We exclude the 1-GPU point, which has no communication or ghost elements (and never enters the loops for ghost finding or packaging) and so is unfairly fast; even the 2-GPU point is something of an outlier, since the two GCDs form one physically-connected unit on Frontier. From 2 to 4096 GPUs (and $>32{,}000$ CPU threads, a far larger effective thread count than legacy CPU-\GIZMO\ could support) the efficiency loss is less than a factor $\sim2$, which is highly encouraging for true exascale problems.

Weak scaling is difficult to define for ``real'' multi-physics problems: they are extremely inhomogeneous, with huge timestep hierarchies, so there is no robust sense of ``equal work on more cores.'' Nonetheless, preliminary experiments close to a traditional weak scaling --- e.g.\ a version of FORGE'd in FIRE (below) that refines to higher resolution over a larger volume outside of the central accretion disk --- are in progress and similarly encouraging.

\begin{figure}
\centering
\includegraphics[width=0.98\columnwidth]{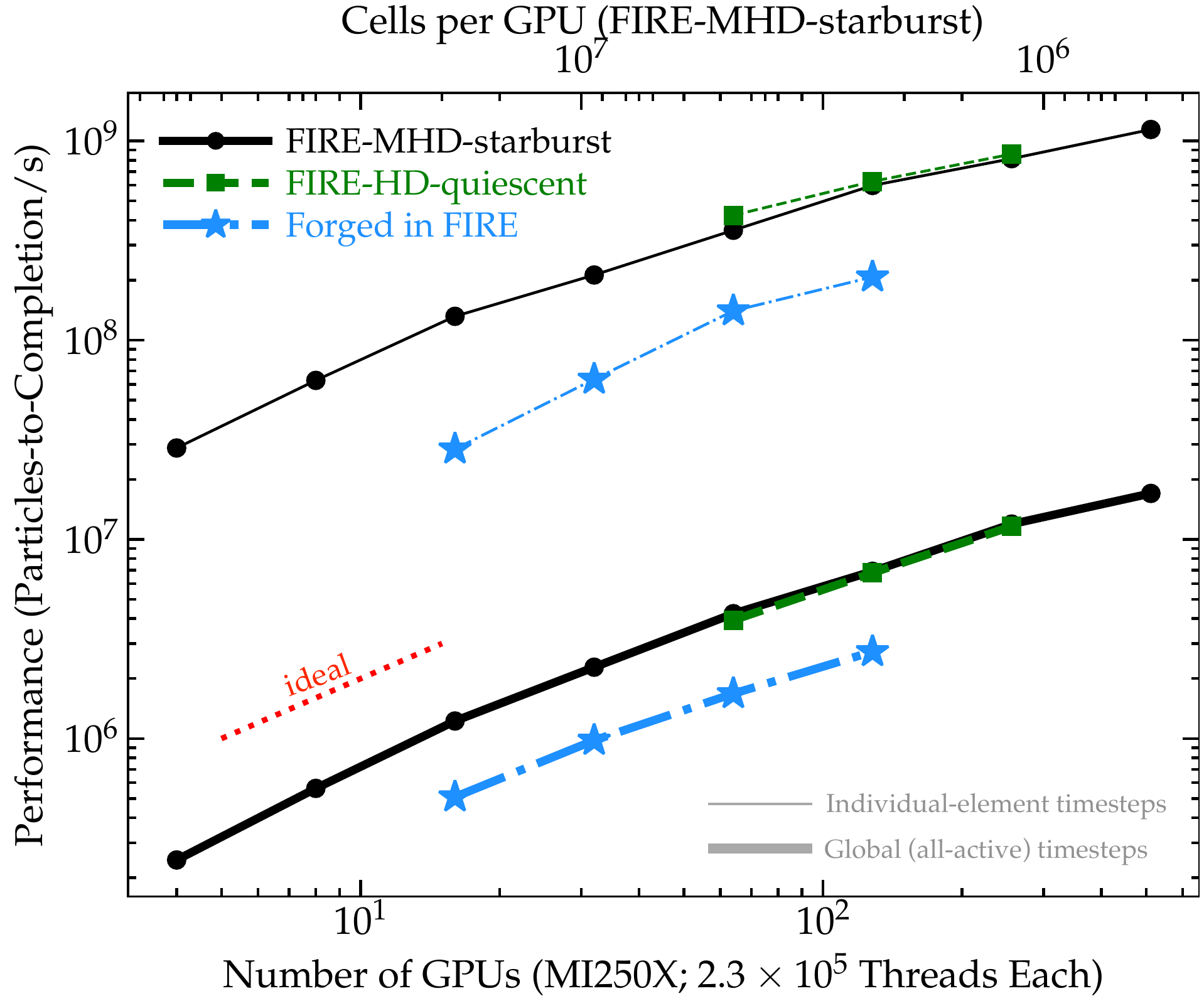}
\caption{Strong scaling on real, multi-physics, extreme-dynamic-range problems (\S~\ref{sec:perf:strong}), including extremely imbalance-dominated galaxy formation with MHD, self-gravity, non-equilibrium thermochemistry, gas/dark matter/stars, star formation and stellar feedback (FIRE-MHD starburst); the same but without MHD and less extreme imbalanced (FIRE-HD quiescent); and super-high-dynamic range black hole accretion from ISM scales with all the above plus multi-band radiation MHD and time-dilation. Spatial and time resolution hierarchies extend over a dynamic range $\gtrsim 10^{8}$. If we force a global (all elements-shared) but time-variable timestep, the strong scaling is very close to ideal (e.g.\ factor $52$ speedup for $64\times$ the GPUs). With individual-element timesteps, the scaling efficiency/slope is slightly less good (though still showing improving performance even to $>512$\,GPUs and $<10^{6}$ elements/GPU), but performance is improved by $\sim 100\times$. 
\label{fig:strong}}
\end{figure}

\subsubsection{Strong Scaling \&\ Real Test Problems}
\label{sec:perf:strong}

For the strong scaling and subsequent tests we introduce a set of ``real'' problems: intentionally modest (in element count) but challenging production simulations with extreme dynamic range and multi-physics, run for science publications with legacy \GIZMO, and restarted at the times that were most challenging for the legacy code to integrate efficiently. Given their enormous dynamic range in physics, workload, imbalance, and timestep (from $\sim 1$ to $\sim 10^{9}$ cells active on different steps), it is highly non-trivial to define a weak scaling or even a throughput for these, but we can measure strong scaling and performance relative to the legacy code. The problems are: 

\begin{itemize}

\item {\em FIRE-MHD starburst}: A FIRE-3 \addref{\citep{hopkins:fire3.methods}} cosmological simulation from \mayberef{\citet{byrne:2023.fire.elliptical.galaxies.with.agn.feedback}} of galaxy formation with non-equilibrium molecular/atomic/ionized/dust thermochemistry, 5-band LEBRON radiation transport, MHD, anisotropic conduction/viscosity, gas+stars+dark matter, star formation and stellar feedback (winds, radiation, jets, supernovae), and supermassive black hole seeding, dynamical friction, growth, and feedback (radiation, winds, and jets). It has mass resolution $\sim 7000\,M_{\odot}$, with $\sim 3\times10^{8}$ elements in the Lagrangian region of a massive galaxy in a 100 comoving Mpc box and adaptive gravitational softening down to $\sim 0.1\,$pc, and is restarted at $z\sim 2.5$, during a starburst in which a dense $\sim 10^{8}\,M_{\odot}$ nuclear star cluster has formed (inside $\lesssim 10$--$20\,$pc). This produces large tree-walk imbalances, with some diffuse gas elements of large cell size evaluating $\sim 4$--$8\times10^{4}$ interactions per gravity walk. The timestep hierarchy (largest/smallest) is $\sim 10^{5}$--$10^{6}$.

\item {\em FIRE-HD quiescent}: A FIRE-2 \addref{\citep{hopkins:fire2.methods}} hydrodynamic (no conduction/viscosity) simulation of a Milky Way-like galaxy from \mayberef{\citet{wetzel.2016:latte}}, without black holes, restarted at $z\sim 0.17$, when the system is a dynamically cold, star-forming, ``quiescent'' (in the sense of non-merging) disk without a steep central potential. The different physics, FIRE version, and environment make the distribution of work and stress on the code very different from FIRE-MHD starburst. Similar mass resolution, $\sim 1.5\times10^{8}$ elements; timestep hierarchy $\sim 10^{4}$. 

\item {\em STARFORGE}: A STARFORGE \addref{\citep{grudic:starforge.methods}} MHD star-formation simulation from \mayberef{\citet{grudic:2022.sf.fullstarforge.imf}}, following a collapsing turbulent cloud with multi-phase, non-ideal-gas thermochemistry (multi-species equations of state), multi-group explicit M1 RHD, self-gravity, and the formation of individual (proto)stars as sink particles, each following its own (proto)stellar evolution track as it accretes, with feedback from accretion- and burning-powered radiation, jets, winds, and supernovae; stellar binaries and multiples are integrated with the fourth-order Hermite scheme. The mass resolution is $\sim 10^{-3}\,M_{\odot}$, with $\sim 2\times10^{7}$ particles and a timestep hierarchy $\sim 10^{5}$. It is restarted near the peak of cloud collapse and star formation, when $\sim 1000$ stars have formed, including $\sim 100$ in hard/close binaries requiring extremely short and accurate orbital steps, while extremely dense gas with small (radiation-limited) timesteps is still present.

\item {\em FORGE'd in FIRE}: A ``FORGE'd in FIRE'' simulation \addref{\citep{hopkins:superzoom.overview,hopkins:superzoom.disk}}, specifically the super-Eddington case from \mayberef{\citet{hopkins:superzoom.agn.disks.to.isco.with.gizmo.rad.thermochemical.properties.nlte.multiphase.resolution.studies}}: a ``hyper-refinement'' simulation following gas flows from ISM scales to the ISCO around a supermassive black hole, with resolution reaching $< 0.01\,G M_{\rm BH}/c^{2}$ at the center. The physics includes all of the FIRE-MHD and STARFORGE physics (MHD, multi-band M1 RHD coupled to thermochemistry, self-gravity, star formation, etc.), with greatly extended radiation, opacity, and thermochemical networks to handle the extreme dynamic range, and uses the ``time-dilation'' scheme \addref{\citep{hopkins.most:2025.time.dilation.methods.extreme.timestepping}}. The ``active'' region (taking multiple timesteps over the short duration of the run) includes $\sim 3\times10^{7}$ elements, with a dilated timestep hierarchy of $\sim 10^{8}$ ($\sim 10^{14}$ without dilation). 

\item {\em Giant Impact}: A simplified moon-forming giant impact based on the example in \citet{deng:2019.moon.impact.sims.mantle.earth.models.gizmo}, with ANEOS tabulated equations of state for multiple materials (forsterite plus iron) in the two progenitors and the higher-order volume-integration correction scheme of \citet{reinhardt.stadel:2017.giant.impact.numerics.tillotson.presets.kernel.surface.volume.correction,fang:2025.moon.impact.giant.impact.sims.aneos.gizmo}. Following \citet{deng:2019.moon.impact.sims.mantle.earth.models.gizmo}, the elastic/plastic damage and yield models are not included in the default comparison (we have verified that they have a negligible impact on the performance metrics). We restart at the slowest point in the collision, when strong shocks and mixing drive the Courant timesteps in the shocked regions to a minimum. The element number is $\sim 10^{6}$ and the timestep hierarchy $\sim 10^{4}$. 

\end{itemize}

Fig.~\ref{fig:strong} shows the strong scaling for three of these. We define performance as elements-to-completion per second, i.e.\ the inverse of the wall time to advance the simulation a fixed physical time (roughly as far as it gets in 10 minutes on the largest configuration), so perfect strong scaling is linear in GPU number. 

Unsurprisingly, curvature is evident --- the efficiency decreases at higher GPU number --- but performance is remarkably still rising at 512 GPUs (plus 4000 CPUs) on a real problem, and FIRE-MHD starburst was chosen specifically for its \textit{extremely} imbalanced gravity work. For comparison, legacy \GIZMO\ strong scaling for a well-balanced FIRE problem flattened and turned over (with performance decaying) at $\gtrsim 2000$ logical cores on NCSA Blue Waters, equivalent in flops to $\sim 1$ GPU here. This owes crucially to the multi-dispatch and multi-level parallelism. Dispatching the work identically regardless of the per-GPU workload could not maintain strong scaling here: the element number per GPU falls below the $\sim 10^{6}$ at which single-GPU throughput drops rapidly (Fig.~\ref{fig:throughput}), while communication and tree/domain build, ship, and sweep costs grow at least linearly with rank number. It is essential that the dispatch can assign more efficient team work (\textit{especially} for the highly-imbalanced tree walks of FIRE-MHD starburst) or re-assign work between GPU and CPU as the workload varies.

\begin{figure}
\centering
\includegraphics[width=0.98\columnwidth]{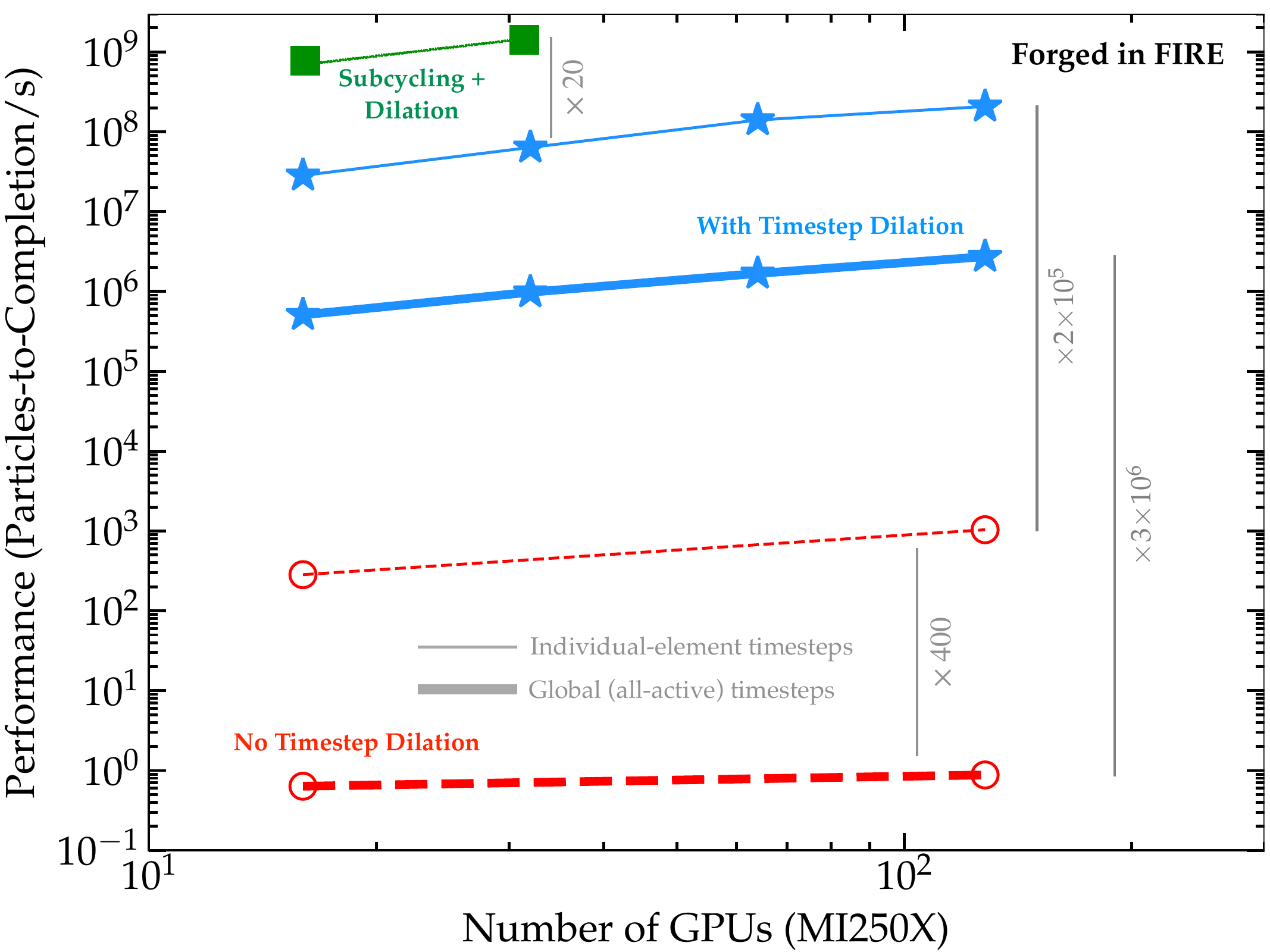}
\caption{As Fig.~\ref{fig:strong}, showing effects of algorithms that reduce work on performance (\S~\ref{sec:perf:algorithm}). 
We show performance on the extreme-dynamic-range, multiphysics Forged in FIRE problem: timestep hierarchy $10^{8}$ with ($>10^{14}$ without) dilation; box size over minimum spatial resolution $\sim 10^{16}$; gas mass over minimum mass resolution $\sim 10^{22}$. The performance improvement of individual timestepping (as Fig.~\ref{fig:strong}), timestep dilation, and subcycling are shown and roughly $\sim 100-400$, $10^{5.5}-10^{6.5}$, $\sim 10-20$, respectively, giving a total decrease in time-to-completion of $\sim 10^{9}$, just from timestep algorithms that remove or decrease work on different time levels. The hyper-Lagrangian methods here similarly reduce the work in space (number-of-elements) by factors of $\sim 10^{14}-10^{37}$ compared to a fixed-mass Lagrangian or rectilinear-mesh type setup.
\label{fig:strong.algo}}
\end{figure}

\subsubsection{Algorithmic Optimizations}
\label{sec:perf:algorithm}

Fig.~\ref{fig:strong.algo} illustrates the critical importance of the algorithmic optimizations described above, which do not make the code faster \textit{at the work it is already doing} but rather \textit{remove work}. There and in Fig.~\ref{fig:strong}, we compare forcing all elements to be active on every timestep (adaptive but not \textit{individual} timesteps, set each time to the smallest timestep the Courant or related conditions require) to the usual adaptive individual \GIZMO\ timestepping. For FORGE'd in FIRE we also show the effect of two other algorithmic optimizations on the effective performance (wall time-to-completion): removing the time-dilation scheme of \addref{\citet{hopkins.most:2025.time.dilation.methods.extreme.timestepping}}, so that the code takes the un-dilated timesteps; and turning on subcycling (\textit{not} enabled in the other runs shown) of the explicit M1 RHD. The latter enforces a Courant timestep $\Delta t < C\,\Delta x/c$ that is much smaller than many other timesteps even near the ISCO, so it is subcycled up to $\sim 20$ times (i.e.\ the parent timestep is the minimum of any other required timestep and $20\,C\,\Delta x/c$). 

Each of these has a huge effect on performance. Individual timesteps make the code effectively $\sim 100$ times faster at any GPU number, even though the scaling \textit{slope} is slightly less ideal (as steps with $\mathcal{O}(1)$ active elements cannot strong-scale to $>500$\,GPUs). Time dilation provides an enormous effective speedup of $\sim 10^{6}$ (slightly lower/higher for individual/global timesteps), and subcycling another order of magnitude. Together these three algorithms produce an effective $\sim 10^{9}$ speedup by \textit{removing} work: time dilation and subcycling remove timesteps (allowing larger steps), while individual timestepping removes element updates from timesteps. 

This problem is, of course, also accelerated enormously by the hyper-Lagrangian methods. The full problem of \mayberef{\citet{hopkins:superzoom.agn.disks.to.isco.with.gizmo.rad.thermochemical.properties.nlte.multiphase.resolution.studies}} reaches spatial resolution $\sim 10^{10.5}$\,cm in a box $100\,$Mpc ($10^{26.5}$\,cm) on a side, which would require $10^{48}$ cells on a uniform mesh; even a strictly Lagrangian (equal-mass element) method would require $\sim 10^{22}$ elements to cover the mass range from the parent halo to the best mass resolution $\sim 10^{-9}\,M_{\odot}$. These methods therefore reduce the element number by $\sim 10^{14}$--$10^{37}$ in mass/space, respectively.

Simulations of this kind are therefore enabled, most importantly, by (1) multi-physics codes that can simulate the entire range of physics needed, and (2) algorithms that allow extreme-dynamic-range problems to fit in any feasible computation: without the $\sim 10^{9}/10^{14}/10^{37}$ reductions of work in time/mass/space, no amount of GPU optimization would enable the same simulation.

\begin{figure}
\centering
\includegraphics[width=0.98\columnwidth]{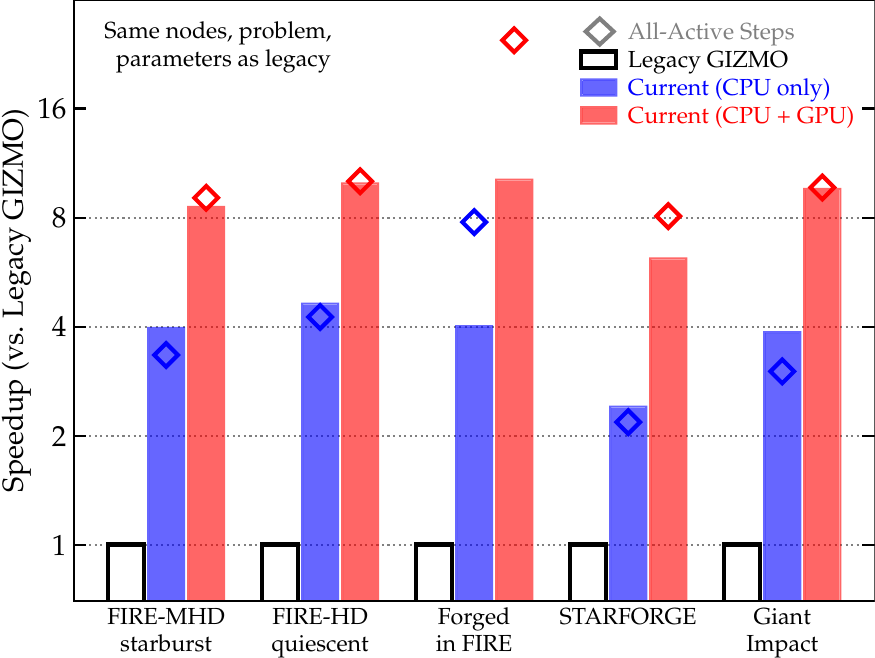}
\caption{Speedup on relatively small ($\sim 10^{6}-10^{8.5}$ element), extreme dynamic range, multiphysics problems (descriptions in \S~\ref{sec:perf:strong}), each running on the same machine and identical node configurations tested to be most optimal for the \textit{legacy} code (a checkout of \GIZMO\ from October 2025, before this port work began), running exactly identical physics and algorithms (no new algorithms used that were not in legacy). Each problem was originally run with the legacy code, and restarted from a snapshot during the peak of activity. Speedup is defined as inverse time-to-completion to reach a fixed physical time (defined as the time the legacy run got to in a 30-minute run), normalized to legacy. We show the average (all use individual timestepping) and ratio just on steps where all elements are active. Even in this case -- often problem sizes and node configurations highly non-ideal for the new code, and problems extremely challenging for efficient optimization -- we see typical factor $\sim 2.5-5$ speedup running the new code on CPUs (64 CPUs, 4 GPUs per node), and another $2-2.5$ speedup (rising to $2.5-4$ at larger element counts -- the all-active steps) on the (fewer) GPUs. This is extremely promising for larger, exascale problems.
\label{fig:speedup}}
\end{figure}

\subsubsection{Performance vs.\ Legacy \GIZMO} 
\label{sec:perf:legacy}

Fig.~\ref{fig:speedup} compares legacy and new \GIZMO, on CPU and GPU, for the production problems of \S~\ref{sec:perf:strong}. To keep the experiment as controlled as possible, we (a) run on identical hardware nodes with fixed numbers of MPI ranks; (b) choose the rank and node number to be optimal for the \textit{legacy} (hybrid MPI-OpenMP) code, running only on the CPUs of these nodes; and (c) use identical physics and numerical flags/parameters (choosing only problems that can be run with legacy \GIZMO). Speedup is the inverse time-to-completion (as in \S~\ref{sec:perf:strong}) normalized to legacy. For the new code we compare running on the same CPUs alone --- so that any speedup comes entirely from dispatch/runner optimizations (e.g.\ multi-dispatch, reduced thread contention, saved neighbor lists) --- and on the same CPUs in the same MPI-OpenMP configuration with the GPUs enabled as well (dispatching via \KOKKOS\ to the GCDs). 

Across every real problem, despite their extreme multi-physics and timestep hierarchies, the new code is $2.5$--$5\times$ faster from algorithmic enhancements alone, with the GPUs providing an additional factor $\sim 2$--$2.5$. We stress that this is \textit{not} a favorable node layout for the GPUs: in most cases there is too little work per device (several problems have $<10^{6}$ elements per GPU in this configuration), as shown by the larger GPU gain relative to the CPU when we consider only the timesteps on which all elements are active. So in terms of ``node-hours to completion,'' with the correct GPU layout the GPU version of the code can improve on the CPU version by factors $\sim 3$--$10$ even on these extremely imbalanced, communication-heavy, high-timestep-dynamic-range problems. This is far from trivial: our first \KOKKOS\ implementations of the \GIZMO\ algorithms, which appeared to give order-of-magnitude speedups on simple homogeneous problems like the Poisson box (\S~\ref{sec:perf:throughput}), were an order of magnitude \textit{slower} on the GPU for these problems (owing to the much slower speed of a single GPU thread relative to a CPU thread, plus the overheads of thread launching and memory access). 

On problems more favorable to the GPU, like the larger Poisson-box runs, the speedup is far more dramatic --- easily a factor $\sim 100$. A common (if somewhat unfair to the CPU) metric compares 1 CPU to 1 GPU: by this measure, the speedup is in the hundreds even for a real problem like FORGE'd in FIRE, but we do not consider this a fair comparison, since the legacy code would never be run on such a problem with one CPU thread.

These are far from the only problems we have timed: every problem in the $\sim 100$-problem test suite that \textit{can} be run with the legacy code ($\sim 90\%$ of them) has been, and compared to the new GPU code. These include low-resolution versions of ``real'' problems (FIRE, FORGE'd in FIRE, STARFORGE, giant impacts) run on $\sim 1$ GPU node, as well as ISM thermochemistry, idealized radiation-hydrodynamic shadowing, MHD wave, dust-gas coupling, turbulent box, plastic impact and deformation, fracture, long-duration cosmological and orbital integration, wind-tunnel and MHD instability, self-gravitating collapse, shocktube, multi-fluid coupling and drag/mode-decay, and nuclear burning tests. Even test problems with as few as $\sim 10^{4}$ elements show speedups similar to those plotted here, as expected since the speedup comes primarily from the core code architecture, not from any one physics module; only problems with a tiny number of elements (e.g.\ $\lesssim 100$-element 1D soundwave tests), which were trivially cheap and dominated by startup overhead anyway, show no appreciable speedup.

\subsubsection{Comparison to Other Codes}
\label{sec:perf:other}

It is extremely difficult to compare performance between codes that make radically different choices of numerical methods, architecture, physics, and the types of problems they can run (let alone are optimized for), but some context is useful. 

For throughput on idealized pure hydrodynamics, as noted above, the peak optimized throughput is comparable to state-of-the-art GPU-SPH codes like {\small SPH-EXA} \citep{keller:2023.sph.exa.cornerstone.gpu.resident.octree.lumi.trillion.particles,kubli:2026.sph.exa.tidal.stream.and.performance} and (we infer indirectly from what is available) {\small CRK-HACC} \citep{frontiere:2023.crk.hacc.conservative.reproducing.kernel.sph.gpu.cosmology.code.methods,frontiere:2025.crk.hacc.trillion.particle.frontier.exascale.hydro.gordon.bell.throughput.scaling}. It is a factor $\sim 40$ below the peak ($\sim 4\times10^{8}$ zone-cycles/s) reported for a minimal pure-hydrodynamics test with {\small ATHENA-K} \citep{stone:2024.athenaK} on the same single Frontier MI250X GCD. There is almost certainly room for further improvement, but this is also expected: {\small ATHENA-K} is a fixed-mesh, uniform-grid, global-timestep code, with no tree construction, active-list build, cell-size computation, face construction, drift of inactive cells, wakeup checks, or neighbor finding --- many of which are memory-heavy, pointer-chasing operations notoriously difficult to accelerate on GPUs --- and no need for a multi-dispatch decision tree (ours would collapse to a single route). Of course, running a uniform Cartesian mesh with global timesteps on a problem like FORGE'd in FIRE would be $\sim 10^{46}$ times more expensive ($\sim 10^{9}$ times with AMR), and {\small ATHENA-K} is not designed with the physics or algorithms for that type of problem. Compared to highly-optimized CPU SPH codes, {\small GADGET-4} \citep{springel:2021.gadget4.fmm.hierarchical.timestep.domain.split.by.timebin.public.code} and {\small SWIFT} \citep{schaller:2024.swift.code.paper.task.based.sph.gravity.excellent.cpu.weak.scaling}, on the trivial Poisson-box hydro problem (in our own tests), the single-CPU-thread throughput is broadly similar, despite \GIZMO's solver requiring an order of magnitude more work and memory access (second-order reconstruction, face construction, Riemann solver, etc.), and the GPU capability of \GIZMO\ exceeds this by $\sim 300\times$ on a GPU; the same is true for the gravity solver in a nearly-uniform distribution (e.g.\ a large cosmological box at $z=99$). The single-CPU-thread hydro throughput is significantly higher than in our tests of the public versions of {\small AREPO} (whose methods are most similar to MFM/MFV) and the SPH code {\small CHANGA}, and orders of magnitude higher than older codes like {\small GADGET-2}, even on CPU. 

Our pure-hydrodynamic weak scaling in a uniform box is somewhat worse than that of {\small ATHENA-K} at $\gtrsim 1000$ MI250X GPUs \citep{stone:2024.athenaK}, again a regime where its block-mesh, fixed-grid structure (no tree, no re-solved domain decomposition, etc.) is much more highly optimized; but at $>64$ GPUs it appears much more efficient than the {\small SPH-EXA} results reported in \citet{guerrera:2019.sph.exa.scalings} (where the efficiency drops very steeply up to and above $512$\,GPUs) or the CPU-only {\small FLASH} results reported in \citet{wunsch:2018.flash.tree.solver.and.scalings} at $\gtrsim 10$--$100$ ranks. The weak scaling of long-range gravity (relevant for large, smooth, gravity-only volumes, e.g.\ large dark-matter-only cosmological simulations) is more commonly reported for CPU codes (and was demonstrated for legacy \GIZMO\ at $\sim 10^{6}$ CPU threads and $>10^{10}$ elements; \citealt{hopkins:gizmo.public.release}). Treating one CPU core as equivalent to one GPU (obviously not a fair comparison), our weak scaling in Fig.~\ref{fig:weak} appears worse than that reported for {\small GADGET-4} or {\small SWIFT} \citep{springel:2021.gadget4.fmm.hierarchical.timestep.domain.split.by.timebin.public.code,schaller:2024.swift.code.paper.task.based.sph.gravity.excellent.cpu.weak.scaling}; but at fixed maximum thread number ($> 10^{5}$ per MI250X GCD) it appears far superior; and at fixed particle number it is slightly worse (within $\sim10\%$) than {\small GADGET-4}/{\small SWIFT} and somewhat better than {\small CHANGA} \citep{menon:2015.changa.adaptive.load.balancing.multistepping.clustered.nbody.scaling}. But we stress that these codes are \textit{specifically} optimized for extremely large-volume, gravity-dominated cosmological integration. 

Strong scaling and ``speedup'' are most difficult to compare, as they are highly problem-dependent, and we focused on high-dynamic-range multi-physics production problems (especially challenging, with cost dependent on physics implementation). None of the other codes in this section can even hypothetically run the tests in \S~\ref{sec:perf:strong}, though some could run something qualitatively similar to a subset. 
On CPUs, we have tested a ``physics-light'' version of FIRE-MHD-starburst in \GADGET-3, run for a few timesteps using our most-optimized pre-\GIZMO\ and pre-FIRE version from \citet{hopkins:fb.ism.prop} with older (but conceptually similar) cooling, star formation and feedback models (no MHD, no black holes): this is slower by a factor of $>100$, and ceases strong-scaling at just $\sim50$ CPU cores. Even a stripped-down hydrodynamics+gravity-only version (no star formation/feedback/cooling) is $>50\times$ slower in \GADGET-3. If we try the hydro+gravity-only version in \GADGET-2, the code spends more than an hour (vs.\ seconds in \GIZMO) attempting the initial tree and density solve, then crashes (both the tree and timestep hierarchy are too deep). 
Comparing \textit{different} test problems, on GPU our strong-scaling appears to extend much further than {\small SPH-EXA} \citep{guerrera:2019.sph.exa.scalings} even with the latter running a simple pure-hydro box, but their problem size was smaller. 
CPU strong-scalings for somewhat-more-similar cosmological+hydrodynamics+galaxy-formation simulations (albeit with less-extreme timestep hierarchies $\sim 10^{2}-10^{4}$, and larger overall problem sizes) reported for {\small SWIFT} \citep{borrow:2018.swift.strong.scaling.weak.scaling.demo} and {\small GADGET-4}  \citep{springel:2021.gadget4.fmm.hierarchical.timestep.domain.split.by.timebin.public.code} appear to flatten at $\sim 10-100$ or $\gtrsim100$ CPU threads, respectively -- much lower than the $>512$\,GPUs plus $>4000$\,CPU threads we demonstrate here. 
But again, different problems/physics/methods mean the meaningful comparison is against identical physics/setups in legacy \GIZMO\ (\S~\ref{sec:perf:legacy}). 
Performance on these problems is set as much by how a code handles the least-efficient levels of a deep timestep hierarchy, strong load imbalance, and the cost of many coupled physics modules as by its peak throughput on homogeneous problems --- and the latter is a poor predictor of the former, as our own first GPU implementations illustrated (\S~\ref{sec:perf:legacy}). 

\section{Summary}
\label{sec:summary}

We have presented a major new, performance-portable release of the \GIZMO\ code. The principal changes are architectural rather than physical: a rewrite in modern C++ with the \KOKKOS\ portability layer that dispatches the same source to CPU or GPU backends; multi-level (distributed, shared-memory, on-device) parallelism; rebuilt gravity-tree, domain-decomposition, and neighbor-search structures organized around device-resident data and bulk, latency-hiding communication; and a multiple-dispatch model that selects, per operation, between a bulk device-parallel strategy for steps with many active elements and a request-based strategy (touching no global $\mathcal{O}(N)$ state) for the small steps that dominate deep adaptive-timestep hierarchies. Alongside these, the release brings a range of algorithmic accelerations for extreme-dynamic-range problems, a new automated test-problem and analysis interface built on standard Python tooling, substantially improved documentation and usability, and a large suite of physics and numerical modules available out of the box:  including the now fully-public \FIRE\ and \STARFORGE\ physics, the broader menu of galaxy-scale and resolved star-formation models within which those sit, the multi-moment cosmic-ray and MHD-PIC kinetic modules, multi-band radiation hydrodynamics with fully decoupled temperatures, dust chemistry and dynamics, materials/solids, and an extended dark sector.

The port is physics-complete and reproduces or improves on the accuracy of the legacy code across its full validation suite (\S~\ref{sec:perf:valid}), while delivering large performance gains on both idealized and real problems (\S~\ref{sec:perf:scaling}). On idealized homogeneous problems, a single GPU reaches $\sim10^{6}$ element-timesteps per second with the default (multi-rank, multi-physics) settings and $\sim10^{7}$ with problem-specific tuning --- comparable to the fastest Lagrangian GPU codes, despite an order of magnitude more work per element-step --- and hydrodynamic weak scaling loses less than a factor $\sim2$ in efficiency from 2 to $>4000$ GPUs ($\sim10^{10}$ elements). More importantly, on real, extremely inhomogeneous, high-dynamic-range multi-physics production problems (galaxy formation with MHD and black holes, resolved star-cluster formation with individual stars, ISM-to-ISCO accretion with radiation-MHD, and giant impacts), the new code still gains performance at $>500$ GPUs (where legacy \GIZMO\ strong scaling turned over at the equivalent of $\sim1$ GPU), is $2.5$--$5\times$ faster than the legacy code on identical CPU hardware purely from the new dispatch and parallelism, and gains a further factor $\sim2$--$2.5$ from the GPUs even in node layouts chosen to be optimal for the legacy code (and $\sim3$--$10$ in node-hours with appropriate layouts). Underlying all of this, the algorithmic accelerations --- individual timesteps, time dilation, sub-cycling, and super-Lagrangian refinement --- reduce the work on the most extreme problems by factors $\sim10^{9}$ in time and $\sim10^{14}$--$10^{37}$ in mass/space, gains that no amount of hardware acceleration alone could provide.

Of course, performance optimization is never ``done.'' The scalings here already point to several areas where substantial further gains are expected, and where work is very much in progress: the efficiency loss at the largest GPU counts (where tree, domain, and communication costs grow with rank number); the strong scaling of the smallest-$N_{\rm a}$ steps of deep timestep hierarchies, which cannot fill a device; GPU utilization in configurations with $\lesssim10^{6}$ elements per device; and the remaining gap between our peak homogeneous throughput and that of fixed-grid codes. Because these improvements live in the shared domain, tree, dispatch, and neighbor-loop machinery rather than in individual physics modules, each one benefits every module and loop in the code at once.

The same is true of the physics and numerics. \GIZMO\ remains a development code, and many new physics and numerical modules are in progress in development branches of the code, including (among others): Monte-Carlo radiation-transport solvers; expanded materials-science and engineering applications of the solid-body and elastic-plastic modules; general-relativistic MHD with evolving metrics in the mesh-free methods \citep{lupi:2022.gr.gizmo,fedrigo.lupi:2025.grmhd.gizmo,fedrigo.lupi:2025.time.dependent.metric.gizmo}; higher-order (PPM-like) reconstruction; new chemical networks, including the GPU-ready {\small KROME-X} \citep{lupi:2026.kromex.gpu.ready.chemistry.microphysics.library}, building on earlier coupling of {\small KROME} to \GIZMO\ \citep{krome:2014.chemistry,lupi:2018.h2.sfr.rhd.gizmo.methods,lupi:2019.h2.models.with.fire.sne.extensions}, and the {\small JACO} network (in preparation); and integration with external high-accuracy, regularized $N$-body integrators such as {\small KETJU} \citep{rantala:2017.ketju.dynamics.smbh,mannerkoski:2023.ketju.gadget4.regularized.post.newtonian.smbh.dynamics}. These and other features will continue to be added, growing the flexibility and physics range of the code.

Finally, \GIZMO\ is a community, open-source code, and a central purpose of making the full development version public is to make it easy for users to contribute. The templated, single-source-of-truth structure of the physics loops (\S~\ref{sec:interface}) means that a new physics kernel or an entirely new loop can be written as a few functions, without engaging with the parallelism, communication, or device backends, and immediately inherits the dispatch, device acceleration, and scaling described here. We strongly encourage users to contribute new modules, test problems, and improvements to the development code. We release the code, its documentation, User Guide, and test suite publicly, in the hope that it will be a useful tool for the community across the broad range of problems that motivated its design.

\begin{acknowledgements}
We wish to thank the incredible \GIZMO\ development community, including (but not limited to): 
Arpit Arora, 
Margot Fitz Axen, 
Clement Bonnerot, 
TK Chan, 
Caleb Choban, 
Hongping Deng, 
Andrew Emerick, 
Ivanna Escala, 
Claude-Andr\'e Faucher-Gigu\`ere, 
Nina Filippova, 
Hannalore Gerling-Dunsmore, 
Alon Gurman, 
David Guszejnov, 
Chris Hayward, 
Suoqing Ji, 
Hubert Klahr, 
Dusan Keres, 
Alessandro Lupi, 
Xiangcheng Ma, 
Stella Offner, 
Matt Orr, 
Doug Rennehan, 
Alex Richings, 
Robyn Sanderson, 
Xuejian Shen, 
Yanlong Shi, 
Nadine Soliman, 
Kung-Yi Su, 
Andrew Wetzel, 
and Coral Wheeler. 
We also thank Volker Springel, Lars Hernquist, and Tiziana Di Matteo  for their fundamental contributions to \GADGET, from which \GIZMO\ evolved. 
These scientists and others have contributed to many of the central physics in the code and without them none of this would be possible. 
Support for PFH was provided by a Simons Investigator Grant and NSF AAG2509270. Numerical calculations were run on Frontier supported by OLCF (Discover CAAR CSC728 \&\ AST250); Frontera and Lonestar6 and Vista (LRAC/LSCP AST20016 \&\ AST21010, NAIRR Startup NAIRR260139) supported by TACC; and the Caltech Resnick HPC cluster. Generative AI (Claude Opus 4.6-5.5, Fable 5, and GPT Codex 5.5-6.2) was used in the port and development of \GIZMO\ and in the writing and editing of this manuscript.
\end{acknowledgements}

\bibliographystyle{mn2e}
\bibliography{ms_extracted}

@article{hopkins:2026.vlasov.cbe.solver.gizmo.for.collisionless.systems,
	adsurl = {https://scixplorer.org/abs/2026arXiv261123084H},
	archiveprefix = {arXiv},
	author = {{Hopkins}, Philip F.},
	doi = {10.48550/arXiv.2611.23084},
	eid = {arXiv:2611.23084},
	eprint = {2611.23084},
	journal = {arXiv e-prints},
	month = nov,
	pages = {arXiv:2611.23084},
	primaryclass = {astro-ph.CO},
	title = {{An Efficient Method for Directly Integrating the Vlasov Equation in Collisionless and Weakly-Collisional Simulations}},
	year = 2026}

@article{mignone:2006.relativitistic.hll.solvers,
	adsurl = {https://scixplorer.org/abs/2006MNRAS.368.1040M},
	archiveprefix = {arXiv},
	author = {{Mignone}, A. and {Bodo}, G.},
	doi = {10.1111/j.1365-2966.2006.10162.x},
	eprint = {astro-ph/0601640},
	journal = {\mnras},
	month = may,
	number = {35},
	pages = {1040-1054},
	primaryclass = {astro-ph},
	title = {{An HLLC Riemann solver for relativistic flows - II. Magnetohydrodynamics}},
	volume = {368},
	year = 2006}

@article{fedrigo.lupi:2025.time.dependent.metric.gizmo,
	adsurl = {https://scixplorer.org/abs/2025A&A...700A.112F},
	archiveprefix = {arXiv},
	author = {{Fedrigo}, Giacomo and {Lupi}, Alessandro},
	doi = {10.1051/0004-6361/202554291},
	eid = {A112},
	eprint = {2506.15775},
	journal = {\aap},
	month = aug,
	pages = {A112},
	primaryclass = {astro-ph.HE},
	title = {{A general relativistic magnetohydrodynamics extension to mesh-less schemes in the code GIZMO}},
	volume = {700},
	year = 2025}

@article{meziani:2026.protostellar.outflows.important.for.pop3.stars,
	adsurl = {https://ui.adsabs.harvard.edu/abs/2026arXiv260202953M},
	archiveprefix = {arXiv},
	author = {{Meziani}, Yasmine J. and {Hopkins}, Philip F. and {Grudi{\'c}}, Michael Y. and {Khullar}, Shivan and {Faucher-Gigu{\`e}re}, Claude-Andr{\'e} and {Gandhi}, Pratik J.},
	doi = {10.48550/arXiv.2602.02953},
	eid = {arXiv:2602.02953},
	eprint = {2602.02953},
	journal = {arXiv e-prints},
	month = feb,
	pages = {arXiv:2602.02953},
	primaryclass = {astro-ph.SR},
	title = {{FORGE'd in the Early Universe: The Effect of Protostellar Outflows on Pop III Accretion}},
	year = 2026}

@article{2014MNRAS.437....9G,
	adsurl = {https://ui.adsabs.harvard.edu/abs/2014MNRAS.437....9G},
	archiveprefix = {arXiv},
	author = {{Glover}, Simon C.~O. and {Clark}, Paul C.},
	doi = {10.1093/mnras/stt1809},
	eprint = {1305.7365},
	journal = {\mnras},
	month = jan,
	number = {1},
	pages = {9-20},
	primaryclass = {astro-ph.GA},
	title = {{Molecular cooling in the diffuse interstellar medium}},
	volume = {437},
	year = 2014}

@article{2019MNRAS.486.2827D,
	adsurl = {https://ui.adsabs.harvard.edu/abs/2019MNRAS.486.2827D},
	archiveprefix = {arXiv},
	author = {{Dav{\'e}}, Romeel and {Angl{\'e}s-Alc{\'a}zar}, Daniel and {Narayanan}, Desika and {Li}, Qi and {Rafieferantsoa}, Mika H. and {Appleby}, Sarah},
	doi = {10.1093/mnras/stz937},
	eprint = {1901.10203},
	journal = {\mnras},
	month = {Jun},
	number = {2},
	pages = {2827-2849},
	primaryclass = {astro-ph.GA},
	title = {{SIMBA: Cosmological simulations with black hole growth and feedback}},
	volume = {486},
	year = {2019}}

@article{agertz:2007.sph.grid.mixing,
	adsurl = {http://adsabs.harvard.edu/abs/2007MNRAS.380..963A},
	author = {{Agertz}, O. and others},
	doi = {10.1111/j.1365-2966.2007.12183.x},
	eprint = {arXiv:astro-ph/0610051},
	journal = {\mnras},
	month = sep,
	pages = {963-978},
	title = {{Fundamental differences between SPH and grid methods}},
	volume = 380,
	year = 2007}

@article{agora:2024.cosmo.sims.gizmo.forms.disks.early.in.controlled.numerical.testing,
	adsurl = {https://ui.adsabs.harvard.edu/abs/2024arXiv240206202R},
	archiveprefix = {arXiv},
	author = {{Roca-F{\`a}brega}, Santi and {Kim}, Ji-hoon and {Primack}, Joel R. and {Jung}, Minyong and {Genina}, Anna and {Hausammann}, Loic and {Kim}, Hyeonyong and {Lupi}, Alessandro and {Nagamine}, Kentaro and {Powell}, Johnny W. and {Revaz}, Yves and {Shimizu}, Ikkoh and {Strawn}, Clayton and {Vel{\'a}zquez}, H{\'e}ctor and {Abel}, Tom and {Ceverino}, Daniel and {Dong}, Bili and {Quinn}, Thomas R. and {Shin}, Eun-jin and {Segovia-Otero}, Alvaro and {Agertz}, Oscar and {Barrow}, Kirk S.~S. and {Cadiou}, Corentin and {Dekel}, Avishai and {Hummels}, Cameron and {Kiat Oh}, Boon and {Teyssier}, Romain and {The Agora Collaboration}},
	eid = {arXiv:2402.06202},
	eprint = {2402.06202},
	journal = {arXiv e-prints},
	month = feb,
	pages = {arXiv:2402.06202},
	primaryclass = {astro-ph.CO},
	title = {{The AGORA High-resolution Galaxy Simulations Comparison Project IV: Halo and Galaxy Mass Assembly in a Cosmological Zoom-in Simulation at $z\le2$}},
	year = 2024}

@article{alexiades:1996.super.time.stepping.parabolic.acceleration,
	author = {{Alexiades}, V. and {Amiez}, G. and {Gremaud}, P.-A.},
	doi = {10.1002/(SICI)1099-0887(199601)12:1<31::AID-CNM950>3.0.CO;2-5},
	journal = {Communications in Numerical Methods in Engineering},
	number = {1},
	pages = {31-42},
	title = {Super-time-stepping acceleration of explicit schemes for parabolic problems},
	volume = {12},
	year = 1996}

@article{angles.alcazar:grav.torque.accretion.cosmo.sim.implications,
	adsurl = {http://adsabs.harvard.edu/abs/2017MNRAS.464.2840A},
	archiveprefix = {arXiv},
	author = {{Angl{\'e}s-Alc{\'a}zar}, D. and {Dav{\'e}}, R. and {Faucher-Gigu{\`e}re}, C.-A. and {{\"O}zel}, F. and {Hopkins}, P.~F.},
	doi = {10.1093/mnras/stw2565},
	eprint = {1603.08007},
	journal = {\mnras},
	month = jan,
	pages = {2840-2853},
	title = {{Gravitational torque-driven black hole growth and feedback in cosmological simulations}},
	volume = 464,
	year = 2017}

@article{bai:2015.mhd.pic,
	adsurl = {https://ui.adsabs.harvard.edu/abs/2015ApJ...809...55B},
	archiveprefix = {arXiv},
	author = {{Bai}, Xue-Ning and {Caprioli}, Damiano and {Sironi}, Lorenzo and {Spitkovsky}, Anatoly},
	doi = {10.1088/0004-637X/809/1/55},
	eid = {55},
	eprint = {1412.1087},
	journal = {\apj},
	month = {Aug},
	number = {1},
	pages = {55},
	primaryclass = {astro-ph.HE},
	title = {{Magnetohydrodynamic-particle-in-cell Method for Coupling Cosmic Rays with a Thermal Plasma: Application to Non-relativistic Shocks}},
	volume = {809},
	year = {2015}}

@article{bai:2019.cr.pic.streaming,
	adsurl = {https://ui.adsabs.harvard.edu/abs/2019ApJ...876...60B},
	archiveprefix = {arXiv},
	author = {{Bai}, Xue-Ning and {Ostriker}, Eve C. and {Plotnikov}, Illya and {Stone}, James M.},
	doi = {10.3847/1538-4357/ab1648},
	eid = {60},
	eprint = {1902.10219},
	journal = {\apj},
	month = {May},
	number = {1},
	pages = {60},
	primaryclass = {astro-ph.HE},
	title = {{Magnetohydrodynamic Particle-in-cell Simulations of the Cosmic-Ray Streaming Instability: Linear Growth and Quasi-linear Evolution}},
	volume = {876},
	year = {2019}}

@article{bauer.springel:2012.subsonic.turbulence.sph.movingmesh,
	adsurl = {https://ui.adsabs.harvard.edu/abs/2012MNRAS.423.2558B},
	archiveprefix = {arXiv},
	author = {{Bauer}, Andreas and {Springel}, Volker},
	doi = {10.1111/j.1365-2966.2012.21058.x},
	eprint = {1109.4413},
	journal = {\mnras},
	month = jul,
	number = {3},
	pages = {2558-2578},
	primaryclass = {astro-ph.CO},
	title = {{Subsonic turbulence in smoothed particle hydrodynamics and moving-mesh simulations}},
	volume = {423},
	year = 2012}

@article{benz.asphaug:1994.impact.fracture.sph.grady.kipp.damage.method,
	adsurl = {https://ui.adsabs.harvard.edu/abs/1994Icar..107...98B},
	author = {{Benz}, W. and {Asphaug}, E.},
	doi = {10.1006/icar.1994.1009},
	journal = {\icarus},
	month = jan,
	number = {1},
	pages = {98-116},
	title = {{Impact Simulations with Fracture. I. Method and Tests}},
	volume = {107},
	year = 1994}

@article{benz.asphaug:1995.brittle.solids.sph.weibull.flaw.fracture.model,
	adsurl = {https://ui.adsabs.harvard.edu/abs/1995CoPhC..87..253B},
	author = {{Benz}, W. and {Asphaug}, E.},
	doi = {10.1016/0010-4655(94)00176-3},
	journal = {Computer Physics Communications},
	month = may,
	number = {1-2},
	pages = {253-265},
	title = {{Simulations of brittle solids using smooth particle hydrodynamics}},
	volume = {87},
	year = 1995}

@article{bi:2026.exomoon.rocky.planets.sims.gizmo.aneos,
	adsurl = {https://ui.adsabs.harvard.edu/abs/2026arXiv260804512B},
	archiveprefix = {arXiv},
	author = {{Bi}, Rongxi and {Deng}, Hongping and {Reinhardt}, Christian and {Liu}, Shangfei and {Liu}, Yun},
	doi = {10.48550/arXiv.2608.04512},
	eid = {arXiv:2608.04512},
	eprint = {2608.04512},
	journal = {arXiv e-prints},
	month = aug,
	pages = {arXiv:2608.04512},
	primaryclass = {astro-ph.EP},
	title = {{A Formation-Stage Bottleneck for Exomoons around Close-in Rocky Planets}},
	year = 2026}

@article{biermann:1950.battery.origin.stellar.interstellar.magnetic.fields,
	adsurl = {https://ui.adsabs.harvard.edu/abs/1950ZNatA...5...65B},
	author = {{Biermann}, L.},
	journal = {Zeitschrift Naturforschung Teil A},
	month = jan,
	pages = {65},
	title = {{{\"U}ber den Ursprung der Magnetfelder auf Sternen und im interstellaren Raum}},
	volume = {5},
	year = 1950}

@article{borrow:2018.swift.strong.scaling.weak.scaling.demo,
	adsurl = {https://ui.adsabs.harvard.edu/abs/2018arXiv180701341B},
	archiveprefix = {arXiv},
	author = {{Borrow}, Josh and {Bower}, Richard G. and {Draper}, Peter W. and {Gonnet}, Pedro and {Schaller}, Matthieu},
	doi = {10.48550/arXiv.1807.01341},
	eid = {arXiv:1807.01341},
	eprint = {1807.01341},
	journal = {arXiv e-prints},
	month = jul,
	pages = {arXiv:1807.01341},
	primaryclass = {cs.DC},
	title = {{SWIFT: Maintaining weak-scalability with a dynamic range of $10^4$ in time-step size to harness extreme adaptivity}},
	year = 2018}

@article{bozek:warm.dm.fire,
	adsurl = {https://ui.adsabs.harvard.edu/abs/2019MNRAS.483.4086B},
	archiveprefix = {arXiv},
	author = {{Bozek}, Brandon and {Fitts}, Alex and {Boylan-Kolchin}, Michael and {Garrison-Kimmel}, Shea and {Abazajian}, Kevork and {Bullock}, James S. and {Kere{\v{s}}}, Du{\v{s}}an and {Faucher-Gigu{\`e}re}, Claude-Andr{\'e} and {Wetzel}, Andrew and {Feldmann}, Robert and {Hopkins}, Philip F.},
	doi = {10.1093/mnras/sty3300},
	eprint = {1803.05424},
	journal = {\mnras},
	month = mar,
	number = {3},
	pages = {4086-4099},
	primaryclass = {astro-ph.GA},
	title = {{Warm FIRE: simulating galaxy formation with resonant sterile neutrino dark matter}},
	volume = {483},
	year = 2019}

@article{byrne:2023.fire.elliptical.galaxies.with.agn.feedback,
	adsurl = {https://ui.adsabs.harvard.edu/abs/2024ApJ...973..149B},
	archiveprefix = {arXiv},
	author = {{Byrne}, Lindsey and {Faucher-Gigu{\`e}re}, Claude-Andr{\'e} and {Wellons}, Sarah and {Hopkins}, Philip F. and {Angl{\'e}s-Alc{\'a}zar}, Daniel and {Sultan}, Imran and {Wijers}, Nastasha and {Moreno}, Jorge and {Ponnada}, Sam},
	doi = {10.3847/1538-4357/ad67ca},
	eid = {149},
	eprint = {2310.16086},
	journal = {\apj},
	month = oct,
	number = {2},
	pages = {149},
	primaryclass = {astro-ph.GA},
	title = {{Effects of Multichannel Active Galactic Nuclei Feedback in FIRE Cosmological Simulations of Massive Galaxies}},
	volume = {973},
	year = 2024}

@article{caughlan.fowler:1988.cf88.analytic.thermonuclear.rate.fits,
	adsurl = {https://ui.adsabs.harvard.edu/abs/1988ADNDT..40..283C},
	author = {{Caughlan}, Georgeann R. and {Fowler}, William A.},
	doi = {10.1016/0092-640X(88)90009-5},
	journal = {Atomic Data and Nuclear Data Tables},
	month = jan,
	pages = {283},
	title = {{Thermonuclear Reaction Rates V}},
	volume = {40},
	year = 1988}

@article{chan:2018.cosmicray.fire.gammaray,
	adsurl = {https://ui.adsabs.harvard.edu/abs/2019MNRAS.488.3716C},
	archiveprefix = {arXiv},
	author = {{Chan}, T.~K. and {Kere{\v{s}}}, D. and {Hopkins}, P.~F. and {Quataert}, E. and {Su}, K. -Y. and {Hayward}, C.~C. and {Faucher-Gigu{\`e}re}, C. -A.},
	doi = {10.1093/mnras/stz1895},
	eprint = {1812.10496},
	journal = {\mnras},
	month = {Sep},
	number = {3},
	pages = {3716-3744},
	primaryclass = {astro-ph.GA},
	title = {{Cosmic ray feedback in the FIRE simulations: constraining cosmic ray propagation with GeV {\ensuremath{\gamma}}-ray emission}},
	volume = {488},
	year = {2019}}

@article{choban:2022.fire.dust.growth.destruction.chemistry,
	adsurl = {https://ui.adsabs.harvard.edu/abs/2022MNRAS.514.4506C},
	archiveprefix = {arXiv},
	author = {{Choban}, Caleb R. and {Kere{\v{s}}}, Du{\v{s}}an and {Hopkins}, Philip F. and {Sandstrom}, Karin M. and {Hayward}, Christopher C. and {Faucher-Gigu{\`e}re}, Claude-Andr{\'e}},
	doi = {10.1093/mnras/stac1542},
	eprint = {2201.12369},
	journal = {\mnras},
	month = aug,
	number = {3},
	pages = {4506-4534},
	primaryclass = {astro-ph.GA},
	title = {{The galactic dust-up: modelling dust evolution in FIRE}},
	volume = {514},
	year = 2022}

@article{choban:2026.new.dust.size.evolution.model.gizmo.implications.local.group,
	adsurl = {https://ui.adsabs.harvard.edu/abs/2026arXiv260308504C},
	archiveprefix = {arXiv},
	author = {{Choban}, Caleb R. and {Salim}, Samir and {Kere{\v{s}}}, Du{\v{s}}an and {Roman-Duval}, Julia and {Sandstrom}, Karin M.},
	doi = {10.48550/arXiv.2603.08504},
	eid = {arXiv:2603.08504},
	eprint = {2603.08504},
	journal = {arXiv e-prints},
	month = mar,
	pages = {arXiv:2603.08504},
	primaryclass = {astro-ph.GA},
	title = {{Ashes of FIRE: Modeling Dust Grain Size Evolution in the Local Group with FIRE}},
	year = 2026}

@article{christensen:2023.strong.env.and.form.time.dept.mstar.mhalo.sats.not.same.as.field,
	adsurl = {https://ui.adsabs.harvard.edu/abs/2023arXiv231104975C},
	archiveprefix = {arXiv},
	author = {{Christensen}, Charlotte R. and {Brooks}, Alyson and {Munshi}, Ferah and {Riggs}, Claire and {Van Nest}, Jordan and {Akins}, Hollis and {Quinn}, Thomas R and {Chamberland}, Lucas},
	doi = {10.48550/arXiv.2311.04975},
	eid = {arXiv:2311.04975},
	eprint = {2311.04975},
	journal = {arXiv e-prints},
	month = nov,
	pages = {arXiv:2311.04975},
	primaryclass = {astro-ph.GA},
	title = {{Environment Matters: Predicted Differences in the Stellar Mass--Halo Mass Relation and History of Star Formation for Dwarf Galaxies}},
	year = 2023}

@article{cocchiararo:2025.bh.binary.w.rad.hydro.gizmo.sims,
	adsurl = {https://ui.adsabs.harvard.edu/abs/2025arXiv250818349C},
	archiveprefix = {arXiv},
	author = {{Cocchiararo}, Fabiola and {Franchini}, Alessia and {Lupi}, Alessandro and {Sesana}, Alberto},
	doi = {10.48550/arXiv.2508.18349},
	eid = {arXiv:2508.18349},
	eprint = {2508.18349},
	journal = {arXiv e-prints},
	month = aug,
	pages = {arXiv:2508.18349},
	primaryclass = {astro-ph.HE},
	title = {{Radiation pressure role in accreting massive black hole binaries}},
	year = 2025}

@article{colbrook:passive.scalar.scalings,
	adsurl = {http://adsabs.harvard.edu/abs/2017MNRAS.467.2421C},
	archiveprefix = {arXiv},
	author = {{Colbrook}, M.~J. and {Ma}, X. and {Hopkins}, P.~F. and {Squire}, J.},
	doi = {10.1093/mnras/stx261},
	eprint = {1610.06590},
	journal = {\mnras},
	month = may,
	pages = {2421-2429},
	title = {{Scaling laws of passive-scalar diffusion in the interstellar medium}},
	volume = 467,
	year = 2017}

@article{collins:2004.impact.damage.strength.model.pressure.capped.yield.thermal.softening,
	adsurl = {https://ui.adsabs.harvard.edu/abs/2004M&PS...39..217C},
	author = {{Collins}, Gareth S. and {Melosh}, H. Jay and {Ivanov}, Boris A.},
	doi = {10.1111/j.1945-5100.2004.tb00337.x},
	journal = {\maps},
	month = feb,
	number = {2},
	pages = {217-231},
	title = {{Modeling damage and deformation in impact simulations}},
	volume = {39},
	year = 2004}

@article{crain:eagle.sims,
	adsurl = {http://adsabs.harvard.edu/abs/2015MNRAS.450.1937C},
	archiveprefix = {arXiv},
	author = {{Crain}, R.~A. and {Schaye}, J. and {Bower}, R.~G. and {Furlong}, M. and {Schaller}, M. and {Theuns}, T. and {Dalla Vecchia}, C. and {Frenk}, C.~S. and {McCarthy}, I.~G. and {Helly}, J.~C. and {Jenkins}, A. and {Rosas-Guevara}, Y.~M. and {White}, S.~D.~M. and {Trayford}, J.~W.},
	doi = {10.1093/mnras/stv725},
	eprint = {1501.01311},
	journal = {\mnras},
	month = jun,
	pages = {1937-1961},
	title = {{The EAGLE simulations of galaxy formation: calibration of subgrid physics and model variations}},
	volume = 450,
	year = 2015}

@article{cui:2022.gizmo.simba.largevolume.sims,
	adsurl = {https://ui.adsabs.harvard.edu/abs/2022MNRAS.514..977C},
	archiveprefix = {arXiv},
	author = {{Cui}, Weiguang and {Dave}, Romeel and {Knebe}, Alexander and {Rasia}, Elena and {Gray}, Meghan and {Pearce}, Frazer and {Power}, Chris and {Yepes}, Gustavo and {Anbajagane}, Dhayaa and {Ceverino}, Daniel and {Contreras-Santos}, Ana and {de Andres}, Daniel and {De Petris}, Marco and {Ettori}, Stefano and {Haggar}, Roan and {Li}, Qingyang and {Wang}, Yang and {Yang}, Xiaohu and {Borgani}, Stefano and {Dolag}, Klaus and {Zu}, Ying and {Kuchner}, Ulrike and {Ca{\~n}as}, Rodrigo and {Ferragamo}, Antonio and {Gianfagna}, Giulia},
	doi = {10.1093/mnras/stac1402},
	eprint = {2202.14038},
	journal = {\mnras},
	month = jul,
	number = {1},
	pages = {977-996},
	primaryclass = {astro-ph.GA},
	title = {{THE THREE HUNDRED project: The GIZMO-SIMBA run}},
	volume = {514},
	year = 2022}

@article{cullen:2010.inviscid.sph,
	adsurl = {http://adsabs.harvard.edu/abs/2010MNRAS.408..669C},
	archiveprefix = {arXiv},
	author = {{Cullen}, L. and {Dehnen}, W.},
	doi = {10.1111/j.1365-2966.2010.17158.x},
	eprint = {1006.1524},
	journal = {\mnras},
	month = oct,
	pages = {669-683},
	primaryclass = {astro-ph.IM},
	title = {{Inviscid smoothed particle hydrodynamics}},
	volume = 408,
	year = 2010}

@article{daa:20.hyperrefinement.bh.growth,
	adsurl = {https://ui.adsabs.harvard.edu/abs/2021ApJ...917...53A},
	archiveprefix = {arXiv},
	author = {{Angl{\'e}s-Alc{\'a}zar}, Daniel and {Quataert}, Eliot and {Hopkins}, Philip F. and {Somerville}, Rachel S. and {Hayward}, Christopher C. and {Faucher-Gigu{\`e}re}, Claude-Andr{\'e} and {Bryan}, Greg L. and {Kere{\v{s}}}, Du{\v{s}}an and {Hernquist}, Lars and {Stone}, James M.},
	doi = {10.3847/1538-4357/ac09e8},
	eid = {53},
	eprint = {2008.12303},
	journal = {\apj},
	month = aug,
	number = {2},
	pages = {53},
	primaryclass = {astro-ph.GA},
	title = {{Cosmological Simulations of Quasar Fueling to Subparsec Scales Using Lagrangian Hyper-refinement}},
	volume = {917},
	year = 2021}

@article{dalla.vecchia:target.temperature.sne.delayed.cooling.feedback,
	adsurl = {http://adsabs.harvard.edu/abs/2012MNRAS.426..140D},
	archiveprefix = {arXiv},
	author = {{Dalla Vecchia}, C. and {Schaye}, J.},
	doi = {10.1111/j.1365-2966.2012.21704.x},
	eprint = {1203.5667},
	journal = {\mnras},
	month = oct,
	pages = {140-158},
	title = {{Simulating galactic outflows with thermal supernova feedback}},
	volume = 426,
	year = 2012}

@article{dedner:2002.divb.cleaning.scheme,
	adsurl = {http://adsabs.harvard.edu/abs/2002JCoPh.175..645D},
	author = {{Dedner}, A. and {Kemm}, F. and {Kr{\"o}ner}, D. and {Munz}, C.-D. and {Schnitzer}, T. and {Wesenberg}, M.},
	doi = {10.1006/jcph.2001.6961},
	journal = {Journal of Computational Physics},
	month = jan,
	pages = {645-673},
	title = {{Hyperbolic Divergence Cleaning for the MHD Equations}},
	volume = 175,
	year = 2002}

@article{dehnen.aly:2012.sph.kernels,
	adsurl = {http://adsabs.harvard.edu/abs/2012MNRAS.425.1068D},
	archiveprefix = {arXiv},
	author = {{Dehnen}, W. and {Aly}, H.},
	doi = {10.1111/j.1365-2966.2012.21439.x},
	eprint = {1204.2471},
	journal = {\mnras},
	month = sep,
	pages = {1068-1082},
	primaryclass = {astro-ph.IM},
	title = {{Improving convergence in smoothed particle hydrodynamics simulations without pairing instability}},
	volume = 425,
	year = 2012}

@article{deng:2019.moon.impact.sims.mantle.earth.models.gizmo,
	adsurl = {https://ui.adsabs.harvard.edu/abs/2019ApJ...887..211D},
	archiveprefix = {arXiv},
	author = {{Deng}, Hongping and {Ballmer}, Maxim D. and {Reinhardt}, Christian and {Meier}, Matthias M.~M. and {Mayer}, Lucio and {Stadel}, Joachim and {Benitez}, Federico},
	doi = {10.3847/1538-4357/ab50b9},
	eid = {211},
	eprint = {1904.02407},
	journal = {\apj},
	month = dec,
	number = {2},
	pages = {211},
	primaryclass = {astro-ph.EP},
	title = {{Primordial Earth Mantle Heterogeneity Caused by the Moon-forming Giant Impact?}},
	volume = {887},
	year = 2019}

@article{deng:2019.mri.turb.sims.gizmo.methods,
	adsurl = {https://ui.adsabs.harvard.edu/abs/2019ApJS..241...26D},
	archiveprefix = {arXiv},
	author = {{Deng}, Hongping and {Mayer}, Lucio and {Latter}, Henrik and {Hopkins}, Philip F. and {Bai}, Xue-Ning},
	doi = {10.3847/1538-4365/ab0957},
	eid = {26},
	eprint = {1901.05190},
	journal = {\apjs},
	month = apr,
	number = {2},
	pages = {26},
	primaryclass = {astro-ph.EP},
	title = {{Local Simulations of MRI turbulence with Meshless Methods}},
	volume = {241},
	year = 2019}

@article{deng:giant.impact.sim.mfm,
	adsurl = {http://adsabs.harvard.edu/abs/2017arXiv171104589D},
	archiveprefix = {arXiv},
	author = {{Deng}, H. and {Reinhardt}, C. and {Benitez}, F. and {Mayer}, L. and {Stadel}, J.},
	eprint = {1711.04589},
	journal = {\apj, in press, arXiv:1711.04589},
	month = nov,
	primaryclass = {astro-ph.EP},
	title = {{Enhanced mixing in giant impact simulations with a new Lagrangian method}},
	year = 2017}

@article{deng:gravito.turb.frag.convergence.gizmo.methods,
	adsurl = {http://adsabs.harvard.edu/abs/2017ApJ...847...43D},
	archiveprefix = {arXiv},
	author = {{Deng}, H. and {Mayer}, L. and {Meru}, F.},
	doi = {10.3847/1538-4357/aa872b},
	eid = {43},
	eprint = {1706.00417},
	journal = {\apj},
	month = sep,
	pages = {43},
	primaryclass = {astro-ph.EP},
	title = {{Convergence of the Critical Cooling Rate for Protoplanetary Disk Fragmentation Achieved: The Key Role of Numerical Dissipation of Angular Momentum}},
	volume = 847,
	year = 2017}

@article{derdzinski:2025.emri.simulations.code.comparison.gizmo.looks.quite.good.disk.spreading.common.to.all.lagrangian.codes.bc.boundary.conditions.but.behaves.well.vetted.well.for.long.disk.integration,
	adsurl = {https://ui.adsabs.harvard.edu/abs/2025arXiv251210893D},
	archiveprefix = {arXiv},
	author = {{Derdzinski}, Andrea and {Dittmann}, Alexander J. and {Franchini}, Alessia and {Lupi}, Alessandro and {Brucy}, No{\'e} and {Capelo}, Pedro R. and {Masset}, Fr{\'e}d{\'e}ric S. and {Mignon-Risse}, Rapha{\"e}l and {Rizzo Smith}, Michael and {Santiago-Leandro}, Edwin and {Toscani}, Martina and {Velasco-Romero}, David A. and {Wissing}, Robert and {Garg}, Mudit and {Mayer}, Lucio and {Serafinelli}, Roberto and {Souvaitzis}, Lazaros and {D'Orazio}, Daniel J. and {Menu}, Jonathan},
	doi = {10.48550/arXiv.2512.10893},
	eid = {arXiv:2512.10893},
	eprint = {2512.10893},
	journal = {arXiv e-prints},
	month = dec,
	pages = {arXiv:2512.10893},
	primaryclass = {astro-ph.HE},
	title = {{The LISA Astrophysics ``Disc-IMRI'' Code Comparison Project: Intermediate-Mass-Ratio Binaries in AGN-Like Discs}},
	year = 2025}

@article{drucker.prager:1952.pressure.dependent.yield.criterion.soil.mechanics,
	author = {{Drucker}, D. C. and {Prager}, W.},
	doi = {10.1090/qam/48291},
	journal = {Quarterly of Applied Mathematics},
	number = {2},
	pages = {157-165},
	title = {{Soil mechanics and plastic analysis or limit design}},
	volume = {10},
	year = {1952}}

@article{duffell.macfadyen:2013.jet.code.radially.moving.mesh.resolves.rt.in.relativistic.fireball,
	adsurl = {https://ui.adsabs.harvard.edu/abs/2013ApJ...775...87D},
	archiveprefix = {arXiv},
	author = {{Duffell}, Paul C. and {MacFadyen}, Andrew I.},
	doi = {10.1088/0004-637X/775/2/87},
	eid = {87},
	eprint = {1302.7306},
	journal = {\apj},
	month = oct,
	number = {2},
	pages = {87},
	primaryclass = {astro-ph.HE},
	title = {{Rayleigh-Taylor Instability in a Relativistic Fireball on a Moving Computational Grid}},
	volume = {775},
	year = 2013}

@article{duffell:2012.disco.method.protoplanetary.disk,
	adsurl = {http://adsabs.harvard.edu/abs/2012ApJ...755....7D},
	archiveprefix = {arXiv},
	author = {{Duffell}, P.~C. and {MacFadyen}, A.~I.},
	doi = {10.1088/0004-637X/755/1/7},
	eid = {7},
	eprint = {1202.5608},
	journal = {\apj},
	month = aug,
	pages = {7},
	primaryclass = {astro-ph.EP},
	title = {{Global Calculations of Density Waves and Gap Formation in Protoplanetary Disks Using a Moving Mesh}},
	volume = 755,
	year = 2012}

@article{duffell:2014.smooth.moving.mesh.motion,
	adsurl = {http://adsabs.harvard.edu/abs/2014arXiv1407.7300D},
	archiveprefix = {arXiv},
	author = {{Duffell}, P.~C. and {MacFadyen}, A.~I.},
	eprint = {1407.7300},
	journal = {\mnras, in press, arxiv:1407.7300},
	month = jul,
	primaryclass = {astro-ph.IM},
	title = {{High-Frequency Voronoi Noise Reduced by Smoothed Mesh Motion}},
	year = 2014}

@article{duffell:2016.disco.code.disks,
	adsurl = {https://ui.adsabs.harvard.edu/abs/2016ApJS..226....2D},
	archiveprefix = {arXiv},
	author = {{Duffell}, Paul C.},
	doi = {10.3847/0067-0049/226/1/2},
	eid = {2},
	eprint = {1605.03577},
	journal = {\apjs},
	month = sep,
	number = {1},
	pages = {2},
	primaryclass = {physics.comp-ph},
	title = {{DISCO: A 3D Moving-mesh Magnetohydrodynamics Code Designed for the Study of Astrophysical Disks}},
	volume = {226},
	year = 2016}

@article{duffell:2024.santa.barbara.binary.disk.code.comparison.gizmo.tests.comparable.ideal.performance,
	adsurl = {https://ui.adsabs.harvard.edu/abs/2024ApJ...970..156D},
	archiveprefix = {arXiv},
	author = {{Duffell}, Paul C. and {Dittmann}, Alexander J. and {D'Orazio}, Daniel J. and {Franchini}, Alessia and {Kratter}, Kaitlin M. and {Penzlin}, Anna B.~T. and {Ragusa}, Enrico and {Siwek}, Magdalena and {Tiede}, Christopher and {Wang}, Haiyang and {Zrake}, Jonathan and {Dempsey}, Adam M. and {Haiman}, Zoltan and {Lupi}, Alessandro and {Pirog}, Michal and {Ryan}, Geoffrey},
	doi = {10.3847/1538-4357/ad5a7e},
	eid = {156},
	eprint = {2402.13039},
	journal = {\apj},
	month = aug,
	number = {2},
	pages = {156},
	primaryclass = {astro-ph.SR},
	title = {{The Santa Barbara Binary‑disk Code Comparison}},
	volume = {970},
	year = 2024}

@article{durrive:2015.bfield.battery.from.ionization.opacity,
	adsurl = {https://ui.adsabs.harvard.edu/abs/2015MNRAS.453..345D},
	archiveprefix = {arXiv},
	author = {{Durrive}, J.-B. and {Langer}, M.},
	doi = {10.1093/mnras/stv1578},
	eprint = {1506.08177},
	journal = {\mnras},
	month = oct,
	number = {1},
	pages = {345-356},
	primaryclass = {astro-ph.CO},
	title = {{Intergalactic magnetogenesis at Cosmic Dawn by photoionization}},
	volume = {453},
	year = 2015}

@article{edwards:2014.kokkos.performance.portability.manycore.polymorphic.memory,
	author = {{Edwards}, H. Carter and {Trott}, Christian R. and {Sunderland}, Daniel},
	doi = {10.1016/j.jpdc.2014.07.003},
	issn = {0743-7315},
	journal = {Journal of Parallel and Distributed Computing},
	month = dec,
	note = {Domain-Specific Languages and High-Level Frameworks for High-Performance Computing},
	number = {12},
	pages = {3202-3216},
	title = {{Kokkos: Enabling manycore performance portability through polymorphic memory access patterns}},
	volume = {74},
	year = 2014}

@article{fang:2025.moon.impact.giant.impact.sims.aneos.gizmo,
	adsurl = {https://ui.adsabs.harvard.edu/abs/2025MNRAS.537L..14F},
	archiveprefix = {arXiv},
	author = {{Fang}, Tong and {Bi}, Rongxi and {Zhang}, Hui and {Zhou}, You and {Reinhardt}, Christian and {Deng}, Hongping},
	doi = {10.1093/mnrasl/slae109},
	eprint = {2411.14709},
	journal = {\mnras},
	month = feb,
	number = {1},
	pages = {L14-L20},
	primaryclass = {astro-ph.EP},
	title = {{The moon-forming impact as a constraint for the inner Solar system's formation}},
	volume = {537},
	year = 2025}

@article{federrath:2012.sfe.pwrspec.vs.time.sims,
	adsurl = {http://adsabs.harvard.edu/abs/2012arXiv1211.6433F},
	archiveprefix = {arXiv},
	author = {{Federrath}, C. and {Klessen}, R.~S.},
	doi = {10.1088/0004-637X/763/1/51},
	eid = {51},
	eprint = {1211.6433},
	journal = {\apj},
	month = {January},
	pages = {51},
	primaryclass = {astro-ph.SR},
	title = {{On the Star Formation Efficiency of Turbulent Magnetized Clouds}},
	volume = 763,
	year = 2013}

@article{fedrigo.lupi:2025.grmhd.gizmo,
	adsurl = {https://ui.adsabs.harvard.edu/abs/2025A&A...700A.112F},
	archiveprefix = {arXiv},
	author = {{Fedrigo}, Giacomo and {Lupi}, Alessandro},
	doi = {10.1051/0004-6361/202554291},
	eid = {A112},
	eprint = {2506.15775},
	journal = {\aap},
	month = aug,
	pages = {A112},
	primaryclass = {astro-ph.HE},
	title = {{A general relativistic magnetohydrodynamics extension to mesh-less schemes in the code GIZMO}},
	volume = {700},
	year = 2025}

@article{filippova:2026.nimhd.gizmo.starforge.fx.gmcs.disks.stars,
	adsurl = {https://ui.adsabs.harvard.edu/abs/2026MNRAS.551g1501F},
	archiveprefix = {arXiv},
	author = {{Filippova}, Nina and {Offner}, Stella S.~R. and {Grudi{\'c}}, Michael Y. and {Hopkins}, Philip F.},
	doi = {10.1093/mnras/stag1501},
	eid = {stag1501},
	eprint = {2608.19518},
	journal = {\mnras},
	month = sep,
	number = {2},
	pages = {stag1501},
	primaryclass = {astro-ph.SR},
	title = {{Non-ideal MHD and protostellar feedback effects on disc formation and evolution in numerical simulations of star cluster formation}},
	volume = {551},
	year = 2026}

@article{fitts:2019.fire.dwarfs.sidm.wdm.cdm,
	adsurl = {https://ui.adsabs.harvard.edu/abs/2019MNRAS.490..962F},
	archiveprefix = {arXiv},
	author = {{Fitts}, Alex and {Boylan-Kolchin}, Michael and {Bozek}, Brandon and {Bullock}, James S. and {Graus}, Andrew and {Robles}, Victor and {Hopkins}, Philip F. and {El-Badry}, Kareem and {Garrison-Kimmel}, Shea and {Faucher-Gigu{\`e}re}, Claude-Andr{\'e} and {Wetzel}, Andrew and {Kere{\v{s}}}, Du{\v{s}}an},
	doi = {10.1093/mnras/stz2613},
	eprint = {1811.11791},
	journal = {\mnras},
	month = nov,
	number = {1},
	pages = {962-977},
	primaryclass = {astro-ph.GA},
	title = {{Dwarf galaxies in CDM, WDM, and SIDM: disentangling baryons and dark matter physics}},
	volume = {490},
	year = 2019}

@article{fletcher:2019.gizmo.vs.many.codes.comparison.migration.orbital.dynamics.detailed.differences.in.gap.accretion.dynamics.from.sink.and.numerical.viscosities,
	adsurl = {https://ui.adsabs.harvard.edu/abs/2019MNRAS.486.4398F},
	archiveprefix = {arXiv},
	author = {{Fletcher}, M. and {Nayakshin}, S. and {Stamatellos}, D. and {Dehnen}, W. and {Meru}, F. and {Mayer}, L. and {Deng}, H. and {Rice}, K.},
	doi = {10.1093/mnras/stz1123},
	eprint = {1901.08089},
	journal = {\mnras},
	month = jul,
	number = {3},
	pages = {4398-4413},
	primaryclass = {astro-ph.EP},
	title = {{Giant planets and brown dwarfs on wide orbits: a code comparison project}},
	volume = {486},
	year = 2019}

@article{frenk:1999.sb.cluster,
	adsurl = {http://adsabs.harvard.edu/abs/1999ApJ...525..554F},
	author = {{Frenk}, C.~S. and others},
	doi = {10.1086/307908},
	eprint = {astro-ph/9906160},
	journal = {\apj},
	month = nov,
	pages = {554-582},
	title = {{The Santa Barbara Cluster Comparison Project: A Comparison of Cosmological Hydrodynamics Solutions}},
	volume = 525,
	year = 1999}

@article{frontiere:2017.crksph.reproducing.kernel.corrections.restore.linear.consistency.sph,
	adsurl = {https://ui.adsabs.harvard.edu/abs/2017JCoPh.332..160F},
	archiveprefix = {arXiv},
	author = {{Frontiere}, Nicholas and {Raskin}, Cody D. and {Owen}, J. Michael},
	doi = {10.1016/j.jcp.2016.12.004},
	eprint = {1605.00725},
	journal = {Journal of Computational Physics},
	month = mar,
	pages = {160-209},
	primaryclass = {physics.comp-ph},
	title = {{CRKSPH - A Conservative Reproducing Kernel Smoothed Particle Hydrodynamics Scheme}},
	volume = {332},
	year = 2017}

@article{frontiere:2023.crk.hacc.conservative.reproducing.kernel.sph.gpu.cosmology.code.methods,
	adsurl = {https://ui.adsabs.harvard.edu/abs/2023ApJS..264...34F},
	archiveprefix = {arXiv},
	author = {{Frontiere}, Nicholas and {Emberson}, J.~D. and {Buehlmann}, Michael and {Adamo}, Joseph and {Habib}, Salman and {Heitmann}, Katrin and {Faucher-Gigu{\`e}re}, Claude-Andr{\'e}},
	doi = {10.3847/1538-4365/aca58d},
	eid = {34},
	eprint = {2202.02840},
	journal = {\apjs},
	month = feb,
	number = {2},
	pages = {34},
	primaryclass = {astro-ph.CO},
	title = {{Simulating Hydrodynamics in Cosmology with CRK-HACC}},
	volume = {264},
	year = 2023}

@inproceedings{frontiere:2025.crk.hacc.trillion.particle.frontier.exascale.hydro.gordon.bell.throughput.scaling,
	adsurl = {https://ui.adsabs.harvard.edu/abs/2025hpcn.conf...25F},
	archiveprefix = {arXiv},
	author = {{Frontiere}, Nicholas and {Emberson}, J.~D. and {Buehlmann}, Michael and {Rangel}, Esteban M. and {Habib}, Salman and {Heitmann}, Katrin and {Larsen}, Patricia and {Morozov}, Vitali and {Pope}, Adrian and {Faucher-Gigu{\`e}re}, Claude-Andr{\'e} and {Georgiadou}, Antigoni and {Lebrun-Grandi{\'e}}, Damien and {Prokopenko}, Andrey},
	booktitle = {SC '25: Proceedings of the International Conference for High Performance Computing},
	doi = {10.1145/3712285.3771786},
	eprint = {2510.03557},
	month = nov,
	pages = {25-35},
	primaryclass = {cs.DC},
	title = {{Cosmological Hydrodynamics at Exascale: A Trillion-Particle Leap in Capability}},
	year = 2025}

@article{gaburov:2011.meshless.dg.particle.method,
	adsurl = {http://adsabs.harvard.edu/abs/2011MNRAS.414..129G},
	archiveprefix = {arXiv},
	author = {{Gaburov}, E. and {Nitadori}, K.},
	doi = {10.1111/j.1365-2966.2011.18313.x},
	eprint = {1006.4159},
	journal = {\mnras},
	month = jun,
	pages = {129-154},
	primaryclass = {astro-ph.IM},
	title = {{Astrophysical weighted particle magnetohydrodynamics}},
	volume = 414,
	year = 2011}

@article{girichidis:2021.cr.transport.w.spectral.reconnection.hack,
	adsurl = {https://ui.adsabs.harvard.edu/abs/2022MNRAS.510.3917G},
	archiveprefix = {arXiv},
	author = {{Girichidis}, Philipp and {Pfrommer}, Christoph and {Pakmor}, R{\"u}diger and {Springel}, Volker},
	doi = {10.1093/mnras/stab3462},
	eprint = {2109.13250},
	journal = {\mnras},
	month = mar,
	number = {3},
	pages = {3917-3938},
	primaryclass = {astro-ph.GA},
	title = {{Spectrally resolved cosmic rays - II. Momentum-dependent cosmic ray diffusion drives powerful galactic winds}},
	volume = {510},
	year = 2022}

@article{gray:2001.sph.elastic.dynamics.oscillating.plate.tensile.stability,
	adsurl = {https://ui.adsabs.harvard.edu/abs/2001CMAME.190.6641G},
	author = {{Gray}, J.~P. and {Monaghan}, J.~J. and {Swift}, R.~P.},
	doi = {10.1016/S0045-7825(01)00254-7},
	journal = {Computer Methods in Applied Mechanics and Engineering},
	month = jan,
	number = {49},
	pages = {6641-6662},
	title = {{SPH elastic dynamics}},
	volume = {190},
	year = 2001}

@article{grudic:2019.imf.sampling.fx.on.gmc.destruction,
	adsurl = {https://ui.adsabs.harvard.edu/abs/2019MNRAS.488.2970G},
	archiveprefix = {arXiv},
	author = {{Grudi{\'c}}, Michael Y. and {Hopkins}, Philip F.},
	doi = {10.1093/mnras/stz1820},
	eprint = {1809.08344},
	journal = {\mnras},
	month = sep,
	number = {2},
	pages = {2970-2975},
	primaryclass = {astro-ph.GA},
	title = {{The elephant in the room: the importance of the details of massive star formation in molecular clouds}},
	volume = {488},
	year = 2019}

@article{grudic:2020.tidal.timestep.criterion,
	adsurl = {https://ui.adsabs.harvard.edu/abs/2020MNRAS.495.4306G},
	archiveprefix = {arXiv},
	author = {{Grudi{\'c}}, Michael Y. and {Hopkins}, Philip F.},
	doi = {10.1093/mnras/staa1453},
	eprint = {1910.06349},
	journal = {\mnras},
	month = may,
	number = {4},
	pages = {4306-4313},
	primaryclass = {astro-ph.IM},
	title = {{A general-purpose time-step criterion for simulations with gravity}},
	volume = {495},
	year = 2020}

@article{grudic:2021.accelerating.hydro.with.adaptive.force.updates,
	adsurl = {https://ui.adsabs.harvard.edu/abs/2021MNRAS.507.1064G},
	archiveprefix = {arXiv},
	author = {{Grudi{\'c}}, Michael Y.},
	doi = {10.1093/mnras/stab2208},
	eprint = {2010.13792},
	journal = {\mnras},
	month = oct,
	number = {1},
	pages = {1064-1071},
	primaryclass = {astro-ph.IM},
	title = {{Accelerating self-gravitating hydrodynamics simulations with adaptive force updates}},
	volume = {507},
	year = 2021}

@article{grudic:2022.sf.fullstarforge.imf,
	adsurl = {https://ui.adsabs.harvard.edu/abs/2022MNRAS.512..216G},
	archiveprefix = {arXiv},
	author = {{Grudi{\'c}}, Michael Y. and {Guszejnov}, D{\'a}vid and {Offner}, Stella S.~R. and {Rosen}, Anna L. and {Raju}, Aman N. and {Faucher-Gigu{\`e}re}, Claude-Andr{\'e} and {Hopkins}, Philip F.},
	doi = {10.1093/mnras/stac526},
	eprint = {2201.00882},
	journal = {\mnras},
	month = may,
	number = {1},
	pages = {216-232},
	primaryclass = {astro-ph.GA},
	title = {{The dynamics and outcome of star formation with jets, radiation, winds, and supernovae in concert}},
	volume = {512},
	year = 2022}

@article{grudic:cluster.properties,
	adsurl = {http://adsabs.harvard.edu/abs/2018MNRAS.481..688G},
	archiveprefix = {arXiv},
	author = {{Grudi{\'c}}, M.~Y. and {Guszejnov}, D. and {Hopkins}, P.~F. and {Lamberts}, A. and {Boylan-Kolchin}, M. and {Murray}, N. and {Schmitz}, D.},
	doi = {10.1093/mnras/sty2303},
	eprint = {1708.09065},
	journal = {\mnras},
	month = nov,
	pages = {688-702},
	title = {{From the top down and back up again: star cluster structure from hierarchical star formation}},
	volume = 481,
	year = 2018}

@misc{grudic:meshoid.analysis.software,
	author = {{Grudi\'c}, Michael Y.},
	howpublished = {Astrophysics Source Code / software, \url{https://github.com/mikegrudic/meshoid}},
	note = {Add Zenodo DOI},
	title = {{MESHOID}: MESHless Operations such as Integrals and Derivatives},
	year = 2021}

@article{grudic:starforge.methods,
	adsurl = {https://ui.adsabs.harvard.edu/abs/2021MNRAS.506.2199G},
	archiveprefix = {arXiv},
	author = {{Grudi{\'c}}, Michael Y. and {Guszejnov}, D{\'a}vid and {Hopkins}, Philip F. and {Offner}, Stella S.~R. and {Faucher-Gigu{\`e}re}, Claude-Andr{\'e}},
	doi = {10.1093/mnras/stab1347},
	eprint = {2010.11254},
	journal = {\mnras},
	month = sep,
	number = {2},
	pages = {2199-2231},
	primaryclass = {astro-ph.IM},
	title = {{STARFORGE: Towards a comprehensive numerical model of star cluster formation and feedback}},
	volume = {506},
	year = 2021}

@article{guerrera:2019.sph.exa.scalings,
	adsurl = {https://ui.adsabs.harvard.edu/abs/2019arXiv190503344G},
	archiveprefix = {arXiv},
	author = {{Guerrera}, Danilo and {Cavelan}, Aur{\'e}lien and {Cabez{\'o}n}, Rub{\'e}n M. and {Imbert}, David and {Piccinali}, Jean-Guillaume and {Mohammed}, Ali and {Mayer}, Lucio and {Reed}, Darren and {Ciorba}, Florina M.},
	doi = {10.48550/arXiv.1905.03344},
	eid = {arXiv:1905.03344},
	eprint = {1905.03344},
	journal = {arXiv e-prints},
	month = apr,
	pages = {arXiv:1905.03344},
	primaryclass = {physics.comp-ph},
	title = {{SPH-EXA: Enhancing the Scalability of SPH codes Via an Exascale-Ready SPH Mini-App}},
	year = 2019}

@article{guszejnov:2018.isothermal.nocutoff,
	adsurl = {http://adsabs.harvard.edu/abs/2018MNRAS.480..182G},
	archiveprefix = {arXiv},
	author = {{Guszejnov}, D. and {Hopkins}, P.~F. and {Grudi{\'c}}, M.~Y. and {Krumholz}, M.~R. and {Federrath}, C.},
	doi = {10.1093/mnras/sty1847},
	eprint = {1804.08574},
	journal = {\mnras},
	month = oct,
	pages = {182-191},
	title = {{Isothermal Fragmentation: Is there a low-mass cut-off?}},
	volume = 480,
	year = 2018}

@article{guszejnov:2020.starforge.jets,
	adsurl = {https://ui.adsabs.harvard.edu/abs/2021MNRAS.502.3646G},
	archiveprefix = {arXiv},
	author = {{Guszejnov}, D{\'a}vid and {Grudi{\'c}}, Michael Y. and {Hopkins}, Philip F. and {Offner}, Stella S.~R. and {Faucher-Gigu{\`e}re}, Claude-Andr{\'e}},
	doi = {10.1093/mnras/stab278},
	eprint = {2010.11249},
	journal = {\mnras},
	month = apr,
	number = {3},
	pages = {3646-3663},
	primaryclass = {astro-ph.GA},
	title = {{STARFORGE: the effects of protostellar outflows on the IMF}},
	volume = {502},
	year = 2021}

@article{guszejnov:starforge.environment.multiplicity,
	adsurl = {https://ui.adsabs.harvard.edu/abs/2023MNRAS.518.4693G},
	archiveprefix = {arXiv},
	author = {{Guszejnov}, D{\'a}vid and {Raju}, Aman N. and {Offner}, Stella S.~R. and {Grudi{\'c}}, Michael Y. and {Faucher-Gigu{\`e}re}, Claude-Andr{\'e} and {Hopkins}, Philip F. and {Rosen}, Anna L.},
	doi = {10.1093/mnras/stac3268},
	eprint = {2208.02844},
	journal = {\mnras},
	month = jan,
	number = {3},
	pages = {4693-4712},
	primaryclass = {astro-ph.GA},
	title = {{Effects of the environment on the multiplicity properties of stars in the STARFORGE simulations}},
	volume = {518},
	year = 2023}

@article{hainje:2026.dm.baryon.interactions.application.isolated.disk.galaxy,
	adsurl = {https://ui.adsabs.harvard.edu/abs/2026arXiv260324688H},
	archiveprefix = {arXiv},
	author = {{Hainje}, Connor and {Farrar}, Glennys R.},
	doi = {10.48550/arXiv.2603.24688},
	eid = {arXiv:2603.24688},
	eprint = {2603.24688},
	journal = {arXiv e-prints},
	month = mar,
	pages = {arXiv:2603.24688},
	primaryclass = {astro-ph.CO},
	title = {{A New Method to Simulate Dark Matter-Baryon Interactions and Application to an Isolated Disk Galaxy}},
	year = 2026}

@article{hennebelle:2008.protostellar.jets,
	adsurl = {http://adsabs.harvard.edu/abs/2008A%26A...477....9H},
	archiveprefix = {arXiv},
	author = {{Hennebelle}, P. and {Fromang}, S.},
	doi = {10.1051/0004-6361:20078309},
	eprint = {0709.2886},
	journal = {\aap},
	month = jan,
	pages = {9-24},
	title = {{Magnetic processes in a collapsing dense core. I. Accretion and ejection}},
	volume = 477,
	year = 2008}

@article{hirashita.chen:2023.closed.form.turbulent.grain.velocities.coagulation.drives.large.grains.in.smgs,
	adsurl = {https://ui.adsabs.harvard.edu/abs/2023MNRAS.526.4710H},
	archiveprefix = {arXiv},
	author = {{Hirashita}, Hiroyuki and {Chen}, Chian-Chou},
	doi = {10.1093/mnras/stad3077},
	eprint = {2310.04014},
	journal = {\mnras},
	month = dec,
	number = {3},
	pages = {4710-4717},
	primaryclass = {astro-ph.GA},
	title = {{Submillimetre galaxies as laboratories for dust grain coagulation}},
	volume = {526},
	year = 2023}

@article{hix.meyer:2006.xnet.thermonuclear.kinetics.network.solver,
	adsurl = {https://ui.adsabs.harvard.edu/abs/2006NuPhA.777..188H},
	archiveprefix = {arXiv},
	author = {{Hix}, W. Raphael and {Meyer}, Bradley S.},
	doi = {10.1016/j.nuclphysa.2004.10.009},
	eprint = {astro-ph/0509698},
	journal = {\nphysa},
	month = oct,
	pages = {188-207},
	primaryclass = {astro-ph},
	title = {{Thermonuclear kinetics in astrophysics}},
	volume = {777},
	year = 2006}

@article{hopkins.2016:dust.gas.molecular.cloud.dynamics.sims,
	adsurl = {http://adsabs.harvard.edu/abs/2016MNRAS.456.4174H},
	archiveprefix = {arXiv},
	author = {{Hopkins}, P.~F. and {Lee}, H.},
	doi = {10.1093/mnras/stv2745},
	eprint = {1510.02477},
	journal = {\mnras},
	month = mar,
	pages = {4174-4190},
	title = {{The fundamentally different dynamics of dust and gas in molecular clouds}},
	volume = 456,
	year = 2016}

@article{hopkins.most:2025.time.dilation.methods.extreme.timestepping,
	adsurl = {https://ui.adsabs.harvard.edu/abs/2025arXiv251009756H},
	archiveprefix = {arXiv},
	author = {{Hopkins}, Philip F. and {Most}, Elias R.},
	doi = {10.48550/arXiv.2510.09756},
	eid = {arXiv:2510.09756},
	eprint = {2510.09756},
	journal = {arXiv e-prints},
	month = oct,
	pages = {arXiv:2510.09756},
	primaryclass = {astro-ph.IM},
	title = {{Time-Dilation Methods for Extreme Multiscale Timestepping Problems}},
	year = 2025}

@article{hopkins.quataert:2011.analytic.angular.momentum.transport.gravitational.torques,
	adsurl = {https://ui.adsabs.harvard.edu/abs/2011MNRAS.415.1027H},
	archiveprefix = {arXiv},
	author = {{Hopkins}, Philip F. and {Quataert}, Eliot},
	doi = {10.1111/j.1365-2966.2011.18542.x},
	eprint = {1007.2647},
	journal = {\mnras},
	month = aug,
	number = {2},
	pages = {1027-1050},
	primaryclass = {astro-ph.CO},
	title = {{An analytic model of angular momentum transport by gravitational torques: from galaxies to massive black holes}},
	volume = {415},
	year = 2011}

@article{hopkins:2013.fire,
	adsurl = {http://adsabs.harvard.edu/abs/2013arXiv1311.2073H},
	archiveprefix = {arXiv},
	author = {{Hopkins}, P.~F. and {Keres}, D. and {Onorbe}, J. and {Faucher-Giguere}, C.-A. and {Quataert}, E. and {Murray}, N. and {Bullock}, J.~S.},
	doi = {10.1093/mnras/stu1738},
	eprint = {1311.2073},
	journal = {\mnras},
	month = {November},
	pages = {581-603},
	primaryclass = {astro-ph.CO},
	title = {{Galaxies on FIRE (Feedback In Realistic Environments): Stellar Feedback Explains Cosmologically Inefficient Star Formation}},
	volume = 445,
	year = 2014}

@misc{hopkins:2014.gizmo.ascl.source.code.record,
	adsurl = {https://ui.adsabs.harvard.edu/abs/2014ascl.soft10003H},
	archiveprefix = {ascl},
	author = {{Hopkins}, Philip F.},
	eid = {ascl:1410.003},
	eprint = {1410.003},
	howpublished = {Astrophysics Source Code Library, record ascl:1410.003},
	month = oct,
	title = {{GIZMO: Multi-method magneto-hydrodynamics+gravity code}},
	year = 2014}

@article{hopkins:2017.acoustic.RDI,
	adsurl = {http://adsabs.harvard.edu/abs/2018MNRAS.480.2813H},
	archiveprefix = {arXiv},
	author = {{Hopkins}, P.~F. and {Squire}, J.},
	doi = {10.1093/mnras/sty1982},
	eprint = {1707.02997},
	journal = {\mnras},
	month = oct,
	pages = {2813-2838},
	primaryclass = {astro-ph.SR},
	title = {{The resonant drag instability (RDI): acoustic modes}},
	volume = 480,
	year = 2018}

@article{hopkins:2019.grudic.photon.momentum.rad.pressure.coupling,
	adsurl = {https://ui.adsabs.harvard.edu/abs/2019MNRAS.483.4187H},
	archiveprefix = {arXiv},
	author = {{Hopkins}, Philip F. and {Grudi{\'c}}, Michael Y.},
	doi = {10.1093/mnras/sty3089},
	eprint = {1803.07573},
	journal = {\mnras},
	month = {Mar},
	number = {3},
	pages = {4187-4196},
	primaryclass = {astro-ph.GA},
	title = {{Numerical problems in coupling photon momentum (radiation pressure) to gas}},
	volume = {483},
	year = {2019}}

@article{hopkins:2019.mhd.rdi.periodic.box.sims,
	adsurl = {https://ui.adsabs.harvard.edu/abs/2020MNRAS.496.2123H},
	archiveprefix = {arXiv},
	author = {{Hopkins}, Philip F. and {Squire}, Jonathan and {Seligman}, Darryl},
	doi = {10.1093/mnras/staa1046},
	eprint = {1904.11494},
	journal = {\mnras},
	month = apr,
	number = {2},
	pages = {2123-2154},
	primaryclass = {astro-ph.GA},
	title = {{Simulating diverse instabilities of dust in magnetized gas}},
	volume = {496},
	year = 2020}

@article{hopkins:2019.stable.fuzzy.dm.methods,
	adsurl = {https://ui.adsabs.harvard.edu/abs/2019MNRAS.489.2367H},
	archiveprefix = {arXiv},
	author = {{Hopkins}, Philip F.},
	doi = {10.1093/mnras/stz1922},
	eprint = {1811.05583},
	journal = {\mnras},
	month = oct,
	number = {2},
	pages = {2367-2376},
	primaryclass = {astro-ph.CO},
	title = {{A stable finite-volume method for scalar field dark matter}},
	volume = {489},
	year = 2019}

@article{hopkins:2020.cr.transport.model.fx.galform,
	adsurl = {https://ui.adsabs.harvard.edu/abs/2021MNRAS.501.3663H},
	archiveprefix = {arXiv},
	author = {{Hopkins}, Philip F. and {Chan}, T.~K. and {Squire}, Jonathan and {Quataert}, Eliot and {Ji}, Suoqing and {Kere{\v{s}}}, Du{\v{s}}an and {Faucher-Gigu{\`e}re}, Claude-Andr{\'e}},
	doi = {10.1093/mnras/staa3692},
	eprint = {2004.02897},
	journal = {\mnras},
	month = mar,
	number = {3},
	pages = {3663-3669},
	primaryclass = {astro-ph.GA},
	title = {{Effects of different cosmic ray transport models on galaxy formation}},
	volume = {501},
	year = 2021}

@article{hopkins:2021.dusty.winds.gmcs.rdis,
	adsurl = {https://ui.adsabs.harvard.edu/abs/2021arXiv210704608H},
	archiveprefix = {arXiv},
	author = {{Hopkins}, Philip F. and {Rosen}, Anna L. and {Squire}, Jonathan and {Panopoulou}, Georgia V. and {Soliman}, Nadine H. and {Seligman}, Darryl and {Steinwandel}, Ulrich P.},
	eid = {arXiv:2107.04608},
	eprint = {2107.04608},
	journal = {\mnras, in press, arXiv:2107.04608},
	month = jul,
	pages = {arXiv:2107.04608},
	primaryclass = {astro-ph.GA},
	title = {{Dust in the Wind with Resonant Drag Instabilities: I. The Dynamics of Dust-Driven Outflows in GMCs and HII Regions}},
	year = 2021}

@article{hopkins:2022.cr.subgrid.model,
	adsurl = {https://ui.adsabs.harvard.edu/abs/2023MNRAS.522.2936H},
	archiveprefix = {arXiv},
	author = {{Hopkins}, Philip F. and {Butsky}, Iryna S. and {Ji}, Suoqing and {Kere{\v{s}}}, Du{\v{s}}an},
	doi = {10.1093/mnras/stad976},
	eprint = {2211.05811},
	journal = {\mnras},
	month = jun,
	number = {2},
	pages = {2936-2950},
	primaryclass = {astro-ph.GA},
	title = {{A simple sub-grid model for cosmic ray effects on galactic scales}},
	volume = {522},
	year = 2023}

@article{hopkins:2024.hall.coeff.in.neutral.limit.superthermal.drifts,
	adsurl = {https://ui.adsabs.harvard.edu/abs/2024arXiv240506026H},
	archiveprefix = {arXiv},
	author = {{Hopkins}, Philip F. and {Squire}, Jonathan and {Skalidis}, Raphael and {Soliman}, Nadine H.},
	doi = {10.48550/arXiv.2405.06026},
	eid = {arXiv:2405.06026},
	eprint = {2405.06026},
	journal = {arXiv e-prints},
	month = may,
	pages = {arXiv:2405.06026},
	primaryclass = {astro-ph.EP},
	title = {{Microphysical Regulation of Non-Ideal MHD in Weakly-Ionized Systems: Does the Hall Effect Matter?}},
	year = 2024}

@article{hopkins:2024.terminal.momentum.scalings.importance,
	adsurl = {https://ui.adsabs.harvard.edu/abs/2025OJAp....8E..44H},
	archiveprefix = {arXiv},
	author = {{Hopkins}, Philip F.},
	doi = {10.33232/001c.132375},
	eid = {44},
	eprint = {2404.16987},
	journal = {The Open Journal of Astrophysics},
	month = apr,
	pages = {44},
	primaryclass = {astro-ph.GA},
	title = {{The Importance of Subtleties in the Scaling of the 'Terminal Momentum' For Galaxy Formation Simulations}},
	volume = {8},
	year = 2025}

@article{hopkins:cg.mhd.gizmo,
	adsurl = {http://adsabs.harvard.edu/abs/2016MNRAS.462..576H},
	archiveprefix = {arXiv},
	author = {{Hopkins}, P.~F.},
	doi = {10.1093/mnras/stw1578},
	eprint = {1509.07877},
	journal = {\mnras},
	month = oct,
	pages = {576-587},
	primaryclass = {astro-ph.IM},
	title = {{A constrained-gradient method to control divergence errors in numerical MHD}},
	volume = 462,
	year = 2016}

@article{hopkins:cr.multibin.mw.comparison,
	adsurl = {https://ui.adsabs.harvard.edu/abs/2022MNRAS.516.3470H},
	archiveprefix = {arXiv},
	author = {{Hopkins}, Philip F. and {Butsky}, Iryna S. and {Panopoulou}, Georgia V. and {Ji}, Suoqing and {Quataert}, Eliot and {Faucher-Gigu{\`e}re}, Claude-Andr{\'e} and {Kere{\v{s}}}, Du{\v{s}}an},
	doi = {10.1093/mnras/stac1791},
	eprint = {2109.09762},
	journal = {\mnras},
	month = nov,
	number = {3},
	pages = {3470-3514},
	primaryclass = {astro-ph.HE},
	title = {{First predicted cosmic ray spectra, primary-to-secondary ratios, and ionization rates from MHD galaxy formation simulations}},
	volume = {516},
	year = 2022}

@article{hopkins:cr.spectra.accurate.integration,
	adsurl = {https://ui.adsabs.harvard.edu/abs/2023MNRAS.518.5882H},
	archiveprefix = {arXiv},
	author = {{Hopkins}, Philip F.},
	doi = {10.1093/mnras/stac3283},
	eprint = {2202.05283},
	journal = {\mnras},
	month = feb,
	number = {4},
	pages = {5882-5892},
	primaryclass = {astro-ph.HE},
	title = {{An accurate treatment of scattering and diffusion in piecewise power-law models for cosmic ray and radiation/neutrino transport}},
	volume = {518},
	year = 2023}

@article{hopkins:fb.ism.prop,
	adsurl = {http://adsabs.harvard.edu/abs/2012MNRAS.421.3488H},
	archiveprefix = {arXiv},
	author = {{Hopkins}, P.~F. and {Quataert}, E. and {Murray}, N.},
	doi = {10.1111/j.1365-2966.2012.20578.x},
	eprint = {1110.4636},
	journal = {\mnras},
	month = apr,
	pages = {3488-3521},
	primaryclass = {astro-ph.CO},
	title = {The Structure of the Interstellar Medium of Star Forming Galaxies},
	volume = 421,
	year = {2012}}

@article{hopkins:fire2.methods,
	adsurl = {http://adsabs.harvard.edu/abs/2018MNRAS.480..800H},
	archiveprefix = {arXiv},
	author = {{Hopkins}, P.~F. and {Wetzel}, A. and {Kere{\v s}}, D. and {Faucher-Gigu{\`e}re}, C.-A. and {Quataert}, E. and {Boylan-Kolchin}, M. and {Murray}, N. and {Hayward}, C.~C. and {Garrison-Kimmel}, S. and {Hummels}, C. and {Feldmann}, R. and {Torrey}, P. and {Ma}, X. and {Angl{\'e}s-Alc{\'a}zar}, D. and {Su}, K.-Y. and {Orr}, M. and {Schmitz}, D. and {Escala}, I. and {Sanderson}, R. and {Grudi{\'c}}, M.~Y. and {Hafen}, Z. and {Kim}, J.-H. and {Fitts}, A. and {Bullock}, J.~S. and {Wheeler}, C. and {Chan}, T.~K. and {Elbert}, O.~D. and {Narayanan}, D.},
	doi = {10.1093/mnras/sty1690},
	eprint = {1702.06148},
	journal = {\mnras},
	month = oct,
	pages = {800-863},
	title = {{FIRE-2 simulations: physics versus numerics in galaxy formation}},
	volume = 480,
	year = 2018}

@article{hopkins:fire3.methods,
	adsurl = {https://ui.adsabs.harvard.edu/abs/2023MNRAS.519.3154H},
	archiveprefix = {arXiv},
	author = {{Hopkins}, Philip F. and {Wetzel}, Andrew and {Wheeler}, Coral and {Sanderson}, Robyn and {Grudi{\'c}}, Michael Y. and {Sameie}, Omid and {Boylan-Kolchin}, Michael and {Orr}, Matthew and {Ma}, Xiangcheng and {Faucher-Gigu{\`e}re}, Claude-Andr{\'e} and {Kere{\v{s}}}, Du{\v{s}}an and {Quataert}, Eliot and {Su}, Kung-Yi and {Moreno}, Jorge and {Feldmann}, Robert and {Bullock}, James S. and {Loebman}, Sarah R. and {Angl{\'e}s-Alc{\'a}zar}, Daniel and {Stern}, Jonathan and {Necib}, Lina and {Choban}, Caleb R. and {Hayward}, Christopher C.},
	doi = {10.1093/mnras/stac3489},
	eprint = {2203.00040},
	journal = {\mnras},
	month = feb,
	number = {2},
	pages = {3154-3181},
	primaryclass = {astro-ph.GA},
	title = {{FIRE-3: updated stellar evolution models, yields, and microphysics and fitting functions for applications in galaxy simulations}},
	volume = {519},
	year = 2023}

@article{hopkins:gizmo,
	adsurl = {http://adsabs.harvard.edu/abs/2015MNRAS.450...53H},
	archiveprefix = {arXiv},
	author = {{Hopkins}, P.~F.},
	doi = {10.1093/mnras/stv195},
	eprint = {1409.7395},
	journal = {\mnras},
	month = jun,
	pages = {53-110},
	title = {{A new class of accurate, mesh-free hydrodynamic simulation methods}},
	volume = 450,
	year = 2015}

@article{hopkins:gizmo.diffusion,
	adsurl = {http://adsabs.harvard.edu/abs/2017MNRAS.466.3387H},
	archiveprefix = {arXiv},
	author = {{Hopkins}, P.~F.},
	doi = {10.1093/mnras/stw3306},
	eprint = {1602.07703},
	journal = {\mnras},
	month = apr,
	pages = {3387-3405},
	primaryclass = {astro-ph.IM},
	title = {{Anisotropic diffusion in mesh-free numerical magnetohydrodynamics}},
	volume = 466,
	year = 2017}

@article{hopkins:gizmo.public.release,
	adsurl = {http://adsabs.harvard.edu/abs/2017arXiv171201294H},
	archiveprefix = {arXiv},
	author = {{Hopkins}, P.~F.},
	eprint = {1712.01294},
	journal = {ArXiv e-prints, arXiv:1712.01294},
	month = dec,
	primaryclass = {astro-ph.IM},
	title = {{A New Public Release of the GIZMO Code}},
	year = 2017}

@article{hopkins:lagrangian.pressure.sph,
	adsurl = {http://adsabs.harvard.edu/abs/2012arXiv1206.5006H},
	archiveprefix = {arXiv},
	author = {{Hopkins}, P.~F.},
	doi = {10.1093/mnras/sts210},
	eprint = {1206.5006},
	journal = {\mnras},
	month = {February},
	pages = {2840-2856},
	primaryclass = {astro-ph.IM},
	title = {{A general class of Lagrangian smoothed particle hydrodynamics methods and implications for fluid mixing problems}},
	volume = 428,
	year = 2013}

@article{hopkins:m1.cr.closure,
	adsurl = {https://ui.adsabs.harvard.edu/abs/2022MNRAS.509.3779H},
	archiveprefix = {arXiv},
	author = {{Hopkins}, Philip F. and {Squire}, Jonathan and {Butsky}, Iryna S.},
	doi = {10.1093/mnras/stab2635},
	eprint = {2103.10443},
	journal = {\mnras},
	month = jan,
	number = {3},
	pages = {3779-3797},
	primaryclass = {astro-ph.HE},
	title = {{A consistent reduced-speed-of-light formulation of cosmic ray transport valid in weak- and strong-scattering regimes}},
	volume = {509},
	year = 2022}

@article{hopkins:mhd.gizmo,
	adsurl = {http://adsabs.harvard.edu/abs/2016MNRAS.455...51H},
	archiveprefix = {arXiv},
	author = {{Hopkins}, P.~F. and {Raives}, M.~J.},
	doi = {10.1093/mnras/stv2180},
	eprint = {1505.02783},
	journal = {\mnras},
	month = jan,
	pages = {51-88},
	primaryclass = {astro-ph.IM},
	title = {{Accurate, meshless methods for magnetohydrodynamics}},
	volume = 455,
	year = 2016}

@article{hopkins:radiation.methods,
	adsurl = {https://ui.adsabs.harvard.edu/abs/2020MNRAS.491.3702H},
	archiveprefix = {arXiv},
	author = {{Hopkins}, Philip F. and {Grudi{\'c}}, Michael Y. and {Wetzel}, Andrew and {Kere{\v{s}}}, Du{\v{s}}an and {Faucher-Gigu{\`e}re}, Claude-Andr{\'e} and {Ma}, Xiangcheng and {Murray}, Norman and {Butcher}, Nathan},
	doi = {10.1093/mnras/stz3129},
	eprint = {1811.12462},
	journal = {\mnras},
	month = jan,
	number = {3},
	pages = {3702-3729},
	primaryclass = {astro-ph.GA},
	title = {{Radiative stellar feedback in galaxy formation: Methods and physics}},
	volume = {491},
	year = 2020}

@article{hopkins:sne.methods,
	adsurl = {http://adsabs.harvard.edu/abs/2018MNRAS.477.1578H},
	archiveprefix = {arXiv},
	author = {{Hopkins}, P.~F. and {Wetzel}, A. and {Kere{\v s}}, D. and {Faucher-Gigu{\`e}re}, C.-A. and {Quataert}, E. and {Boylan-Kolchin}, M. and {Murray}, N. and {Hayward}, C.~C. and {El-Badry}, K.},
	doi = {10.1093/mnras/sty674},
	eprint = {1707.07010},
	journal = {\mnras},
	month = jun,
	pages = {1578-1603},
	title = {{How to model supernovae in simulations of star and galaxy formation}},
	volume = 477,
	year = 2018}

@article{hopkins:superzoom.agn.disks.to.isco.with.gizmo.rad.thermochemical.properties.nlte.multiphase.resolution.studies,
	adsurl = {https://ui.adsabs.harvard.edu/abs/2025OJAp....8E..48H},
	archiveprefix = {arXiv},
	author = {{Hopkins}, Philip F. and {Su}, Kung-Yi and {Murray}, Norman and {Steinwandel}, Ulrich P. and {Kaaz}, Nicholas and {Ponnada}, Sam B. and {Bardati}, Jaeden and {Piotrowska}, Joanna M. and {Wang}, Hai-Yang and {Shi}, Yanlong and {Angles-Alcazar}, Daniel and {Most}, Elias R. and {Kremer}, Kyle and {Faucher-Giguere}, Claude-Andre and {Wellons}, Sarah},
	doi = {10.33232/001c.137296},
	eid = {48},
	eprint = {2502.05268},
	journal = {The Open Journal of Astrophysics},
	month = apr,
	pages = {48},
	primaryclass = {astro-ph.GA},
	title = {{Zooming In On The Multi-Phase Structure of Magnetically-Dominated Quasar Disks: Radiation From Torus to ISCO Across Accretion Rates}},
	volume = {8},
	year = 2025}

@article{hopkins:superzoom.disk,
	adsurl = {https://ui.adsabs.harvard.edu/abs/2024OJAp....7E..19H},
	archiveprefix = {arXiv},
	author = {{Hopkins}, Philip F. and {Squire}, Jonathan and {Su}, Kung-Yi and {Steinwandel}, Ulrich P. and {Kremer}, Kyle and {Shi}, Yanlong and {Grudic}, Michael Y. and {Wellons}, Sarah and {Faucher-Giguere}, Claude-Andre and {Angles-Alcazar}, Daniel and {Murray}, Norman and {Quataert}, Eliot},
	doi = {10.21105/astro.2310.04506},
	eid = {19},
	eprint = {2310.04506},
	journal = {The Open Journal of Astrophysics},
	month = mar,
	pages = {19},
	primaryclass = {astro-ph.HE},
	title = {{FORGE'd in FIRE II: The Formation of Magnetically-Dominated Quasar Accretion Disks from Cosmological Initial Conditions}},
	volume = {7},
	year = 2024}

@article{hopkins:superzoom.imf,
	adsurl = {https://ui.adsabs.harvard.edu/abs/2024OJAp....7E..71H},
	archiveprefix = {arXiv},
	author = {{Hopkins}, Philip F. and {Grudic}, Michael Y. and {Kremer}, Kyle and {Offner}, Stella S.~R. and {Guszejnov}, David and {Rosen}, Anna L.},
	doi = {10.33232/001c.122857},
	eid = {71},
	eprint = {2404.08046},
	journal = {The Open Journal of Astrophysics},
	month = aug,
	pages = {71},
	primaryclass = {astro-ph.GA},
	title = {{FORGE'd in FIRE III: The IMF in Quasar Accretion Disks from STARFORGE}},
	volume = {7},
	year = 2024}

@article{hopkins:superzoom.overview,
	adsurl = {https://ui.adsabs.harvard.edu/abs/2024OJAp....7E..18H},
	archiveprefix = {arXiv},
	author = {{Hopkins}, Philip F. and {Grudic}, Michael Y. and {Su}, Kung-Yi and {Wellons}, Sarah and {Angles-Alcazar}, Daniel and {Steinwandel}, Ulrich P. and {Guszejnov}, David and {Murray}, Norman and {Faucher-Giguere}, Claude-Andre and {Quataert}, Eliot and {Keres}, Dusan},
	doi = {10.21105/astro.2309.13115},
	eid = {18},
	eprint = {2309.13115},
	journal = {The Open Journal of Astrophysics},
	month = mar,
	pages = {18},
	primaryclass = {astro-ph.GA},
	title = {{FORGE'd in FIRE: Resolving the End of Star Formation and Structure of AGN Accretion Disks from Cosmological Initial Conditions}},
	volume = {7},
	year = 2024}

@article{hopkins:tidal.softening,
	adsurl = {https://ui.adsabs.harvard.edu/abs/2023MNRAS.525.5951H},
	archiveprefix = {arXiv},
	author = {{Hopkins}, Philip F. and {Nadler}, Ethan O. and {Grudi{\'c}}, Michael Y. and {Shen}, Xuejian and {Sands}, Isabel and {Jiang}, Fangzhou},
	doi = {10.1093/mnras/stad2548},
	eprint = {2212.06851},
	journal = {\mnras},
	month = nov,
	number = {4},
	pages = {5951-5977},
	primaryclass = {astro-ph.GA},
	title = {{Novel conservative methods for adaptive force softening in collisionless and multispecies N-body simulations}},
	volume = {525},
	year = 2023}

@article{hu:2023.code.comparison.resolved.sne.dwarf.gizmo.mfm.vs.eulerian.lagrangian.methods.broadly.agree,
	adsurl = {https://ui.adsabs.harvard.edu/abs/2023ApJ...950..132H},
	archiveprefix = {arXiv},
	author = {{Hu}, Chia-Yu and {Smith}, Matthew C. and {Teyssier}, Romain and {Bryan}, Greg L. and {Verbeke}, Robbert and {Emerick}, Andrew and {Somerville}, Rachel S. and {Burkhart}, Blakesley and {Li}, Yuan and {Forbes}, John C. and {Starkenburg}, Tjitske},
	doi = {10.3847/1538-4357/accf9e},
	eid = {132},
	eprint = {2208.10528},
	journal = {\apj},
	month = jun,
	number = {2},
	pages = {132},
	primaryclass = {astro-ph.GA},
	title = {{Code Comparison in Galaxy-scale Simulations with Resolved Supernova Feedback: Lagrangian versus Eulerian Methods}},
	volume = {950},
	year = 2023}

@article{huang:2019.cosmo.sim.code.comparison,
	adsurl = {https://ui.adsabs.harvard.edu/abs/2019MNRAS.484.2021H},
	archiveprefix = {arXiv},
	author = {{Huang}, Shuiyao and {Katz}, Neal and {Dav{\'e}}, Romeel and {Fardal}, Mark and {Kollmeier}, Juna and {Oppenheimer}, Benjamin D. and {Peeples}, Molly S. and {Roberts}, Shawn and {Weinberg}, David H. and {Hopkins}, Philip F.},
	doi = {10.1093/mnras/stz057},
	eprint = {1810.12946},
	journal = {\mnras},
	month = {Apr},
	number = {2},
	pages = {2021-2046},
	primaryclass = {astro-ph.GA},
	title = {{The robustness of cosmological hydrodynamic simulation predictions to changes in numerics and cooling physics}},
	volume = {484},
	year = {2019}}

@article{itoh:1996.neutrino.losses.pair.photo.plasma.brems.recomb.fitting.formulae,
	adsurl = {https://ui.adsabs.harvard.edu/abs/1996ApJS..102..411I},
	author = {{Itoh}, Naoki and {Hayashi}, Hiroshi and {Nishikawa}, Akinori and {Kohyama}, Yasuharu},
	doi = {10.1086/192264},
	journal = {\apjs},
	month = feb,
	pages = {411},
	title = {{Neutrino Energy Loss in Stellar Interiors. VII. Pair, Photo-, Plasma, Bremsstrahlung, and Recombination Neutrino Processes}},
	volume = {102},
	year = 1996}

@article{ji:2021.cr.mhd.pic.dust.sims,
	adsurl = {https://ui.adsabs.harvard.edu/abs/2022MNRAS.513..282J},
	archiveprefix = {arXiv},
	author = {{Ji}, Suoqing and {Squire}, Jonathan and {Hopkins}, Philip F.},
	doi = {10.1093/mnras/stac895},
	eprint = {2112.00752},
	journal = {\mnras},
	month = jun,
	number = {1},
	pages = {282-295},
	primaryclass = {astro-ph.HE},
	title = {{Numerical study of cosmic ray confinement through dust resonant drag instabilities}},
	volume = {513},
	year = 2022}

@article{ji:2021.mhd.pic.rsol,
	adsurl = {https://ui.adsabs.harvard.edu/abs/2022MNRAS.516.5143J},
	archiveprefix = {arXiv},
	author = {{Ji}, Suoqing and {Hopkins}, Philip F.},
	doi = {10.1093/mnras/stac2523},
	eprint = {2111.14704},
	journal = {\mnras},
	month = nov,
	number = {4},
	pages = {5143-5147},
	primaryclass = {astro-ph.HE},
	title = {{A reduced speed-of-light formulation of the magnetohydrodynamic-particle-in-cell method}},
	volume = {516},
	year = 2022}

@article{jiang:2014.rhd.solver.local,
	adsurl = {http://adsabs.harvard.edu/abs/2014ApJS..213....7J},
	archiveprefix = {arXiv},
	author = {{Jiang}, Y.-F. and {Stone}, J.~M. and {Davis}, S.~W.},
	doi = {10.1088/0067-0049/213/1/7},
	eid = {7},
	eprint = {1403.6126},
	journal = {\apjs},
	month = jul,
	pages = {7},
	primaryclass = {astro-ph.IM},
	title = {{An Algorithm for Radiation Magnetohydrodynamics Based on Solving the Time-dependent Transfer Equation}},
	volume = 213,
	year = 2014}

@article{jutzi:2008.porous.bodies.impact.sph.p.alpha.porosity.model,
	adsurl = {https://ui.adsabs.harvard.edu/abs/2008Icar..198..242J},
	archiveprefix = {arXiv},
	author = {{Jutzi}, Martin and {Benz}, Willy and {Michel}, Patrick},
	doi = {10.1016/j.icarus.2008.06.013},
	eprint = {0807.1264},
	journal = {\icarus},
	month = nov,
	number = {1},
	pages = {242-255},
	primaryclass = {astro-ph},
	title = {{Numerical simulations of impacts involving porous bodies. I. Implementing sub-resolution porosity in a 3D SPH hydrocode}},
	volume = {198},
	year = 2008}

@article{kegerreis:2019.seagen.stretched.equal.area.spherical.shell.ics.giant.impact.convergence,
	adsurl = {https://ui.adsabs.harvard.edu/abs/2019MNRAS.487.5029K},
	archiveprefix = {arXiv},
	author = {{Kegerreis}, J.~A. and {Eke}, V.~R. and {Gonnet}, P. and {Korycansky}, D.~G. and {Massey}, R.~J. and {Schaller}, M. and {Teodoro}, L.~F.~A.},
	doi = {10.1093/mnras/stz1606},
	eprint = {1901.09934},
	journal = {\mnras},
	month = aug,
	number = {4},
	pages = {5029-5040},
	primaryclass = {astro-ph.EP},
	title = {{Planetary giant impacts: convergence of high-resolution simulations using efficient spherical initial conditions and SWIFT}},
	volume = {487},
	year = 2019}

@article{keller:2023.sph.exa.cornerstone.gpu.resident.octree.lumi.trillion.particles,
	adsurl = {https://ui.adsabs.harvard.edu/abs/2023arXiv230706345K},
	archiveprefix = {arXiv},
	author = {{Keller}, Sebastian and {Cavelan}, Aur{\'e}lien and {Cabezon}, Rub{\'e}n and {Mayer}, Lucio and {Ciorba}, Florina M.},
	doi = {10.48550/arXiv.2307.06345},
	eid = {arXiv:2307.06345},
	eprint = {2307.06345},
	journal = {arXiv e-prints},
	month = jul,
	pages = {arXiv:2307.06345},
	primaryclass = {astro-ph.IM},
	title = {{Cornerstone: Octree Construction Algorithms for Scalable Particle Simulations}},
	year = 2023}

@article{keller:stochastic.gal.form.fx,
	adsurl = {https://ui.adsabs.harvard.edu/abs/2019MNRAS.482.2244K},
	archiveprefix = {arXiv},
	author = {{Keller}, B.~W. and {Wadsley}, J.~W. and {Wang}, L. and {Kruijssen}, J.~M.~D.},
	doi = {10.1093/mnras/sty2859},
	eprint = {1803.05445},
	journal = {\mnras},
	month = {Jan},
	number = {2},
	pages = {2244-2261},
	primaryclass = {astro-ph.GA},
	title = {{Chaos and variance in galaxy formation}},
	volume = {482},
	year = {2019}}

@article{keselman:2010.screened.scalar.fifth.force.dark.sector.nbody.cosmology.constraints,
	adsurl = {https://ui.adsabs.harvard.edu/abs/2010PhRvD..81f3521K},
	archiveprefix = {arXiv},
	author = {{Keselman}, Jose Ariel and {Nusser}, Adi and {Peebles}, P.~J.~E.},
	doi = {10.1103/PhysRevD.81.063521},
	eid = {063521},
	eprint = {0912.4177},
	journal = {\prd},
	month = mar,
	number = {6},
	pages = {063521},
	primaryclass = {astro-ph.CO},
	title = {{Cosmology with equivalence principle breaking in the dark sector}},
	volume = {81},
	year = 2010}

@article{kim:2013.AGORA,
	adsurl = {http://adsabs.harvard.edu/abs/2014ApJS..210...14K},
	archiveprefix = {arXiv},
	author = {{Kim}, J.-h. and {Abel}, T. and {Agertz}, O. and {Bryan}, G.~L. and {Ceverino}, D. and {Christensen}, C. and {Conroy}, C. and {Dekel}, A. and {Gnedin}, N.~Y. and {Goldbaum}, N.~J. and {Guedes}, J. and {Hahn}, O. and {Hobbs}, A. and {Hopkins}, P.~F. and {Hummels}, C.~B. and {Iannuzzi}, F. and {Keres}, D. and {Klypin}, A. and {Kravtsov}, A.~V. and {Krumholz}, M.~R. and {Kuhlen}, M. and {Leitner}, S.~N. and {Madau}, P. and {Mayer}, L. and {Moody}, C.~E. and {Nagamine}, K. and {Norman}, M.~L. and {Onorbe}, J. and {O'Shea}, B.~W. and {Pillepich}, A. and {Primack}, J.~R. and {Quinn}, T. and {Read}, J.~I. and {Robertson}, B.~E. and {Rocha}, M. and {Rudd}, D.~H. and {Shen}, S. and {Smith}, B.~D. and {Szalay}, A.~S. and {Teyssier}, R. and {Thompson}, R. and {Todoroki}, K. and {Turk}, M.~J. and {Wadsley}, J.~W. and {Wise}, J.~H. and {Zolotov}, A. and {AGORA Collaboration29},t.},
	doi = {10.1088/0067-0049/210/1/14},
	eid = {14},
	eprint = {1308.2669},
	journal = {\apjs},
	month = jan,
	pages = {14},
	primaryclass = {astro-ph.GA},
	title = {{The AGORA High-resolution Galaxy Simulations Comparison Project}},
	volume = 210,
	year = 2014}

@article{kim:agora.isolated.disk.test,
	adsurl = {http://adsabs.harvard.edu/abs/2016ApJ...833..202K},
	archiveprefix = {arXiv},
	author = {{Kim}, J.-h. and {Agertz}, O. and {Teyssier}, R. and {Butler}, M.~J. and {Ceverino}, D. and {Choi}, J.-H. and {Feldmann}, R. and {Keller}, B.~W. and {Lupi}, A. and {Quinn}, T. and {Revaz}, Y. and {Wallace}, S. and {Gnedin}, N.~Y. and {Leitner}, S.~N. and {Shen}, S. and {Smith}, B.~D. and {Thompson}, R. and {Turk}, M.~J. and {Abel}, T. and {Arraki}, K.~S. and {Benincasa}, S.~M. and {Chakrabarti}, S. and {DeGraf}, C. and {Dekel}, A. and {Goldbaum}, N.~J. and {Hopkins}, P.~F. and {Hummels}, C.~B. and {Klypin}, A. and {Li}, H. and {Madau}, P. and {Mandelker}, N. and {Mayer}, L. and {Nagamine}, K. and {Nickerson}, S. and {O'Shea}, B.~W. and {Primack}, J.~R. and {Roca-F{\`a}brega}, S. and {Semenov}, V. and {Shimizu}, I. and {Simpson}, C.~M. and {Todoroki}, K. and {Wadsley}, J.~W. and {Wise}, J.~H. and {AGORA Collaboration}},
	doi = {10.3847/1538-4357/833/2/202},
	eid = {202},
	eprint = {1610.03066},
	journal = {\apj},
	month = dec,
	pages = {202},
	title = {{The AGORA High-resolution Galaxy Simulations Comparison Project. II. Isolated Disk Test}},
	volume = 833,
	year = 2016}

@article{kim:gc.form.FIRE,
	adsurl = {http://adsabs.harvard.edu/abs/2018MNRAS.474.4232K},
	archiveprefix = {arXiv},
	author = {{Kim}, J.-h. and {Ma}, X. and {Grudi{\'c}}, M.~Y. and {Hopkins}, P.~F. and {Hayward}, C.~C. and {Wetzel}, A. and {Faucher-Gigu{\`e}re}, C.-A. and {Kere{\v s}}, D. and {Garrison-Kimmel}, S. and {Murray}, N.},
	doi = {10.1093/mnras/stx2994},
	eprint = {1704.02988},
	journal = {\mnras},
	month = mar,
	pages = {4232-4244},
	title = {{Formation of globular cluster candidates in merging proto-galaxies at high redshift: a view from the FIRE cosmological simulations}},
	volume = 474,
	year = 2018}

@article{krome:2014.chemistry,
	adsurl = {http://adsabs.harvard.edu/abs/2014MNRAS.439.2386G},
	archiveprefix = {arXiv},
	author = {{Grassi}, T. and {Bovino}, S. and {Schleicher}, D.~R.~G. and {Prieto}, J. and {Seifried}, D. and {Simoncini}, E. and {Gianturco}, F.~A.},
	doi = {10.1093/mnras/stu114},
	eprint = {1311.1070},
	journal = {\mnras},
	month = apr,
	pages = {2386-2419},
	title = {{KROME - a package to embed chemistry in astrophysical simulations}},
	volume = 439,
	year = 2014}

@article{krumholz:2011.molecular.prescription,
	adsurl = {http://adsabs.harvard.edu/abs/2011ApJ...729...36K},
	archiveprefix = {arXiv},
	author = {{Krumholz}, M.~R. and {Gnedin}, N.~Y.},
	doi = {10.1088/0004-637X/729/1/36},
	eprint = {1011.4065},
	journal = {\apj},
	month = mar,
	pages = {36-+},
	primaryclass = {astro-ph.CO},
	title = {{A Comparison of Methods for Determining the Molecular Content of Model Galaxies}},
	volume = 729,
	year = 2011}

@article{kubli:2026.sph.exa.tidal.stream.and.performance,
	adsurl = {https://scixplorer.org/abs/2026ApJ...999L..40K},
	archiveprefix = {arXiv},
	author = {{Kubli}, Noah and {Franchini}, Alessia and {Coughlin}, Eric R. and {Nixon}, C.~J. and {Keller}, Sebastian and {Capelo}, Pedro R. and {Mayer}, Lucio},
	doi = {10.3847/2041-8213/ae4748},
	eid = {L40},
	eprint = {2510.26663},
	journal = {\apjl},
	month = mar,
	number = {2},
	pages = {L40},
	primaryclass = {astro-ph.HE},
	title = {{Tidal Disruption Events with SPH-EXA: Resolving the Return of the Stream}},
	volume = {999},
	year = 2026}

@article{kulsrud:1997.protogalactic.origin.cosmic.magnetic.fields,
	adsurl = {https://ui.adsabs.harvard.edu/abs/1997ApJ...480..481K},
	archiveprefix = {arXiv},
	author = {{Kulsrud}, Russell M. and {Cen}, Renyue and {Ostriker}, Jeremiah P. and {Ryu}, Dongsu},
	doi = {10.1086/303987},
	eprint = {astro-ph/9607141},
	journal = {\apj},
	month = may,
	number = {2},
	pages = {481-491},
	primaryclass = {astro-ph},
	title = {{The Protogalactic Origin for Cosmic Magnetic Fields}},
	volume = {480},
	year = 1997}

@article{lahen:2020.griffin.sims,
	adsurl = {https://ui.adsabs.harvard.edu/abs/2020ApJ...891....2L},
	archiveprefix = {arXiv},
	author = {{Lah{\'e}n}, Natalia and {Naab}, Thorsten and {Johansson}, Peter H. and {Elmegreen}, Bruce and {Hu}, Chia-Yu and {Walch}, Stefanie and {Steinwandel}, Ulrich P. and {Moster}, Benjamin P.},
	doi = {10.3847/1538-4357/ab7190},
	eid = {2},
	eprint = {1911.05093},
	journal = {\apj},
	month = mar,
	number = {1},
	pages = {2},
	primaryclass = {astro-ph.GA},
	title = {{The GRIFFIN Project{\textemdash}Formation of Star Clusters with Individual Massive Stars in a Simulated Dwarf Galaxy Starburst}},
	volume = {891},
	year = 2020}

@article{lane:2022.turbcloud,
	adsurl = {https://ui.adsabs.harvard.edu/abs/2022MNRAS.510.4767L},
	archiveprefix = {arXiv},
	author = {{Lane}, Henry B. and {Grudi{\'c}}, Michael Y. and {Guszejnov}, D{\'a}vid and {Offner}, Stella S.~R. and {Faucher-Gigu{\`e}re}, Claude-Andr{\'e} and {Rosen}, Anna L.},
	doi = {10.1093/mnras/stab3739},
	eprint = {2110.14816},
	journal = {\mnras},
	month = mar,
	number = {4},
	pages = {4767-4778},
	primaryclass = {astro-ph.GA},
	title = {{Less wrong: a more realistic initial condition for simulations of turbulent molecular clouds}},
	volume = {510},
	year = 2022}

@article{lee:2022.dust.ring.planet.form.traps.sims,
	adsurl = {https://ui.adsabs.harvard.edu/abs/2022ApJ...937...95L},
	archiveprefix = {arXiv},
	author = {{Lee}, Eve J. and {Fuentes}, J.~R. and {Hopkins}, Philip F.},
	doi = {10.3847/1538-4357/ac8cfe},
	eid = {95},
	eprint = {2206.01219},
	journal = {\apj},
	month = oct,
	number = {2},
	pages = {95},
	primaryclass = {astro-ph.EP},
	title = {{Establishing Dust Rings and Forming Planets within Them}},
	volume = {937},
	year = 2022}

@article{lee:dynamics.charged.dust.gmcs,
	adsurl = {http://adsabs.harvard.edu/abs/2017MNRAS.469.3532L},
	archiveprefix = {arXiv},
	author = {{Lee}, H. and {Hopkins}, P.~F. and {Squire}, J.},
	doi = {10.1093/mnras/stx1097},
	eprint = {1612.05264},
	journal = {\mnras},
	month = aug,
	pages = {3532-3540},
	title = {{The dynamics of charged dust in magnetized molecular clouds}},
	volume = 469,
	year = 2017}

@article{lippuner.roberts:2017.skynet.nuclear.reaction.network.library,
	adsurl = {https://ui.adsabs.harvard.edu/abs/2017ApJS..233...18L},
	archiveprefix = {arXiv},
	author = {{Lippuner}, Jonas and {Roberts}, Luke F.},
	doi = {10.3847/1538-4365/aa94cb},
	eid = {18},
	eprint = {1706.06198},
	journal = {\apjs},
	month = dec,
	number = {2},
	pages = {18},
	primaryclass = {astro-ph.HE},
	title = {{SkyNet: A Modular Nuclear Reaction Network Library}},
	volume = {233},
	year = 2017}

@article{liu:2019.radiation.signatures.early.structure.formation.gizmo.sims,
	adsurl = {https://ui.adsabs.harvard.edu/abs/2019MNRAS.486.3617L},
	archiveprefix = {arXiv},
	author = {{Liu}, Boyuan and {Jaacks}, Jason and {Finkelstein}, Steven L. and {Bromm}, Volker},
	doi = {10.1093/mnras/stz910},
	eprint = {1901.08994},
	journal = {\mnras},
	month = jul,
	number = {3},
	pages = {3617-3635},
	primaryclass = {astro-ph.GA},
	title = {{Global radiation signature from early structure formation}},
	volume = {486},
	year = 2019}

@article{lupi:2017.gizmo.galaxy.form.methods,
	adsurl = {https://ui.adsabs.harvard.edu/abs/2017MNRAS.470.1673L},
	archiveprefix = {arXiv},
	author = {{Lupi}, Alessandro and {Volonteri}, Marta and {Silk}, Joseph},
	doi = {10.1093/mnras/stx1313},
	eprint = {1705.09285},
	journal = {\mnras},
	month = sep,
	number = {2},
	pages = {1673-1686},
	primaryclass = {astro-ph.GA},
	title = {{Simplified galaxy formation with mesh-less hydrodynamics}},
	volume = {470},
	year = 2017}

@article{lupi:2018.h2.sfr.rhd.gizmo.methods,
	adsurl = {http://adsabs.harvard.edu/abs/2018MNRAS.474.2884L},
	archiveprefix = {arXiv},
	author = {{Lupi}, A. and {Bovino}, S. and {Capelo}, P.~R. and {Volonteri}, M. and {Silk}, J.},
	doi = {10.1093/mnras/stx2874},
	eprint = {1710.01315},
	journal = {\mnras},
	month = mar,
	pages = {2884-2903},
	title = {{The natural emergence of the correlation between H$_{2}$ and star formation rate surface densities in galaxy simulations}},
	volume = 474,
	year = 2018}

@article{lupi:2019.h2.models.with.fire.sne.extensions,
	adsurl = {https://ui.adsabs.harvard.edu/abs/2019MNRAS.484.1687L},
	archiveprefix = {arXiv},
	author = {{Lupi}, Alessandro},
	doi = {10.1093/mnras/stz100},
	eprint = {1808.10184},
	journal = {\mnras},
	month = apr,
	number = {2},
	pages = {1687-1701},
	primaryclass = {astro-ph.GA},
	title = {{H$_{2}$ chemistry in galaxy simulations: an improved supernova feedback model}},
	volume = {484},
	year = 2019}

@article{lupi:2022.gr.gizmo,
	adsurl = {https://scixplorer.org/abs/2023MNRAS.519.1115L},
	archiveprefix = {arXiv},
	author = {{Lupi}, Alessandro},
	doi = {10.1093/mnras/stac3574},
	eprint = {2210.05682},
	journal = {\mnras},
	month = feb,
	number = {1},
	pages = {1115-1131},
	primaryclass = {gr-qc},
	title = {{A general relativistic extension to mesh-free methods for hydrodynamics}},
	volume = {519},
	year = 2023}

@article{lupi:2022.qso.feedback.gizmo.radiation.and.others.z6,
	adsurl = {https://ui.adsabs.harvard.edu/abs/2022MNRAS.510.5760L},
	archiveprefix = {arXiv},
	author = {{Lupi}, Alessandro and {Volonteri}, Marta and {Decarli}, Roberto and {Bovino}, Stefano and {Silk}, Joseph},
	doi = {10.1093/mnras/stac014},
	eprint = {2109.01679},
	journal = {\mnras},
	month = mar,
	number = {4},
	pages = {5760-5779},
	primaryclass = {astro-ph.GA},
	title = {{High-redshift quasars and their host galaxies - II. Multiphase gas and stellar kinematics}},
	volume = {510},
	year = 2022}

@article{lupi:2026.kromex.gpu.ready.chemistry.microphysics.library,
	adsurl = {https://ui.adsabs.harvard.edu/abs/2026arXiv261028917L},
	archiveprefix = {arXiv},
	author = {{Lupi}, Alessandro and {Grassi}, Tommaso and {Bovino}, Stefano},
	doi = {10.48550/arXiv.2610.28917},
	eid = {arXiv:2610.28917},
	eprint = {2610.28917},
	journal = {arXiv e-prints},
	month = oct,
	pages = {arXiv:2610.28917},
	primaryclass = {astro-ph.GA},
	title = {{KROME-X: a GPU-ready library for chemistry and microphysics in astrophysical simulations}},
	year = 2026}

@article{ma:2020.globular.form.highz.sims,
	adsurl = {https://ui.adsabs.harvard.edu/abs/2020MNRAS.493.4315M},
	archiveprefix = {arXiv},
	author = {{Ma}, Xiangcheng and {Grudi{\'c}}, Michael Y. and {Quataert}, Eliot and {Hopkins}, Philip F. and {Faucher-Gigu{\`e}re}, Claude-Andr{\'e} and {Boylan-Kolchin}, Michael and {Wetzel}, Andrew and {Kim}, Ji-hoon and {Murray}, Norman and {Kere{\v{s}}}, Du{\v{s}}an},
	doi = {10.1093/mnras/staa527},
	eprint = {1906.11261},
	journal = {\mnras},
	month = apr,
	number = {3},
	pages = {4315-4332},
	primaryclass = {astro-ph.GA},
	title = {{Self-consistent proto-globular cluster formation in cosmological simulations of high-redshift galaxies}},
	volume = {493},
	year = 2020}

@article{ma:2021.seed.sink.inefficient.fire,
	adsurl = {https://ui.adsabs.harvard.edu/abs/2021MNRAS.508.1973M},
	archiveprefix = {arXiv},
	author = {{Ma}, Linhao and {Hopkins}, Philip F. and {Ma}, Xiangcheng and {Angl{\'e}s-Alc{\'a}zar}, Daniel and {Faucher-Gigu{\`e}re}, Claude-Andr{\'e} and {Kelley}, Luke Zoltan},
	doi = {10.1093/mnras/stab2713},
	eprint = {2101.02727},
	journal = {\mnras},
	month = dec,
	number = {2},
	pages = {1973-1985},
	primaryclass = {astro-ph.GA},
	title = {{Seeds don't sink: even massive black hole 'seeds' cannot migrate to galaxy centres efficiently}},
	volume = {508},
	year = 2021}

@article{mannerkoski:2023.ketju.gadget4.regularized.post.newtonian.smbh.dynamics,
	adsurl = {https://ui.adsabs.harvard.edu/abs/2023MNRAS.524.4062M},
	archiveprefix = {arXiv},
	author = {{Mannerkoski}, Matias and {Rawlings}, Alexander and {Johansson}, Peter H. and {Naab}, Thorsten and {Rantala}, Antti and {Springel}, Volker and {Irodotou}, Dimitrios and {Liao}, Shihong},
	doi = {10.1093/mnras/stad2139},
	eprint = {2306.04963},
	journal = {\mnras},
	month = sep,
	number = {3},
	pages = {4062-4082},
	primaryclass = {astro-ph.IM},
	title = {{KETJU - resolving small-scale supermassive black hole dynamics in GADGET-4}},
	volume = {524},
	year = 2023}

@article{masunaga.inutsuka:2000.second.collapse.rhd.protostar.barotropic.eos.basis,
	adsurl = {https://ui.adsabs.harvard.edu/abs/2000ApJ...531..350M},
	author = {{Masunaga}, Hirohiko and {Inutsuka}, Shu-ichiro},
	doi = {10.1086/308439},
	journal = {\apj},
	month = mar,
	number = {1},
	pages = {350-365},
	title = {{A Radiation Hydrodynamic Model for Protostellar Collapse. II. The Second Collapse and the Birth of a Protostar}},
	volume = {531},
	year = 2000}

@article{melosh:2007.aneos.hydrocode.eos.sio2.silica.impact,
	adsurl = {https://ui.adsabs.harvard.edu/abs/2007M&PS...42.2079M},
	author = {{Melosh}, H.~J.},
	doi = {10.1111/j.1945-5100.2007.tb01009.x},
	journal = {\maps},
	month = jan,
	number = {12},
	pages = {2079-2098},
	title = {{A hydrocode equation of state for SiO2}},
	volume = {42},
	year = 2007}

@article{menon:2015.changa.adaptive.load.balancing.multistepping.clustered.nbody.scaling,
	adsurl = {https://ui.adsabs.harvard.edu/abs/2015ComAC...2....1M},
	archiveprefix = {arXiv},
	author = {{Menon}, Harshitha and {Wesolowski}, Lukasz and {Zheng}, Gengbin and {Jetley}, Pritish and {Kale}, Laxmikant and {Quinn}, Thomas and {Governato}, Fabio},
	doi = {10.1186/s40668-015-0007-9},
	eid = {1},
	eprint = {1409.1929},
	journal = {Computational Astrophysics and Cosmology},
	month = mar,
	pages = {1},
	primaryclass = {astro-ph.IM},
	title = {{Adaptive techniques for clustered N-body cosmological simulations}},
	volume = {2},
	year = 2015}

@article{meskhidze:2022.gizmo.arepo.code.comparison.sidm.sims.very.similar,
	adsurl = {https://scixplorer.org/abs/2022MNRAS.513.2600M},
	archiveprefix = {arXiv},
	author = {{Meskhidze}, Helen and {Mercado}, Francisco J. and {Sameie}, Omid and {Robles}, Victor H. and {Bullock}, James S. and {Kaplinghat}, Manoj and {Weatherall}, James O.},
	doi = {10.1093/mnras/stac1056},
	eprint = {2203.06035},
	journal = {\mnras},
	month = jun,
	number = {2},
	pages = {2600-2608},
	primaryclass = {astro-ph.GA},
	title = {{Comparing implementations of self-interacting dark matter in the GIZMO and AREPO codes}},
	volume = {513},
	year = 2022}

@article{mocz:2015.mesh.regularization.reduce.moving.mesh.grid.noise,
	adsurl = {http://adsabs.harvard.edu/abs/2015MNRAS.452.3853M},
	archiveprefix = {arXiv},
	author = {{Mocz}, P. and {Vogelsberger}, M. and {Pakmor}, R. and {Genel}, S. and {Springel}, V. and {Hernquist}, L.},
	doi = {10.1093/mnras/stv1598},
	eprint = {1503.07868},
	journal = {\mnras},
	month = oct,
	pages = {3853-3862},
	primaryclass = {astro-ph.IM},
	title = {{Reducing noise in moving-grid codes with strongly-centroidal Lloyd mesh regularization}},
	volume = 452,
	year = 2015}

@article{mocz:2015.schrodinger.eqn.solutions.sph,
	adsurl = {http://adsabs.harvard.edu/abs/2015PhRvE..91e3304M},
	archiveprefix = {arXiv},
	author = {{Mocz}, P. and {Succi}, S.},
	doi = {10.1103/PhysRevE.91.053304},
	eid = {053304},
	eprint = {1503.03869},
	journal = {\pre},
	month = may,
	number = 5,
	pages = {053304},
	primaryclass = {physics.comp-ph},
	title = {{Numerical solution of the nonlinear Schr{\"o}dinger equation using smoothed-particle hydrodynamics}},
	volume = 91,
	year = 2015}

@article{monaghan:1992.sph.review,
	adsurl = {https://ui.adsabs.harvard.edu/abs/1992ARA&A..30..543M},
	author = {{Monaghan}, J.~J.},
	doi = {10.1146/annurev.aa.30.090192.002551},
	journal = {\araa},
	month = jan,
	pages = {543-574},
	title = {{Smoothed particle hydrodynamics.}},
	volume = {30},
	year = 1992}

@article{monaghan:1997.sph.drag.viscosities,
	adsurl = {http://adsabs.harvard.edu/abs/1997JCoPh.138..801M},
	author = {{Monaghan}, J.},
	doi = {10.1006/jcph.1997.5846},
	journal = {Journal of Computational Physics},
	month = dec,
	pages = {801-820},
	title = {{Implicit SPH Drag and Dusty Gas Dynamics}},
	volume = 138,
	year = 1997}

@article{monaghan:2000.sph.tensile.instability,
	adsurl = {http://adsabs.harvard.edu/abs/2000JCoPh.159..290M},
	author = {{Monaghan}, J.~J.},
	doi = {10.1006/jcph.2000.6439},
	journal = {Journal of Computational Physics},
	month = apr,
	pages = {290-311},
	title = {{SPH without a Tensile Instability}},
	volume = 159,
	year = 2000}

@article{moseley:2018.acoustic.rdi.sims,
	adsurl = {https://ui.adsabs.harvard.edu/abs/2019MNRAS.489..325M},
	archiveprefix = {arXiv},
	author = {{Moseley}, Eric R. and {Squire}, Jonathan and {Hopkins}, Philip F.},
	doi = {10.1093/mnras/stz2128},
	eprint = {1810.08214},
	journal = {\mnras},
	month = oct,
	number = {1},
	pages = {325-338},
	primaryclass = {astro-ph.GA},
	title = {{Non-linear evolution of instabilities between dust and sound waves}},
	volume = {489},
	year = 2019}

@article{muley:2020.fire.nugrid.yield.tests,
	adsurl = {https://ui.adsabs.harvard.edu/abs/2021MNRAS.508..508M},
	archiveprefix = {arXiv},
	author = {{Muley}, Dhruv A. and {Wheeler}, Coral R. and {Hopkins}, Philip F. and {Wetzel}, Andrew and {Emerick}, Andrew and {Kere{\v{s}}}, Du{\v{s}}an},
	doi = {10.1093/mnras/stab2572},
	eprint = {2008.04901},
	journal = {\mnras},
	month = nov,
	number = {1},
	pages = {508-515},
	primaryclass = {astro-ph.GA},
	title = {{Progenitor-mass-dependent yields amplify intrinsic scatter in dwarf-galaxy elemental abundance ratios}},
	volume = {508},
	year = 2021}

@article{ni:2025.rhd.gizmo.ppd.sims.fragmentation.gas.giant.formation.improved.m1.method.from.deng.group.in.gizmo,
	adsurl = {https://ui.adsabs.harvard.edu/abs/2025ApJ...995...96N},
	archiveprefix = {arXiv},
	author = {{Ni}, Yang and {Deng}, Hongping and {Bai}, Xue-Ning},
	doi = {10.3847/1538-4357/ae16a4},
	eid = {96},
	eprint = {2510.19915},
	journal = {\apj},
	month = dec,
	number = {1},
	pages = {96},
	primaryclass = {astro-ph.EP},
	title = {{Radiation Hydrodynamics of Self-gravitating Protoplanetary Disks. I. Direct Formation of Gas Giants via Disk Fragmentation}},
	volume = {995},
	year = 2025}

@article{nozawa:2006.thermal.sputtering.yields.sn.shock.dust.destruction.fits.highz,
	adsurl = {https://ui.adsabs.harvard.edu/abs/2006ApJ...648..435N},
	archiveprefix = {arXiv},
	author = {{Nozawa}, Takaya and {Kozasa}, Takashi and {Habe}, Asao},
	doi = {10.1086/505639},
	eprint = {astro-ph/0605193},
	journal = {\apj},
	month = sep,
	number = {1},
	pages = {435-451},
	primaryclass = {astro-ph},
	title = {{Dust Destruction in the High-Velocity Shocks Driven by Supernovae in the Early Universe}},
	volume = {648},
	year = 2006}

@article{nusser:2005.long.range.scalar.dm.fifth.force.structure.formation.nbody,
	adsurl = {https://ui.adsabs.harvard.edu/abs/2005PhRvD..71h3505N},
	archiveprefix = {arXiv},
	author = {{Nusser}, Adi and {Gubser}, S.~S. and {Peebles}, P.~J.},
	doi = {10.1103/PhysRevD.71.083505},
	eid = {083505},
	eprint = {astro-ph/0412586},
	journal = {\prd},
	month = apr,
	number = {8},
	pages = {083505},
	primaryclass = {astro-ph},
	title = {{Structure formation with a long-range scalar dark matter interaction}},
	volume = {71},
	year = 2005}

@article{ohnaka:1995.rock.shear.strength.brittle.plastic.transition.tanh.thermal.softening,
	adsurl = {https://ui.adsabs.harvard.edu/abs/1995GeoRL..22...25O},
	author = {{Ohnaka}, Mitiyasu},
	doi = {10.1029/94GL02791},
	journal = {\grl},
	month = jan,
	number = {1},
	pages = {25-28},
	title = {{A shear failure strength law of rock in the brittle-plastic transition regime}},
	volume = {22},
	year = 1995}

@article{oppenheimer:metal.enrichment.momentum.winds,
	adsurl = {http://adsabs.harvard.edu/abs/2008MNRAS.387..577O},
	archiveprefix = {arXiv},
	author = {{Oppenheimer}, B.~D. and {Dav{\'e}}, R.},
	doi = {10.1111/j.1365-2966.2008.13280.x},
	eprint = {0712.1827},
	journal = {\mnras},
	month = jun,
	pages = {577-600},
	title = {{Mass, metal, and energy feedback in cosmological simulations}},
	volume = 387,
	year = 2008}

@article{panuelos:gizmo.kd.methods,
	adsurl = {https://ui.adsabs.harvard.edu/abs/2020JCoPh.41409454P},
	author = {{Panuelos}, Jonathan and {Wadsley}, James and {Kevlahan}, Nicholas},
	doi = {10.1016/j.jcp.2020.109454},
	eid = {109454},
	journal = {Journal of Computational Physics},
	month = aug,
	pages = {109454},
	title = {{Low shear diffusion central schemes for particle methods}},
	volume = {414},
	year = 2020}

@article{pillepich:2018.illustris.tng,
	adsurl = {https://ui.adsabs.harvard.edu/abs/2018MNRAS.473.4077P},
	archiveprefix = {arXiv},
	author = {{Pillepich}, Annalisa and {Springel}, Volker and {Nelson}, Dylan and {Genel}, Shy and {Naiman}, Jill and {Pakmor}, R{\"u}diger and {Hernquist}, Lars and {Torrey}, Paul and {Vogelsberger}, Mark and {Weinberger}, Rainer and {Marinacci}, Federico},
	doi = {10.1093/mnras/stx2656},
	eprint = {1703.02970},
	journal = {\mnras},
	month = jan,
	number = {3},
	pages = {4077-4106},
	primaryclass = {astro-ph.GA},
	title = {{Simulating galaxy formation with the IllustrisTNG model}},
	volume = {473},
	year = 2018}

@article{polak:2023.planetesimal.pebble.collapse.fragmentation.gizmo,
	adsurl = {https://ui.adsabs.harvard.edu/abs/2023ApJ...943..125P},
	archiveprefix = {arXiv},
	author = {{Polak}, Brooke and {Klahr}, Hubert},
	doi = {10.3847/1538-4357/aca58f},
	eid = {125},
	eprint = {2211.13318},
	journal = {\apj},
	month = feb,
	number = {2},
	pages = {125},
	primaryclass = {astro-ph.EP},
	title = {{High-resolution Study of Planetesimal Formation by Gravitational Collapse of Pebble Clouds}},
	volume = {943},
	year = 2023}

@article{powell:1999.8wave.cleaning,
	adsurl = {http://adsabs.harvard.edu/abs/1999JCoPh.154..284P},
	author = {{Powell}, K.~G. and {Roe}, P.~L. and {Linde}, T.~J. and {Gombosi}, T.~I. and {De Zeeuw}, D.~L.},
	doi = {10.1006/jcph.1999.6299},
	journal = {Journal of Computational Physics},
	month = sep,
	pages = {284-309},
	title = {{A Solution-Adaptive Upwind Scheme for Ideal Magnetohydrodynamics}},
	volume = 154,
	year = 1999}

@article{rantala:2017.ketju.dynamics.smbh,
	adsurl = {https://ui.adsabs.harvard.edu/abs/2017ApJ...840...53R},
	archiveprefix = {arXiv},
	author = {{Rantala}, Antti and {Pihajoki}, Pauli and {Johansson}, Peter H. and {Naab}, Thorsten and {Lah{\'e}n}, Natalia and {Sawala}, Till},
	doi = {10.3847/1538-4357/aa6d65},
	eid = {53},
	eprint = {1611.07028},
	journal = {\apj},
	month = may,
	number = {1},
	pages = {53},
	primaryclass = {astro-ph.GA},
	title = {{Post-Newtonian Dynamical Modeling of Supermassive Black Holes in Galactic-scale Simulations}},
	volume = {840},
	year = 2017}

@article{reinhardt.stadel:2017.giant.impact.numerics.tillotson.presets.kernel.surface.volume.correction,
	adsurl = {https://ui.adsabs.harvard.edu/abs/2017MNRAS.467.4252R},
	archiveprefix = {arXiv},
	author = {{Reinhardt}, Christian and {Stadel}, Joachim},
	doi = {10.1093/mnras/stx322},
	eprint = {1701.08296},
	journal = {\mnras},
	month = jun,
	number = {4},
	pages = {4252-4263},
	primaryclass = {astro-ph.EP},
	title = {{Numerical aspects of giant impact simulations}},
	volume = {467},
	year = 2017}

@article{rennehan:2021.anisotropic.turb.mixing,
	adsurl = {https://ui.adsabs.harvard.edu/abs/2021MNRAS.506.2836R},
	archiveprefix = {arXiv},
	author = {{Rennehan}, Douglas},
	doi = {10.1093/mnras/stab1813},
	eprint = {2104.07673},
	journal = {\mnras},
	month = sep,
	number = {2},
	pages = {2836-2852},
	primaryclass = {astro-ph.GA},
	title = {{Mixing matters}},
	volume = {506},
	year = 2021}

@article{rennehan:turb.diff.implementation.fancy,
	adsurl = {https://ui.adsabs.harvard.edu/abs/2019MNRAS.483.3810R},
	archiveprefix = {arXiv},
	author = {{Rennehan}, Douglas and {Babul}, Arif and {Hopkins}, Philip F. and {Dav{\'e}}, Romeel and {Moa}, Belaid},
	doi = {10.1093/mnras/sty3376},
	eprint = {1807.11509},
	journal = {\mnras},
	month = {Mar},
	number = {3},
	pages = {3810-3831},
	primaryclass = {astro-ph.GA},
	title = {{Dynamic localized turbulent diffusion and its impact on the galactic ecosystem}},
	volume = {483},
	year = {2019}}

@article{richings:2014.cooling.tables,
	adsurl = {https://ui.adsabs.harvard.edu/abs/2014MNRAS.440.3349R},
	archiveprefix = {arXiv},
	author = {{Richings}, A.~J. and {Schaye}, J. and {Oppenheimer}, B.~D.},
	doi = {10.1093/mnras/stu525},
	eprint = {1401.4719},
	journal = {\mnras},
	month = jun,
	number = {4},
	pages = {3349-3369},
	primaryclass = {astro-ph.GA},
	title = {{Non-equilibrium chemistry and cooling in the diffuse interstellar medium - I. Optically thin regime}},
	volume = {440},
	year = 2014}

@article{richings:2022.fire.chimes,
	adsurl = {https://ui.adsabs.harvard.edu/abs/2022MNRAS.517.1557R},
	archiveprefix = {arXiv},
	author = {{Richings}, Alexander J. and {Faucher-Gigu{\`e}re}, Claude-Andr{\'e} and {Gurvich}, Alexander B. and {Schaye}, Joop and {Hayward}, Christopher C.},
	doi = {10.1093/mnras/stac2338},
	eprint = {2208.02288},
	journal = {\mnras},
	month = dec,
	number = {2},
	pages = {1557-1583},
	primaryclass = {astro-ph.GA},
	title = {{The effects of local stellar radiation and dust depletion on non-equilibrium interstellar chemistry}},
	volume = {517},
	year = 2022}

@article{robles:sidm.on.fire,
	adsurl = {http://adsabs.harvard.edu/abs/2017MNRAS.472.2945R},
	archiveprefix = {arXiv},
	author = {{Robles}, V.~H. and {Bullock}, J.~S. and {Elbert}, O.~D. and {Fitts}, A. and {Gonz{\'a}lez-Samaniego}, A. and {Boylan-Kolchin}, M. and {Hopkins}, P.~F. and {Faucher-Gigu{\`e}re}, C.-A. and {Kere{\v s}}, D. and {Hayward}, C.~C.},
	doi = {10.1093/mnras/stx2253},
	eprint = {1706.07514},
	journal = {\mnras},
	month = dec,
	pages = {2945-2954},
	title = {{SIDM on fire: hydrodynamical self-interacting dark matter simulations of low-mass dwarf galaxies}},
	volume = 472,
	year = 2017}

@article{roca.fabrega:2021.agora.cosmorun.mw.halo.gizmo.and.other.codes.converge.with.calibrated.feedback,
	adsurl = {https://ui.adsabs.harvard.edu/abs/2021ApJ...917...64R},
	archiveprefix = {arXiv},
	author = {{Roca-F{\`a}brega}, Santi and {Kim}, Ji-Hoon and {Hausammann}, Loic and {Nagamine}, Kentaro and {Lupi}, Alessandro and {Powell}, Johnny W. and {Shimizu}, Ikkoh and {Ceverino}, Daniel and {Primack}, Joel R. and {Quinn}, Thomas R. and {Revaz}, Yves and {Vel{\'a}zquez}, H{\'e}ctor and {Abel}, Tom and {Buehlmann}, Michael and {Dekel}, Avishai and {Dong}, Bili and {Hahn}, Oliver and {Hummels}, Cameron and {Kim}, Ki-Won and {Smith}, Britton D. and {Strawn}, Clayton and {Teyssier}, Romain and {Turk}, Matthew J. and {AGORA Collaboration}},
	doi = {10.3847/1538-4357/ac088a},
	eid = {64},
	eprint = {2106.09738},
	journal = {\apj},
	month = aug,
	number = {2},
	pages = {64},
	primaryclass = {astro-ph.GA},
	title = {{The AGORA High-resolution Galaxy Simulations Comparison Project. III. Cosmological Zoom-in Simulation of a Milky Way-mass Halo}},
	volume = {917},
	year = 2021}

@article{rocha:2013.sidm.sims,
	adsurl = {http://adsabs.harvard.edu/abs/2013MNRAS.430...81R},
	archiveprefix = {arXiv},
	author = {{Rocha}, M. and {Peter}, A.~H.~G. and {Bullock}, J.~S. and {Kaplinghat}, M. and {Garrison-Kimmel}, S. and {O{\~n}orbe}, J. and {Moustakas}, L.~A.},
	doi = {10.1093/mnras/sts514},
	eprint = {1208.3025},
	journal = {\mnras},
	month = mar,
	pages = {81-104},
	primaryclass = {astro-ph.CO},
	title = {{Cosmological simulations with self-interacting dark matter - I. Constant-density cores and substructure}},
	volume = 430,
	year = 2013}

@article{roy:2023.atomic.dark.matter.fire,
	adsurl = {https://ui.adsabs.harvard.edu/abs/2023ApJ...954L..40R},
	archiveprefix = {arXiv},
	author = {{Roy}, Sandip and {Shen}, Xuejian and {Lisanti}, Mariangela and {Curtin}, David and {Murray}, Norman and {Hopkins}, Philip F.},
	doi = {10.3847/2041-8213/ace2c8},
	eid = {L40},
	eprint = {2304.09878},
	journal = {\apjl},
	month = sep,
	number = {2},
	pages = {L40},
	primaryclass = {astro-ph.GA},
	title = {{Simulating Atomic Dark Matter in Milky Way Analogs}},
	volume = {954},
	year = 2023}

@article{roy:2024.dwarf.properties.atomic.dark.matter.mass.profiles.significant.space.ruled.out,
	adsurl = {https://ui.adsabs.harvard.edu/abs/2025ApJ...982..175R},
	archiveprefix = {arXiv},
	author = {{Roy}, Sandip and {Shen}, Xuejian and {Barron}, Jared and {Lisanti}, Mariangela and {Curtin}, David and {Murray}, Norman and {Hopkins}, Philip F.},
	doi = {10.3847/1538-4357/adb02b},
	eid = {175},
	eprint = {2408.15317},
	journal = {\apj},
	month = apr,
	number = {2},
	pages = {175},
	primaryclass = {astro-ph.GA},
	title = {{Aggressively Dissipative Dark Dwarfs: The Effects of Atomic Dark Matter on the Inner Densities of Isolated Dwarf Galaxies}},
	volume = {982},
	year = 2025}

@article{ryan.2022:dark.krome,
	adsurl = {https://ui.adsabs.harvard.edu/abs/2022ApJ...934..122R},
	archiveprefix = {arXiv},
	author = {{Ryan}, Michael and {Shandera}, Sarah and {Gurian}, James and {Jeong}, Donghui},
	doi = {10.3847/1538-4357/ac75e5},
	eid = {122},
	eprint = {2110.11971},
	journal = {\apj},
	month = aug,
	number = {2},
	pages = {122},
	primaryclass = {astro-ph.CO},
	title = {{Molecular Chemistry for Dark Matter. III. DarkKROME}},
	volume = {934},
	year = 2022}

@article{schafer:2016.miluphcuda.gpu.sph.solid.bodies.damage.porosity,
	adsurl = {https://ui.adsabs.harvard.edu/abs/2016A&A...590A..19S},
	archiveprefix = {arXiv},
	author = {{Sch{\"a}fer}, C. and {Riecker}, S. and {Maindl}, T.~I. and {Speith}, R. and {Scherrer}, S. and {Kley}, W.},
	doi = {10.1051/0004-6361/201528060},
	eid = {A19},
	eprint = {1604.03290},
	journal = {\aap},
	month = may,
	pages = {A19},
	primaryclass = {astro-ph.EP},
	title = {{A smooth particle hydrodynamics code to model collisions between solid, self-gravitating objects}},
	volume = {590},
	year = 2016}

@article{schaller:2024.swift.code.paper.task.based.sph.gravity.excellent.cpu.weak.scaling,
	adsurl = {https://ui.adsabs.harvard.edu/abs/2024MNRAS.530.2378S},
	archiveprefix = {arXiv},
	author = {{Schaller}, Matthieu and {Borrow}, Josh and {Draper}, Peter W. and {Ivkovic}, Mladen and {McAlpine}, Stuart and {Vandenbroucke}, Bert and {Bah{\'e}}, Yannick and {Chaikin}, Evgenii and {Chalk}, Aidan B.~G. and {Chan}, Tsang Keung and {Correa}, Camila and {van Daalen}, Marcel and {Elbers}, Willem and {Gonnet}, Pedro and {Hausammann}, Lo{\"\i}c and {Helly}, John and {Hu{\v{s}}ko}, Filip and {Kegerreis}, Jacob A. and {Nobels}, Folkert S.~J. and {Ploeckinger}, Sylvia and {Revaz}, Yves and {Roper}, William J. and {Ruiz-Bonilla}, Sergio and {Sandnes}, Thomas D. and {Uyttenhove}, Yolan and {Willis}, James S. and {Xiang}, Zhen},
	doi = {10.1093/mnras/stae922},
	eprint = {2305.13380},
	journal = {\mnras},
	month = may,
	number = {2},
	pages = {2378-2419},
	primaryclass = {astro-ph.IM},
	title = {{SWIFT: A modern highly-parallel gravity and smoothed particle hydrodynamics solver for astrophysical and cosmological applications}},
	volume = {530},
	year = 2024}

@article{seligman:2018.mhd.rdi.sims,
	adsurl = {https://ui.adsabs.harvard.edu/abs/2019MNRAS.485.3991S},
	archiveprefix = {arXiv},
	author = {{Seligman}, Darryl and {Hopkins}, Philip F. and {Squire}, Jonathan},
	doi = {10.1093/mnras/stz666},
	eprint = {1810.09491},
	journal = {\mnras},
	month = {May},
	number = {3},
	pages = {3991-3998},
	primaryclass = {astro-ph.GA},
	title = {{Non-linear evolution of the resonant drag instability in magnetized gas}},
	volume = {485},
	year = {2019}}

@article{semenov:non.universal.sfe.on.freefall,
	adsurl = {http://adsabs.harvard.edu/abs/2016ApJ...826..200S},
	archiveprefix = {arXiv},
	author = {{Semenov}, V.~A. and {Kravtsov}, A.~V. and {Gnedin}, N.~Y.},
	doi = {10.3847/0004-637X/826/2/200},
	eid = {200},
	eprint = {1512.03101},
	journal = {\apj},
	month = aug,
	pages = {200},
	title = {{Nonuniversal Star Formation Efficiency in Turbulent ISM}},
	volume = 826,
	year = 2016}

@article{shen:2021.dissipative.dm.dwarfs.fire,
	adsurl = {https://ui.adsabs.harvard.edu/abs/2021MNRAS.506.4421S},
	archiveprefix = {arXiv},
	author = {{Shen}, Xuejian and {Hopkins}, Philip F. and {Necib}, Lina and {Jiang}, Fangzhou and {Boylan-Kolchin}, Michael and {Wetzel}, Andrew},
	doi = {10.1093/mnras/stab2042},
	eprint = {2102.09580},
	journal = {\mnras},
	month = sep,
	number = {3},
	pages = {4421-4445},
	primaryclass = {astro-ph.GA},
	title = {{Dissipative dark matter on FIRE - I. Structural and kinematic properties of dwarf galaxies}},
	volume = {506},
	year = 2021}

@article{shen:2022.dissipative.dm.obs.signatures,
	adsurl = {https://scixplorer.org/abs/2024ApJ...966..131S},
	archiveprefix = {arXiv},
	author = {{Shen}, Xuejian and {Hopkins}, Philip F. and {Necib}, Lina and {Jiang}, Fangzhou and {Boylan-Kolchin}, Michael and {Wetzel}, Andrew},
	doi = {10.3847/1538-4357/ad2fb1},
	eid = {131},
	eprint = {2206.05327},
	journal = {\apj},
	month = may,
	number = {1},
	pages = {131},
	primaryclass = {astro-ph.GA},
	title = {{Dissipative Dark Matter on FIRE. II. Observational Signatures and Constraints from Local Dwarf Galaxies}},
	volume = {966},
	year = 2024}

@article{shu:isothermal.sphere.collapse,
	adsurl = {https://ui.adsabs.harvard.edu/abs/1977ApJ...214..488S},
	author = {{Shu}, F.~H.},
	doi = {10.1086/155274},
	journal = {\apj},
	month = {Jun},
	pages = {488-497},
	title = {{Self-similar collapse of isothermal spheres and star formation.}},
	volume = {214},
	year = {1977}}

@inproceedings{simon.glatzel:1929.simon.melting.curve.pressure.dependence,
	adsurl = {https://ui.adsabs.harvard.edu/abs/1929ZAACh.178..309S},
	author = {{Simon}, Franz and {Glatzel}, Gunther},
	booktitle = {Zeitschrift fur anorganische und allgemeine Chemie},
	doi = {10.1002/zaac.19291780123},
	month = jan,
	pages = {309-316},
	series = {Zeitschrift fur anorganische und allgemeine Chemie},
	title = {{Bemerkungen zur Schmelzdruckkurve}},
	volume = {178},
	year = 1929}

@article{smith:2017.grackle.chemistry.cooling.library,
	adsurl = {https://ui.adsabs.harvard.edu/abs/2017MNRAS.466.2217S},
	archiveprefix = {arXiv},
	author = {{Smith}, Britton D. and {Bryan}, Greg L. and {Glover}, Simon C.~O. and {Goldbaum}, Nathan J. and {Turk}, Matthew J. and {Regan}, John and {Wise}, John H. and {Schive}, Hsi-Yu and {Abel}, Tom and {Emerick}, Andrew and {O'Shea}, Brian W. and {Anninos}, Peter and {Hummels}, Cameron B. and {Khochfar}, Sadegh},
	doi = {10.1093/mnras/stw3291},
	eprint = {1610.09591},
	journal = {\mnras},
	month = apr,
	number = {2},
	pages = {2217-2234},
	primaryclass = {astro-ph.CO},
	title = {{GRACKLE: a chemistry and cooling library for astrophysics}},
	volume = {466},
	year = 2017}

@article{soliman:2024.dust.battery,
	adsurl = {https://ui.adsabs.harvard.edu/abs/2025ApJ...985...55S},
	archiveprefix = {arXiv},
	author = {{Soliman}, Nadine H. and {Hopkins}, Philip F. and {Squire}, Jonathan},
	doi = {10.3847/1538-4357/adcb39},
	eid = {55},
	eprint = {2410.21461},
	journal = {\apj},
	month = may,
	number = {1},
	pages = {55},
	primaryclass = {astro-ph.GA},
	title = {{Dust Battery: A Novel Mechanism for Seed Magnetic Field Generation in the Early Universe}},
	volume = {985},
	year = 2025}

@article{soliman:2024.dust.effects.gmc.star.formation.thermodynamics.shielding.reduces.sf.with.larger.grains,
	adsurl = {https://ui.adsabs.harvard.edu/abs/2024ApJ...975..284S},
	archiveprefix = {arXiv},
	author = {{Soliman}, Nadine H. and {Hopkins}, Philip F. and {Grudi{\'c}}, Michael Y.},
	doi = {10.3847/1538-4357/ad8087},
	eid = {284},
	eprint = {2407.09343},
	journal = {\apj},
	month = nov,
	number = {2},
	pages = {284},
	primaryclass = {astro-ph.GA},
	title = {{Thermodynamics of Giant Molecular Clouds: The Effects of Dust Grain Size}},
	volume = {975},
	year = 2024}

@article{soliman:2024.dust.evacuated.zones.around.stars,
	adsurl = {https://ui.adsabs.harvard.edu/abs/2024ApJ...974..136S},
	archiveprefix = {arXiv},
	author = {{Soliman}, Nadine H. and {Hopkins}, Philip F. and {Grudi{\'c}}, Michael Y.},
	doi = {10.3847/1538-4357/ad6ddd},
	eid = {136},
	eprint = {2406.09602},
	journal = {\apj},
	month = oct,
	number = {1},
	pages = {136},
	primaryclass = {astro-ph.GA},
	title = {{Dust-evacuated Zones near Massive Stars: Consequences of Dust Dynamics on Star-forming Regions}},
	volume = {974},
	year = 2024}

@article{soliman:2024.stellar.refractory.abundance.enhancements.could.be.dust.fluctuations.at.formation.not.planet.ingestion,
	adsurl = {https://ui.adsabs.harvard.edu/abs/2025ApJ...979...98S},
	archiveprefix = {arXiv},
	author = {{Soliman}, Nadine H. and {Hopkins}, Philip F.},
	doi = {10.3847/1538-4357/ada1d5},
	eid = {98},
	eprint = {2408.15326},
	journal = {\apj},
	month = feb,
	number = {2},
	pages = {98},
	primaryclass = {astro-ph.GA},
	title = {{Are Stars Really Ingesting Their Planets? Examining an Alternative Explanation}},
	volume = {979},
	year = 2025}

@article{soliman:agn.variability.from.dust.instabilities,
	adsurl = {https://ui.adsabs.harvard.edu/abs/2023MNRAS.525.2668S},
	archiveprefix = {arXiv},
	author = {{Soliman}, Nadine H. and {Hopkins}, Philip F.},
	doi = {10.1093/mnras/stad2460},
	eprint = {2210.13517},
	journal = {\mnras},
	month = oct,
	number = {2},
	pages = {2668-2689},
	primaryclass = {astro-ph.GA},
	title = {{Dust dynamics in AGN winds: a new mechanism for multiwavelength AGN variability}},
	volume = {525},
	year = 2023}

@article{springel:2001.subfind.populating.cluster.galaxies,
	adsurl = {https://ui.adsabs.harvard.edu/abs/2001MNRAS.328..726S},
	archiveprefix = {arXiv},
	author = {{Springel}, Volker and {White}, Simon D.~M. and {Tormen}, Giuseppe and {Kauffmann}, Guinevere},
	doi = {10.1046/j.1365-8711.2001.04912.x},
	eprint = {astro-ph/0012055},
	journal = {\mnras},
	month = dec,
	number = {3},
	pages = {726-750},
	primaryclass = {astro-ph},
	title = {{Populating a cluster of galaxies - I. Results at z=0}},
	volume = {328},
	year = 2001}

@article{springel:2010.sph.review,
	adsurl = {http://adsabs.harvard.edu/abs/2010ARA%26A..48..391S},
	archiveprefix = {arXiv},
	author = {{Springel}, V.},
	doi = {10.1146/annurev-astro-081309-130914},
	eprint = {1109.2219},
	journal = {\araa},
	month = sep,
	pages = {391-430},
	primaryclass = {astro-ph.CO},
	title = {{Smoothed Particle Hydrodynamics in Astrophysics}},
	volume = 48,
	year = 2010}

@article{springel:2021.gadget4.fmm.hierarchical.timestep.domain.split.by.timebin.public.code,
	adsurl = {https://ui.adsabs.harvard.edu/abs/2021MNRAS.506.2871S},
	archiveprefix = {arXiv},
	author = {{Springel}, Volker and {Pakmor}, R{\"u}diger and {Zier}, Oliver and {Reinecke}, Martin},
	doi = {10.1093/mnras/stab1855},
	eprint = {2010.03567},
	journal = {\mnras},
	month = sep,
	number = {2},
	pages = {2871-2949},
	primaryclass = {astro-ph.IM},
	title = {{Simulating cosmic structure formation with the GADGET-4 code}},
	volume = {506},
	year = 2021}

@article{springel:gadget,
	adsurl = {http://adsabs.harvard.edu/cgi-bin/nph-bib_query?bibcode=2005MNRAS.364.1105S&db_key=AST},
	author = {{Springel}, V.},
	doi = {10.1111/j.1365-2966.2005.09655.x},
	eprint = {astro-ph/0505010},
	journal = {\mnras},
	month = dec,
	pages = {1105-1134},
	title = {{The cosmological simulation code GADGET-2}},
	volume = 364,
	year = 2005}

@article{springel:gadget.public.release.paper,
	adsurl = {https://ui.adsabs.harvard.edu/abs/2001NewA....6...79S},
	archiveprefix = {arXiv},
	author = {{Springel}, Volker and {Yoshida}, Naoki and {White}, Simon D.~M.},
	doi = {10.1016/S1384-1076(01)00042-2},
	eprint = {astro-ph/0003162},
	journal = {\na},
	month = apr,
	number = {2},
	pages = {79-117},
	primaryclass = {astro-ph},
	title = {{GADGET: a code for collisionless and gasdynamical cosmological simulations}},
	volume = {6},
	year = 2001}

@article{springel:multiphase,
	adsurl = {http://adsabs.harvard.edu/cgi-bin/nph-bib_query?bibcode=2003MNRAS.339..289S&db_key=AST},
	author = {{Springel}, V. and {Hernquist}, L.},
	doi = {10.1046/j.1365-8711.2003.06206.x},
	eprint = {astro-ph/0206393},
	journal = {\mnras},
	month = feb,
	pages = {289-311},
	title = {{Cosmological smoothed particle hydrodynamics simulations: a hybrid multiphase model for star formation}},
	volume = 339,
	year = 2003}

@article{squire.hopkins:RDI,
	adsurl = {http://adsabs.harvard.edu/abs/2018ApJ...856L..15S},
	archiveprefix = {arXiv},
	author = {{Squire}, J. and {Hopkins}, P.~F.},
	doi = {10.3847/2041-8213/aab54d},
	eid = {L15},
	eprint = {1706.05020},
	journal = {\apjl},
	month = mar,
	pages = {L15},
	primaryclass = {astro-ph.EP},
	title = {{Resonant Drag Instability of Grains Streaming in Fluids}},
	volume = 856,
	year = 2018}

@article{steinwandel:2023.dwarf.galaxy.runaway.stars.imf.sampling.feedback,
	adsurl = {https://ui.adsabs.harvard.edu/abs/2023MNRAS.526.1408S},
	archiveprefix = {arXiv},
	author = {{Steinwandel}, Ulrich P. and {Bryan}, Greg L. and {Somerville}, Rachel S. and {Hayward}, Christopher C. and {Burkhart}, Blakesley},
	doi = {10.1093/mnras/stad2744},
	eprint = {2205.09774},
	journal = {\mnras},
	month = nov,
	number = {1},
	pages = {1408-1427},
	primaryclass = {astro-ph.GA},
	title = {{On the impact of runaway stars on dwarf galaxies with resolved interstellar medium}},
	volume = {526},
	year = 2023}

@misc{stewart:2019.forsterite.m.aneos.table.giant.impacts,
	adsurl = {https://ui.adsabs.harvard.edu/abs/2019zndo...3478631S},
	author = {{Stewart}, Sarah T. and {Davies}, Erik J. and {Duncan}, Megan S. and {Lock}, Simon J. and {Root}, Seth and {Townsend}, Joshua P. and {Kraus}, Richard G. and {Caracas}, Razvan and {Jacobsen}, Stein B.},
	doi = {10.5281/zenodo.3478631},
	eid = {10.5281/zenodo.3478631},
	month = oct,
	publisher = {Zenodo},
	title = {{Equation of State Model Forsterite-ANEOS-SLVTv1.0G1: Documentation and Comparisons}},
	version = {v1.0.0},
	year = 2019}

@article{stinson:2006.sne.fb.recipe,
	adsurl = {http://adsabs.harvard.edu/abs/2006MNRAS.373.1074S},
	author = {{Stinson}, G. and {Seth}, A. and {Katz}, N. and {Wadsley}, J. and {Governato}, F. and {Quinn}, T.},
	doi = {10.1111/j.1365-2966.2006.11097.x},
	eprint = {arXiv:astro-ph/0602350},
	journal = {\mnras},
	month = dec,
	pages = {1074-1090},
	title = {{Star formation and feedback in smoothed particle hydrodynamic simulations - I. Isolated galaxies}},
	volume = 373,
	year = 2006}

@article{stone:2024.athenaK,
	adsurl = {https://scixplorer.org/abs/2026ApJS..283...27S},
	archiveprefix = {arXiv},
	author = {{Stone}, James M. and {Mullen}, Patrick D. and {Fielding}, Drummond and {Grete}, Philipp and {Guo}, Minghao and {Kempski}, Philipp and {Most}, Elias R. and {White}, Christopher J. and {Wong}, George N.},
	doi = {10.3847/1538-4365/ae3717},
	eid = {27},
	eprint = {2409.16053},
	journal = {\apjs},
	month = mar,
	number = {1},
	pages = {27},
	primaryclass = {astro-ph.IM},
	title = {{AthenaK: A Performance-portable Version of the Athena++ Adaptive Mesh Refinement Framework}},
	volume = {283},
	year = 2026}

@article{su:2016.weak.mhd.cond.visc.turbdiff.fx,
	adsurl = {http://adsabs.harvard.edu/abs/2017MNRAS.471..144S},
	archiveprefix = {arXiv},
	author = {{Su}, K.-Y. and {Hopkins}, P.~F. and {Hayward}, C.~C. and {Faucher-Gigu{\`e}re}, C.-A. and {Kere{\v s}}, D. and {Ma}, X. and {Robles}, V.~H.},
	doi = {10.1093/mnras/stx1463},
	eprint = {1607.05274},
	journal = {\mnras},
	month = oct,
	pages = {144-166},
	title = {{Feedback first: the surprisingly weak effects of magnetic fields, viscosity, conduction and metal diffusion on sub-L* galaxy formation}},
	volume = 471,
	year = 2017}

@article{su:2021.agn.jet.params.vs.quenching,
	adsurl = {https://ui.adsabs.harvard.edu/abs/2021MNRAS.507..175S},
	archiveprefix = {arXiv},
	author = {{Su}, Kung-Yi and {Hopkins}, Philip F. and {Bryan}, Greg L. and {Somerville}, Rachel S. and {Hayward}, Christopher C. and {Angl{\'e}s-Alc{\'a}zar}, Daniel and {Faucher-Gigu{\`e}re}, Claude-Andr{\'e} and {Wellons}, Sarah and {Stern}, Jonathan and {Terrazas}, Bryan A. and {Chan}, T.~K. and {Orr}, Matthew E. and {Hummels}, Cameron and {Feldmann}, Robert and {Kere{\v{s}}}, Du{\v{s}}an},
	doi = {10.1093/mnras/stab2021},
	eprint = {2102.02206},
	journal = {\mnras},
	month = oct,
	number = {1},
	pages = {175-204},
	primaryclass = {astro-ph.GA},
	title = {{Which AGN jets quench star formation in massive galaxies?}},
	volume = {507},
	year = 2021}

@article{su:discrete.imf.fx.fire,
	adsurl = {http://adsabs.harvard.edu/abs/2018MNRAS.480.1666S},
	archiveprefix = {arXiv},
	author = {{Su}, K.-Y. and {Hopkins}, P.~F. and {Hayward}, C.~C. and {Ma}, X. and {Boylan-Kolchin}, M. and {Kasen}, D. and {Kere{\v s}}, D. and {Faucher-Gigu{\`e}re}, C.-A. and {Orr}, M.~E. and {Wheeler}, C.},
	doi = {10.1093/mnras/sty1928},
	eprint = {1712.02795},
	journal = {\mnras},
	month = oct,
	pages = {1666-1675},
	title = {{Discrete effects in stellar feedback: Individual Supernovae, Hypernovae, and IMF Sampling in Dwarf Galaxies}},
	volume = 480,
	year = 2018}

@article{su:turb.crs.quench,
	adsurl = {https://ui.adsabs.harvard.edu/abs/2020MNRAS.491.1190S},
	archiveprefix = {arXiv},
	author = {{Su}, Kung-Yi and {Hopkins}, Philip F. and {Hayward}, Christopher C. and {Faucher-Gigu{\`e}re}, Claude-Andr{\'e} and {Kere{\v{s}}}, Du{\v{s}}an and {Ma}, Xiangcheng and {Orr}, Matthew E. and {Chan}, T.~K. and {Robles}, Victor H.},
	doi = {10.1093/mnras/stz3011},
	eprint = {1812.03997},
	journal = {\mnras},
	month = jan,
	number = {1},
	pages = {1190-1212},
	primaryclass = {astro-ph.GA},
	title = {{Cosmic rays or turbulence can suppress cooling flows (where thermal heating or momentum injection fail)}},
	volume = {491},
	year = 2020}

@article{swegle:1995.sph.stability,
	adsurl = {http://adsabs.harvard.edu/abs/1995JCoPh.116..123S},
	author = {{Swegle}, J.~W. and {Hicks}, D.~L. and {Attaway}, S.~W.},
	doi = {10.1006/jcph.1995.1010},
	journal = {Journal of Computational Physics},
	month = jan,
	pages = {123-134},
	title = {{Smoothed Particle Hydrodynamics Stability Analysis}},
	volume = 116,
	year = 1995}

@article{taylor:1948.taylor.anvil.dynamic.yield.stress.from.flattening.of.rod,
	adsurl = {https://ui.adsabs.harvard.edu/abs/1948RSPSA.194..289T},
	author = {{Taylor}, Geoffrey},
	doi = {10.1098/rspa.1948.0081},
	journal = {Proceedings of the Royal Society of London Series A},
	month = sep,
	number = {1038},
	pages = {289-299},
	title = {{The Use of Flat-Ended Projectiles for Determining Dynamic Yield Stress. I. Theoretical Considerations}},
	volume = {194},
	year = 1948}

@techreport{thompson.lauson:1972.aneos.chart.d.analytic.eos,
	adsurl = {https://ui.adsabs.harvard.edu/abs/1972snl..rept..714T},
	author = {{Thompson}, S.~L. and {Lauson}, H.~S.},
	institution = {Sandia National Laboratory},
	month = jan,
	number = {SC-RR-71-0714},
	title = {{Improvements in the Chart D Radiation-Hydrodynamic Code. III: Revised Analytic Equations of State}},
	year = 1972}

@techreport{tillotson:1962.metallic.eos.hypervelocity.impact,
	adsurl = {https://ui.adsabs.harvard.edu/abs/1962geat.rept.3216T},
	author = {{Tillotson}, J.~H.},
	institution = {General Atomic},
	month = jul,
	number = {GA-3216},
	title = {{Metallic Equations of State For Hypervelocity Impact}},
	year = 1962}

@article{timmes.swesty:2000.helmholtz.eos.table.interpolation,
	adsurl = {https://ui.adsabs.harvard.edu/abs/2000ApJS..126..501T},
	author = {{Timmes}, F.~X. and {Swesty}, F. Douglas},
	doi = {10.1086/313304},
	journal = {\apjs},
	month = feb,
	number = {2},
	pages = {501-516},
	title = {{The Accuracy, Consistency, and Speed of an Electron-Positron Equation of State Based on Table Interpolation of the Helmholtz Free Energy}},
	volume = {126},
	year = 2000}

@article{timmes:1999.aprox13.alpha.chain.nuclear.network.integration,
	adsurl = {https://ui.adsabs.harvard.edu/abs/1999ApJS..124..241T},
	author = {{Timmes}, F.~X.},
	doi = {10.1086/313257},
	journal = {\apjs},
	month = sep,
	number = {1},
	pages = {241-263},
	title = {{Integration of Nuclear Reaction Networks for Stellar Hydrodynamics}},
	volume = {124},
	year = 1999}

@article{trott:2022.kokkos.3.programming.model.exascale.era,
	adsurl = {https://ui.adsabs.harvard.edu/abs/2022ITPDS..33..805T},
	author = {{Trott}, Christian R. and {Lebrun-Grandi{\'e}}, Damien and {Arndt}, Daniel and {Ciesko}, Jan and {Dang}, Vinh and {Ellingwood}, Nathan and {Gayatri}, Rahulkumar and {Harvey}, Evan and {Hollman}, Daisy S. and {Ibanez}, Dan and {Liber}, Nevin and {Madsen}, Jonathan and {Miles}, Jeff and {Poliakoff}, David and {Powell}, Amy and {Rajamanickam}, Sivasankaran and {Simberg}, Mikael and {Sunderland}, Dan and {Turcksin}, Bruno and {Wilke}, Jeremiah},
	doi = {10.1109/TPDS.2021.3097283},
	journal = {IEEE Transactions on Parallel and Distributed Systems},
	month = jan,
	number = {4},
	pages = {805-817},
	title = {{Kokkos 3: Programming Model Extensions for the Exascale Era}},
	volume = {33},
	year = 2022}

@article{tu:2026.mg.cg.extension.gizmo.for.divergence.free.mhd.in.mfm.mfv,
	adsurl = {https://ui.adsabs.harvard.edu/abs/2026arXiv260304077T},
	archiveprefix = {arXiv},
	author = {{Tu}, Xiongbiao and {Wang}, Qiao and {Gao}, Liang and {Tang}, Yifa},
	doi = {10.48550/arXiv.2603.04077},
	eid = {arXiv:2603.04077},
	eprint = {2603.04077},
	journal = {arXiv e-prints},
	month = mar,
	pages = {arXiv:2603.04077},
	primaryclass = {astro-ph.IM},
	title = {{Modified-gradient methods for exact divergence-free in meshless magnetohydrodynamics}},
	year = 2026}

@article{vaidya:2015.variable.gamma.h2.dissociation.ionization.eos.thermally.ideal.gas.sims,
	adsurl = {https://ui.adsabs.harvard.edu/abs/2015A&A...580A.110V},
	archiveprefix = {arXiv},
	author = {{Vaidya}, B. and {Mignone}, A. and {Bodo}, G. and {Massaglia}, S.},
	doi = {10.1051/0004-6361/201526247},
	eid = {A110},
	eprint = {1506.01562},
	journal = {\aap},
	month = aug,
	pages = {A110},
	primaryclass = {astro-ph.IM},
	title = {{Astrophysical fluid simulations of thermally ideal gases with non-constant adiabatic index: numerical implementation}},
	volume = {580},
	year = 2015}

@article{vargya:2022.sidm.fire.mw.halo.shapes.rounder.but.baryons.dominate,
	adsurl = {https://ui.adsabs.harvard.edu/abs/2022MNRAS.516.2389V},
	archiveprefix = {arXiv},
	author = {{Vargya}, Drona and {Sanderson}, Robyn and {Sameie}, Omid and {Boylan-Kolchin}, Michael and {Hopkins}, Philip F. and {Wetzel}, Andrew and {Graus}, Andrew},
	doi = {10.1093/mnras/stac2069},
	eprint = {2104.14069},
	journal = {\mnras},
	month = oct,
	number = {2},
	pages = {2389-2405},
	primaryclass = {astro-ph.GA},
	title = {{Shapes of Milky-Way-mass galaxies with self-interacting dark matter}},
	volume = {516},
	year = 2022}

@article{vogelsberger:illustris.nature,
	adsurl = {http://adsabs.harvard.edu/abs/2014Natur.509..177V},
	archiveprefix = {arXiv},
	author = {{Vogelsberger}, M. and {Genel}, S. and {Springel}, V. and {Torrey}, P. and {Sijacki}, D. and {Xu}, D. and {Snyder}, G. and {Bird}, S. and {Nelson}, D. and {Hernquist}, L.},
	doi = {10.1038/nature13316},
	eprint = {1405.1418},
	journal = {\nat},
	month = may,
	pages = {177-182},
	title = {{Properties of galaxies reproduced by a hydrodynamic simulation}},
	volume = 509,
	year = 2014}

@article{wellons:2022.smbh.growth,
	adsurl = {https://ui.adsabs.harvard.edu/abs/2023MNRAS.520.5394W},
	archiveprefix = {arXiv},
	author = {{Wellons}, Sarah and {Faucher-Gigu{\`e}re}, Claude-Andr{\'e} and {Hopkins}, Philip F. and {Quataert}, Eliot and {Angl{\'e}s-Alc{\'a}zar}, Daniel and {Feldmann}, Robert and {Hayward}, Christopher C. and {Kere{\v{s}}}, Du{\v{s}}an and {Su}, Kung-Yi and {Wetzel}, Andrew},
	doi = {10.1093/mnras/stad511},
	eprint = {2203.06201},
	journal = {\mnras},
	month = apr,
	number = {4},
	pages = {5394-5412},
	primaryclass = {astro-ph.GA},
	title = {{Exploring supermassive black hole physics and galaxy quenching across halo mass in FIRE cosmological zoom simulations}},
	volume = {520},
	year = 2023}

@article{wetzel.2016:latte,
	adsurl = {http://adsabs.harvard.edu/abs/2016ApJ...827L..23W},
	archiveprefix = {arXiv},
	author = {{Wetzel}, A.~R. and {Hopkins}, P.~F. and {Kim}, J.-h. and {Faucher-Gigu{\`e}re}, C.-A. and {Kere{\v s}}, D. and {Quataert}, E.},
	doi = {10.3847/2041-8205/827/2/L23},
	eid = {L23},
	eprint = {1602.05957},
	journal = {\apjl},
	month = aug,
	pages = {L23},
	title = {{Reconciling Dwarf Galaxies with {$\Lambda$}CDM Cosmology: Simulating a Realistic Population of Satellites around a Milky Way{\ndash}mass Galaxy}},
	volume = 827,
	year = 2016}

@article{wilkins.guinan:1973.taylor.impact.copper.rods.plastic.flow.benchmark,
	adsurl = {https://ui.adsabs.harvard.edu/abs/1973JAP....44.1200W},
	author = {{Wilkins}, Mark L. and {Guinan}, Michael W.},
	doi = {10.1063/1.1662328},
	journal = {Journal of Applied Physics},
	month = mar,
	number = {3},
	pages = {1200-1206},
	title = {{Impact of cylinders on a rigid boundary}},
	volume = {44},
	year = 1973}

@incollection{wilkins:1964.radial.return.elastic.plastic.flow.hydrocode,
	address = {New York},
	author = {{Wilkins}, Mark L.},
	booktitle = {Methods in Computational Physics},
	editor = {{Alder}, B. and {Fernbach}, S. and {Rotenberg}, M.},
	pages = {211-263},
	publisher = {Academic Press},
	title = {{Calculation of elastic-plastic flow}},
	volume = {3},
	year = {1964}}

@article{williamson:2020.rad.hydro.agn.sims.with.gizmo,
	adsurl = {https://ui.adsabs.harvard.edu/abs/2020ApJ...897...26W},
	archiveprefix = {arXiv},
	author = {{Williamson}, David and {H{\"o}nig}, Sebastian and {Venanzi}, Marta},
	doi = {10.3847/1538-4357/ab989e},
	eid = {26},
	eprint = {2006.00918},
	journal = {\apj},
	month = jul,
	number = {1},
	pages = {26},
	primaryclass = {astro-ph.GA},
	title = {{Radiation Hydrodynamics Models of Active Galactic Nuclei: Beyond the Central Parsec}},
	volume = {897},
	year = 2020}

@article{wunsch:2018.flash.tree.solver.and.scalings,
	adsurl = {https://ui.adsabs.harvard.edu/abs/2018MNRAS.475.3393W},
	archiveprefix = {arXiv},
	author = {{W{\"u}nsch}, R. and {Walch}, S. and {Dinnbier}, F. and {Whitworth}, A.},
	doi = {10.1093/mnras/sty015},
	eprint = {1708.06142},
	journal = {\mnras},
	month = apr,
	number = {3},
	pages = {3393-3418},
	primaryclass = {astro-ph.IM},
	title = {{Tree-based solvers for adaptive mesh refinement code FLASH - I: gravity and optical depths}},
	volume = {475},
	year = 2018}

@article{yuan:2023.gizmo.moon.impact.simulations.aneos.heating.mixing.vs.swift.improved,
	author = {Yuan, Qian and Li, Mingming and Desch, Steven J. and Ko, Byeongkwan and Deng, Hongping and Garnero, Edward J. and Gabriel, Travis S. J. and Kegerreis, Jacob A. and Miyazaki, Yoshinori and Eke, Vincent and Asimow, Paul D.},
	date = {2023/11/01},
	doi = {10.1038/s41586-023-06589-1},
	id = {Yuan2023},
	isbn = {1476-4687},
	journal = {Nature},
	number = {7985},
	pages = {95--99},
	title = {Moon-forming impactor as a source of Earth's basal mantle anomalies},
	url = {https://doi.org/10.1038/s41586-023-06589-1},
	volume = {623},
	year = {2023}}

@article{zhang:2025.massive.pbh.seeds.accelerate.first.galaxy.assembly.gizmo.sims,
	adsurl = {https://ui.adsabs.harvard.edu/abs/2025ApJ...987..185Z},
	archiveprefix = {arXiv},
	author = {{Zhang}, Saiyang and {Liu}, Boyuan and {Bromm}, Volker and {Jeon}, Junehyoung and {Boylan-Kolchin}, Michael and {K{\"u}hnel}, Florian},
	doi = {10.3847/1538-4357/adddb4},
	eid = {185},
	eprint = {2503.17585},
	journal = {\apj},
	month = jul,
	number = {2},
	pages = {185},
	primaryclass = {astro-ph.GA},
	title = {{How do Massive Primordial Black Holes Impact the Formation of the First Stars and Galaxies?}},
	volume = {987},
	year = 2025}

\end{document}